\documentclass[aps, prx, twocolumn, superscriptaddress, preprintnumbers]{revtex4-2}
\usepackage{bm, amsmath, amsfonts, amssymb, ascmac, mathtools, braket}
\usepackage{multirow}
\usepackage{graphicx}
\usepackage{float, color, xcolor}

\usepackage[whole]{bxcjkjatype} 
\usepackage{subfigure} 
\usepackage{amscd} 

\usepackage{bbm}
\usepackage{tabularx}

\usepackage{comment}

\definecolor{rred}{rgb}{0.8, 0.0, 0.0}
\definecolor{bblue}{rgb}{0.0, 0.0, 0.8}

\usepackage[
pagebackref=false,
colorlinks=true,
linkcolor=bblue,
urlcolor=bblue,
filecolor=black,
citecolor=rred,
pdfstartview=FitV,
pdftitle={},
pdfauthor={},
pdfsubject={},
pdfkeywords={},
pdfpagemode=None,
bookmarksopen=true
]{hyperref}

\newcommand{\ii}{\text{i}}

\begin{document}

\title{Long-Time Spectral Signatures of Dissipative Quantum Chaos}

\author{Kohei Kawabata}
\email{kawabata@issp.u-tokyo.ac.jp}
\affiliation{Institute for Solid State Physics, University of Tokyo, Kashiwa, Chiba 277-8581, Japan}

\author{Keiji Saito}
\email{keiji.saitoh@scphys.kyoto-u.ac.jp}
\affiliation{Department of Physics, Kyoto University, Kyoto 606-8502, Japan}

\date{\today}

\begin{abstract}
Quantum chaos provides a foundation for quantum statistical physics.
In closed quantum systems, the emergence of random-matrix spectral statistics constitutes a hallmark of Hamiltonian quantum chaos.
Although an analogous spectral characterization based on non-Hermitian random matrices was proposed for dissipative chaos in open quantum systems,
its connection to the underlying semiclassical dynamics has recently been questioned.
Here, we introduce timescale-resolved spectral statistics of Liouvillians and argue that the long-time spectral statistics provide signatures of dissipative quantum chaos.
This characterization contrasts with the conventional complex spectral statistics in the spectral bulk,
which reflect the transient dynamics instead of the asymptotic long-time dynamics.
Specifically, we argue that the level repulsion among slowly decaying modes captures the chaotic correlations of the asymptotic semiclassical dynamics, 
whereas the absence of such level repulsion corresponds to the regular dynamics.
After demonstrating this correspondence in random Lindbladians,
we investigate a dissipative quantum kicked top and spin dimer,
finding that their long-time spacing-ratio statistics exhibit the random-matrix and Poisson statistics in the semiclassically chaotic and regular regimes, respectively.
Our work reconciles the spectral and dynamical approaches to dissipative quantum chaos and develops a unified perspective on the quantum-classical correspondence in open systems.
\end{abstract}

\maketitle

\tableofcontents

\section{Introduction}

\subsection{Background}

Chaos is a nonlinear dynamical phenomenon in which trajectories originating from infinitesimally close initial conditions can exponentially diverge and eventually explore widely separated regions of phase space~\cite{Strogatz-textbook}.
The study of quantum chaos aims to identify signatures that distinguish systems with chaotic semiclassical limits from those with regular ones~\cite{Haake-textbook}.  
More broadly, it seeks intrinsic quantum criteria for chaos that remain meaningful even in the absence of a well-defined semiclassical limit.
A fundamental formulation of this quantum-classical correspondence is based on spectral statistics.
The Bohigas-Giannoni-Schmit conjecture states that the energy spectrum of a quantum system with a chaotic semiclassical limit exhibits the correlated spectral statistics of Hermitian random matrices, 
including level repulsion and spectral rigidity~\cite{BGS-84}.  
By contrast, the Berry-Tabor conjecture associates classically integrable dynamics with uncorrelated Poisson statistics~\cite{Berry-Tabor-77}.  
These conjectures have been supported by extensive numerical evidence,
establishing random matrix theory as a central organizing principle of quantum chaos.  
Analytically, trace formulas relate quantum fluctuations in the density of states to corresponding classical periodic trajectories~\cite{Gutzwiller-71, Hannay-84, Berry-85, Sieber-01, Muller-04, *Muller-05}.  
Correlations among unstable trajectories in chaotic systems are thereby encoded in correlations among quantum energy levels.

The significance of quantum chaos also extends beyond its correspondence with classical dynamics.  
The statistical structure of chaotic eigenstates provides a foundation for understanding thermalization and the emergence of quantum statistical mechanics~\cite{Huse-review, Rigol-review}.  
In condensed matter physics, 
related universal structures govern transport and localization phenomena~\cite{Beenakker-review-97, Evers-review}.  
In quantum information science and high energy physics, 
chaotic spectral correlations and rapid information scrambling shed light on the dynamics of strongly interacting quantum systems and black holes~\cite{Maldacena-16, Hosur-16, Cotler-17}.  
A reliable characterization of quantum chaos is thus relevant across a broad range of physics.

Traditionally, the theory of quantum chaos was developed mainly for isolated systems governed by Hermitian Hamiltonians.  
However, isolation is not essential for chaos at the classical level.
Indeed, nonlinear dissipative dynamics commonly exhibits fixed-point attractors, limit cycles, and strange chaotic attractors.
Several paradigmatic examples of classical chaos, 
including the Lorenz system~\cite{Lorenz-63},
are intrinsically dissipative.  
It is thus fundamental to ask how the distinction between regular and chaotic dynamics is represented in open quantum systems.  
This question has become increasingly important as open quantum systems have moved from an unavoidable complication to a controllable resource in quantum physics~\cite{Verstraete-09, Diehl-08}.  
While coupling to uncontrolled environments remains unavoidable in realistic quantum devices,
engineered dissipation is now widely used to prepare quantum states, stabilize phases of matter, and manipulate quantum information.

Dissipative quantum chaos was first investigated for a periodically kicked top subject to damping by Grobe, Haake, and Sommers~\cite{Grobe-88, *Grobe-89}. 
This pioneering work extended the spectral analysis to complex eigenvalues of a dissipative quantum map and proposed an analog of the Bohigas-Giannoni-Schmit and Berry-Tabor conjectures in open systems.
In a classically regular regime, complex eigenvalues behave as uncorrelated points described by the complex Poisson statistics.  
In a classically chaotic regime, by contrast, they exhibit the level repulsion characteristic of non-Hermitian random matrices~\cite{Ginibre-65, Girko-85, Mehta-textbook, Byun-Forrester-textbook}.  
In recent years, growing interest in open quantum many-body systems has motivated extensive tests and generalizations of this proposal~\cite{Haake-92, Braun-99, *Braun-99Chaos, Xu-19, Hamazaki-19, Denisov-19, Can-19PRL, *Can-19JPhysA, Hamazaki-20, Sa-20JPhysA, Akemann-19, Sa-20, Wang-20, Xu-21, GarciaGarcia-22PRL, JiachenLi-21, *JiachenLi-24, Tarnowski-21, Cornelius-22, GarciaGarcia-22PRX, Prasad-22, Sa-22SYK, Kulkarni-22SYK, GJ-23, *GJ-24ETH, Xiao-22, *Xiao-24HE, Shivam-22, Ghosh-22, Costa-23, Sa-23, Kawabata-23, Zhou-24, Ferrari-25, Kawabata-23SVD, Richter-25, Wold-25, Li-Wang-Liu-25, Kawabata-Ryu-26review, Sa-Ribeiro-Denisov-26review}. 
A variety of practical diagnostics of complex spectral correlations have been developed, such as complex spacing ratios~\cite{Sa-20} and dissipative spectral form factors~\cite{JiachenLi-21}.
Random-matrix models of Lindbladians have also been introduced to capture generic features of nonintegrable open quantum many-body systems~\cite{Denisov-19, Can-19JPhysA}.
Moreover, non-Hermiticity enlarges the possible symmetry structures beyond those of Hermitian Hamiltonians~\cite{Wigner-51, *Wigner-58, Dyson-62, AZ-97}, 
and the resulting extended universality classes have also been systematically classified~\cite{Bernard-LeClair-02, KSUS-19}. 
These developments have established the complex spectral statistics as an essential tool for diagnosing dissipative quantum chaos.

Nevertheless, recent studies have revealed that the Grobe-Haake-Sommers correspondence can fail~\cite{Villasenor-24, Mondal-25, Griffith-25, Villasenor-25, Lumia-26, Corps-26}.
Specifically, numerical studies of the open Dicke model have shown that the bulk complex spectrum can exhibit non-Hermitian random-matrix correlations even when the corresponding semiclassical dynamics approaches a regular attractor~\cite{Villasenor-24}.  
A systematic reconsideration of the dissipative kicked top has also found a similar mismatch over broad parameter regions~\cite{Villasenor-25}. 
These counterexamples demonstrate that the bulk random-matrix correlations are insufficient for characterizing chaos in the corresponding semiclassical dynamics. 
This breakdown has motivated alternative diagnostics based directly on the dynamics or steady state.  
For example, the early-time growth and long-time saturation of entropy, as well as out-of-time-order correlation functions, have been proposed to distinguish transient chaos from persistent long-time chaos~\cite{Mondal-25}.  
The spectral statistics of the steady-state density matrix have also been proposed to capture the regular-chaotic distinction that remains invisible in the bulk Liouvillian spectrum~\cite{Griffith-25}. 
Still, the general characterization of dissipative quantum chaos remains elusive. 
In particular, the recent discussion has implicitly framed the problem as a choice between complex spectral statistics and dynamical diagnostics. 
However, it remains unclear whether the observed failure is intrinsic to the spectral characterization itself.

\subsection{Overview}

In this work, we argue that the complex spectrum of Liouvillians should be analyzed with respect to the relevant dynamical timescale and that the long-time spectral statistics can reveal signatures of dissipative quantum chaos in the asymptotic dynamics.
For a Liouvillian eigenvalue represented as $\lambda=-\gamma+\ii\omega$, 
the real part determines the decay rate $\gamma$, 
and the imaginary part determines the oscillation frequency $\omega$.  
Although eigenmodes with large decay rates can influence transient or intermediate dynamics, 
their contributions are exponentially suppressed at long times.  
The asymptotic long-time dynamics toward the steady state is governed only by a sparse subset of eigenmodes with the smallest decay rates.
Consequently, the spectral bulk and the spectral region near the steady state encode different temporal regimes and need not exhibit the same correlations.

This temporal hierarchy shows a fundamental difference from isolated quantum systems.  
Under unitary time evolution, energy eigenstates do not decay, and an extensive number of eigenstates within the given energy window can contribute even at long times.  
Accordingly, spectral statistics in the bulk of the energy spectrum characterize the thermal equilibrium, 
underlying the Bohigas-Giannoni-Schmit and Berry-Tabor conjectures.
In open quantum systems, by contrast, most Liouvillian eigenmodes no longer contribute to the dynamics after their characteristic relaxation times.
Only the modes sufficiently close to the imaginary axis survive into the late-time regime.  
The conventional complex spectral statistics, which sample a macroscopic portion of the spectral bulk, mainly characterize transient mixing and need not capture the long-time relaxation dynamics.

From this perspective, the recent counterexamples do not necessarily invalidate Liouvillian spectral statistics as a diagnostic of dissipative quantum chaos.  
Instead, they may reflect a mismatch between the dynamical timescale of interest and the spectral region under consideration.
To clarify this,
we introduce timescale-resolved spectral statistics in which complex eigenmodes are selected according to their decay rates,
with particular focus on the long-time regime.
In Secs.~\ref{sec: random Lindbladians} and \ref{sec: MSS},
we investigate the normalized spectral gap between the steady state and the slowest-decaying mode, 
as well as the gap ratio involving the two smallest nonzero decay rates.
In Secs.~\ref{sec: GHS} and \ref{sec: dimer},
we select spectral windows according to decay rates and measure local eigenvalue spacings in the complex plane.
In each case, we probe the level repulsion among long-lived modes through the suppression of small gaps or spacing ratios.

This idea also parallels the semiclassical foundation of spectral diagnostics in isolated systems~\cite{Gutzwiller-71, Hannay-84, Berry-85, Sieber-01, Muller-04, *Muller-05}.  
The trace formulas relate the spectrum of a closed quantum system to periodic trajectories in its semiclassical limit,
allowing correlations between chaotic trajectories to appear as quantum level repulsion.  
Similarly, the correlations associated with long-time chaotic dynamics in open systems should be imprinted on the spectral fluctuations of long-lived modes.  
From this viewpoint, a chaotic asymptotic attractor is expected to generate repulsive correlations among slow decay modes, 
whereas regular asymptotic dynamics should allow substantially weaker correlations.  

The relevant spectral region is qualitatively different from the bulk spectrum familiar from isolated quantum chaos.  
The steady-state eigenvalue is pinned by trace preservation, and the nearby eigenvalues form a constrained spectral edge. 
Accordingly, the strong universality found in the bulk of Hermitian or non-Hermitian random matrices should not necessarily be expected at this steady-state edge.  
Specifically, the long-time statistics for the chaotic dynamics need not coincide quantitatively with the bulk statistics of any standard random-matrix ensemble.  
A more robust signature of chaos is the presence of level repulsion. 
The entire probability distributions may thus depend on microscopic details,
which can be viewed as a manifestation of the diversity of dissipative quantum chaos.

We first test this idea using random Lindbladians constructed from random jump operators~\cite{Denisov-19, Can-19JPhysA}. 
We find that generic non-Hermitian random dissipators exhibit clear suppression of small gaps and gap ratios near the steady state, 
demonstrating nontrivial correlations among their longest-lived decay modes. 
The resulting probability distributions depend on symmetry and differ from the familiar bulk random-matrix statistics, 
consistent with the special nature of the steady-state spectral edge.  
Remarkably, similar long-time correlations also arise in a model where nonintegrability is introduced mainly through a random Hamiltonian rather than a fully random dissipator.  
This agreement across distinct microscopic constructions suggests that slow-mode level repulsion can be a robust feature of nonintegrable open quantum dynamics, 
even though the full distributions may not be universal.

We further investigate another random Lindbladian model in which transient and long-time chaos can be controlled independently~\cite{Mondal-25}.
A projection selectively protects the states that dominate the regular steady state while leaving most of the random Hamiltonian mixing intact.  
We demonstrate that the long-time spectral statistics change from repulsive to nonrepulsive, 
although the bulk statistics remain unchanged.  
Different regions of the same Liouvillian spectrum hence encode distinct signatures of transient and long-time dynamics.  
This result shows that the inability of bulk statistics to identify long-time chaos does not imply the failure of spectral diagnostics.

We also revisit the dissipative kicked top that originally motivated the Grobe-Haake-Sommers correspondence~\cite{Grobe-88}.
This model provides a complementary test because it possesses a controlled semiclassical limit with regular and chaotic attractors.
As discussed above, recent work has identified a regime in which the corresponding semiclassical dynamics remains regular despite the random-matrix statistics in the spectral bulk~\cite{Villasenor-25}.
Here, we extend our analysis of the long-time spectral statistics from random models to this dissipative kicked top. 
Specifically, we find that its spacing-ratio distribution in the long-time spectral window follows the Ginibre statistics of non-Hermitian random matrices in the semiclassically chaotic regime and the complex Poisson statistics in the semiclassically regular regime.
As the kick strength increases,
the long-time spectral statistics track changes in the semiclassical dynamics more closely than the conventional bulk spectral statistics.
We further test this timescale-resolved quantum-classical correspondence in a dissipative quantum spin dimer as a complementary autonomous model.

In summary, our results establish a timescale-resolved perspective on dissipative quantum chaos.  
Complex spectral statistics do not provide a single, timescale-independent diagnosis of chaos in open quantum systems.  
Instead, different spectral regions encode different dynamical regimes.  
While bulk spectral correlations can characterize transient chaos, 
spectral correlations among the leading decay modes can distinguish between chaotic and regular dynamics at long times. 
Resolving the Liouvillian spectrum according to decay timescales thus reveals signatures of the asymptotic semiclassical dynamics that remain hidden in the conventional bulk spectral statistics.
This perspective reconciles the utility of complex spectral statistics with their recently identified limitations and opens a way toward a more refined characterization of quantum chaos in open systems.

The rest of this work is organized as follows.  
In Sec.~\ref{sec: general}, 
we formulate timescale-resolved Liouvillian spectral statistics and introduce the long-time gap and gap-ratio statistics.  
We also discuss the scope and limitations of the eigenvalue-based approach.  
In Sec.~\ref{sec: random Lindbladians}, 
we establish long-time spectral benchmarks using random Lindbladians and demonstrate level repulsion near the steady state.  
In Sec.~\ref{sec: MSS}, 
we study a model in which transient and long-time chaos can be separated and show that the long-time spectral statistics detect a change that remains invisible in the spectral bulk.  
In Sec.~\ref{sec: GHS}, 
we revisit the dissipative kicked top and compare the timescale-resolved spectral statistics with its semiclassical regular and chaotic dynamics.
In Sec.~\ref{sec: dimer},
we investigate an autonomous dissipative spin dimer and compare its spectral statistics with the underlying semiclassical dynamics.
In Sec.~\ref{sec: conclusion},
we discuss the implications, limitations, and possible extensions of our framework.  
In Appendix~\ref{appendix: SVD},
we present the complementary singular-value statistics. 
In Appendix~\ref{appendix: symmetrized},
we investigate the spectral statistics of symmetrized Lindbladians.  
In Appendix~\ref{appendix: exact},
we derive the exact gap and gap-ratio distributions for Hermitian random jump operators.

\section{Timescale-resolved spectral statistics}
	\label{sec: general}

In general, the evolution of an open quantum system is described by a completely positive and trace-preserving map acting on a density matrix $\rho$.  
When the evolution admits a
time-local representation, it can be written as
\begin{equation}
    \frac{d\rho}{dt}
    =
    \mathcal{L} [\rho],
    \label{eq:time_local_master_equation}
\end{equation}
where $\mathcal{L}$ is conventionally referred to as a Liouvillian.
In this work, we focus primarily on time-independent Markovian dynamics,
generated by a Lindbladian
\cite{GKS-76, Lindblad-76, Nielsen-textbook, Breuer-textbook, Rivas-textbook},
\begin{equation}
    \mathcal{L}[\rho]
    \coloneqq
    -\ii[H,\rho]
    +
    \sum_{\mu}
    \left(
        L_{\mu}\rho L_{\mu}^{\dagger}
        -
        \frac{1}{2}
        \left\{
            L_{\mu}^{\dagger}L_{\mu},\rho
        \right\}
    \right).
    \label{eq:lindblad_equation}
\end{equation}
Here and throughout, we set $\hbar=1$.  
The Hermitian Hamiltonian $H$
generates coherent dynamics, while the jump operators $L_{\mu}$ describe
memoryless dissipative channels.

The Lindblad framework does not exhaust all possible open quantum dynamics.
Nevertheless, it provides a broad and physically relevant setting to address dissipative quantum chaos. 
The Lindblad dynamics is realized or engineered in a variety of quantum optical, atomic, solid-state, and quantum-information platforms.  
Moreover, several interacting Lindblad systems possess controlled semiclassical limits in which the asymptotic dynamics exhibits fixed-point attractors, limit cycles, and strange chaotic attractors (see Secs.~\ref{sec: GHS} and \ref{sec: dimer}).
Therefore, Lindbladians provide a sufficiently general setup in which an intrinsically quantum diagnostic can be compared directly with an independently established semiclassical distinction between regular and chaotic motion.

When a controlled semiclassical limit exists, we use the asymptotic semiclassical dynamics as a defining signature of dissipative quantum chaos.  
In particular, we call a parameter regime chaotic when the limiting semiclassical dynamics exhibits chaos, as diagnosed, for example, by a positive maximal Lyapunov exponent and a strange attractor.  
This definition has limited scope since many interacting quantum systems lack a clear semiclassical limit.  
A useful quantum diagnostic should then meet two requirements.  
First, it should reproduce the regular-chaotic distinction whenever an appropriate semiclassical limit is available.  
Second, it should be computable solely from the given Lindbladian, 
so that it remains meaningful even in quantum systems without such a semiclassical limit.  
The purpose of this work is to introduce and investigate such intrinsic diagnostics for the long-time regime of open quantum dynamics.

\subsection{From the Grobe-Haake-Sommers conjecture to a timescale-resolved perspective}
    \label{subsec:GHS_to_timescale}

For isolated quantum systems, the Bohigas-Giannoni-Schmit conjecture relates a chaotic semiclassical limit to the Wigner-Dyson statistics of the energy spectrum of quantum Hamiltonians~\cite{BGS-84}, 
whereas the Berry-Tabor conjecture relates a classically integrable limit to the Poisson statistics~\cite{Berry-Tabor-77}.
Semiclassically, quantum spectral correlations are related to correlations among classical periodic trajectories through trace formulas~\cite{Haake-textbook}.  
The correlated structure of unstable trajectories in a chaotic classical system is thereby encoded quantum mechanically in level repulsion and spectral rigidity.

Grobe, Haake, and Sommers proposed an extension of this
correspondence to dissipative systems~\cite{Grobe-88}.
According to their conjecture, the complex spectrum of a quantum generator with chaotic dissipative semiclassical dynamics exhibits the spectral correlations of non-Hermitian random matrices (i.e., Ginibre statistics~\cite{Ginibre-65}), 
whereas regular dissipative dynamics is associated with complex Poisson statistics. 
The most widely used implementations sample generic complex eigenvalues away from spectral edges and other special regions.
Such a choice can be mathematically natural from the perspective of non-Hermitian random matrix theory, 
since especially clean universal statistics often emerge in the spectral bulk~\cite{Mehta-textbook, Haake-textbook, Byun-Forrester-textbook}.  
However, it neglects an essential dynamical structure of the Liouvillian spectrum.  
Unlike the real energy spectrum of isolated quantum systems, the complex Liouvillian spectrum is intrinsically organized by decay
timescales.  
Generic bulk modes and modes close to the steady state need not characterize the same temporal regime of the open quantum dynamics.

This distinction has become particularly important in light of recent results demonstrating that the original Grobe-Haake-Sommers correspondence is not necessarily applicable~\cite{Villasenor-24, Villasenor-25}.
Even when the asymptotic semiclassical dynamics is regular, the random-matrix bulk correlations may arise.
Moreover, systems with transient chaos and systems with persistent long-time chaos can share essentially the same random-matrix bulk statistics~\cite{Mondal-25}.
In such cases, the bulk statistics appear to be associated with rapid early-time entropy growth, but do not distinguish different asymptotic regimes.  
These observations have been interpreted as evidence that Liouvillian spectral statistics cannot characterize dissipative quantum chaos.

\begin{figure}[t]
\centering
\includegraphics[width=0.8\linewidth]{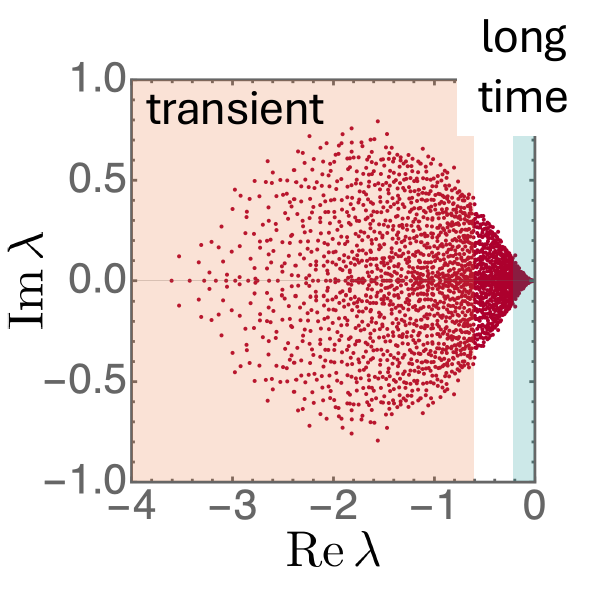} 
\caption{Complex spectrum of a random Lindbladian.
The Hamiltonian is set to zero.
The jump operator is a $50 \times 50$ non-Hermitian random matrix drawn from the Ginibre unitary ensemble, with the spectral radius normalized to unity.
The long-time spectral window around the steady state $\lambda = 0$ (blue region) is separated from the transient spectral window characterized by larger decay rates (red region).}	
    \label{fig:timescale_resolved_statistics}
\end{figure}

In this work, we argue that the failure of the bulk spectral statistics to distinguish two long-time regimes may not imply the failure of spectral statistics itself.  
Rather, it indicates a mismatch between the spectral region being sampled and the relevant dynamical timescale (see Fig.~\ref{fig:timescale_resolved_statistics}).  
The spectral bulk is composed mainly of modes that decay on microscopic or intermediate timescales.  
The final stages of relaxation are governed by a different part of the same spectrum: 
the long-lived modes near the steady-state eigenvalue.  
The statistics of these two spectral regions need not be locked to one another and, as demonstrated below, can vary independently.
This observation motivates a timescale-resolved formulation of Liouvillian spectral statistics.
Instead of assigning a single set of spectral statistics to the entire generator, 
we associate spectral statistics with a selected range of decay rates.  
The conventional bulk statistics and the long-time statistics introduced below then probe distinct temporal regimes of the open quantum dynamics.

\subsection{Complex spectra and dynamical timescales}
\label{subsec:complex_spectra_timescales}

In a finite-dimensional Lindbladian, 
all eigenvalues lie in the left half of the complex plane.  
For each eigenvalue
$\lambda_{\alpha} \in \mathbb{C}$, we introduce the decay rate $\gamma_\alpha$ and oscillation frequency $\omega_\alpha$ by
\begin{equation}
    \gamma_{\alpha}
    \coloneqq
    -\operatorname{Re}\lambda_{\alpha}
    \geq 0,
    \qquad
    \omega_{\alpha}
    \coloneqq
    \operatorname{Im}\lambda_{\alpha}.
    \label{eq:decay_rate_frequency}
\end{equation}
Trace preservation guarantees at least one zero eigenvalue.  
Unless stated otherwise, we consider Lindbladians with a unique steady state $\rho_{\rm ss}$,
\begin{equation}
    \mathcal{L}[\rho_{\mathrm{ss}}]
    =
    0,
    \qquad
    \lambda_{0}=0.
    \label{eq:stationary_state}
\end{equation}
At fixed finite system size, the density matrix of such a relaxing system approaches the steady state as $t \to \infty$.
Throughout this work, the long-time dynamics refers to the late-time relaxation regime and, when appropriate, to its semiclassical limit, in which a family of decay rates may approach zero and nontrivial asymptotic dynamics may emerge.
 
We introduce right and left eigenoperators through
\begin{equation}
    \mathcal{L}[R_{\alpha}]
    =
    \lambda_{\alpha}R_{\alpha},
    \qquad
    \mathcal{L}^{\dagger}[L_{\alpha}]
    =
    \lambda_{\alpha}^{*}L_{\alpha},
    \label{eq:left_right_eigenoperators}
\end{equation}
and choose the biorthogonal normalization~\cite{Brody-14}
\begin{equation}
    \operatorname{Tr}
    \left(
        L_{\alpha}^{\dagger}R_{\beta}
    \right)
    =
    \delta_{\alpha\beta}.
    \label{eq:biorthogonal_normalization}
\end{equation}
For clarity, we assume that $\mathcal{L}$ is diagonalizable. 
The time evolution can then be expanded as
\begin{equation}
    \rho(t)
    =
    \rho_{\mathrm{ss}}
    +
    \sum_{\alpha\neq0}
    c_{\alpha}
    e^{-\gamma_{\alpha}t}
    e^{\ii\omega_{\alpha}t}
    R_{\alpha},
    \label{eq:mode_expansion}
\end{equation}
with
\begin{equation}
    c_{\alpha}
    \coloneqq
    \operatorname{Tr}
    \left[
        L_{\alpha}^{\dagger}
        \left(
            \rho(0)-\rho_{\mathrm{ss}}
        \right)
    \right].
    \label{eq:mode_coefficient}
\end{equation}
Equation~\eqref{eq:mode_expansion} makes the temporal hierarchy of the complex spectrum manifest.  
At an observation time $t$, modes satisfying $\gamma_{\alpha}t\gg1$ are exponentially suppressed, 
while modes with $\gamma_{\alpha}t\lesssim1$ can still contribute.
The spectral bulk, whose eigenvalues typically have decay rates comparable to microscopic relaxation scales, 
can therefore control transient mixing without determining the final stages of relaxation.  
Conversely, the eigenvalues closest to the imaginary axis govern the long-time approach to the steady state.
We note that this timescale ordering describes the asymptotic hierarchy at fixed finite size.
The time required to reach this regime can also depend on nonnormality and the associated weights $c_\alpha$ (see also Sec.~\ref{subsec:scope_spectral_approach}).

We illustrate this distinction in Fig.~\ref{fig:timescale_resolved_statistics}.  
A typical nonintegrable Lindbladian exhibits a two-dimensional cloud of complex eigenvalues, 
akin to Girko's circular law for non-Hermitian random matrices~\cite{Girko-85},
in addition to a stationary eigenvalue pinned at the origin.
The conventional bulk statistics sample generic eigenvalues in the interior of this cloud.  
By contrast, the long-time statistics sample the sparse set of eigenvalues whose real parts are closest to zero.  
Although both sets belong to the same complex spectrum, they govern different timescales.

The Liouvillian spectrum governing the relaxation dynamics differs from the spectrum of the steady-state density matrix $\rho_{\mathrm{ss}}$ itself.  
Spectral statistics of $\rho_{\mathrm{ss}}$, 
or equivalently of an effective Hermitian operator $H_{\mathrm{eff}}$
defined through $\rho_{\mathrm{ss}} \propto e^{-H_{\mathrm{eff}}}$,
can characterize the internal structure of the steady state~\cite{Prosen-13, Sa-20JPhysA, Richter-25, Griffith-25}.
Our focus is instead the spectrum of the generator $\mathcal{L}$ close to $\lambda=0$, 
which determines how the steady state is approached.
These two spectral problems address complementary physical questions.
It is also notable that the relaxation time increases with the system size for gapless Lindbladians.
In the infinite-size limit, which can coincide with the semiclassical limit, the relaxation time diverges, so that the steady state is not reached on any finite timescale.
In such cases, the long-time dynamics studied in this work should become particularly relevant for characterizing  dissipative quantum chaos.

\subsection{Long-time level repulsion as a signature of chaos}
\label{subsec:long_time_repulsion}

The preceding dynamical decomposition suggests a direct refinement of the usual spectral approach to quantum chaos.  
In isolated chaotic systems,
correlations among semiclassical trajectories are reflected in repulsion among quantum energy levels.  
For the dissipative systems considered here,
we classify the semiclassical dynamics as regular or chaotic according to the motion that persists after the transient dynamics decays.  
Therefore, the quantum modes relevant to this comparison are not generic rapidly decaying bulk modes, 
but the long-lived modes controlling the late-time evolution.
If chaotic asymptotic mixing induces correlations among these long-lived modes in the semiclassical limit, 
we expect those correlations to manifest themselves as repulsion among the corresponding Liouvillian eigenvalues.  

In other words, our working hypothesis is that the chaotic long-time dynamics gives rise to the level repulsion among slowly decaying Liouvillian modes,
whereas regular asymptotic dynamics is expected to exhibit substantially weaker correlations or clustering among the slow decay scales.
Notably, Hamiltonian chaos in isolated quantum systems also manifests itself in the long-time dynamics.
In isolated quantum systems, however, all the eigenstates contribute to the equilibrium steady state, 
and accordingly, the bulk spectral statistics provide a basis for characterizing quantum chaos.
By contrast, in open quantum systems, the long-time dynamics is governed not by the full set of eigenmodes but solely by a restricted subset of eigenmodes with small decay rates.

Non-Hermitian random matrices provide natural benchmarks for the spectral statistics of maximally nonintegrable systems.  
Nevertheless, the long-time spectral statistics of physical Lindbladians need not coincide with the bulk statistics of non-Hermitian random matrices.
The region near $\lambda=0$ is a constrained spectral edge rather than a generic bulk point.  
The steady-state eigenvalue is pinned at the origin and the surrounding spectrum can be affected by fundamental properties of Lindbladians, 
such as complete positivity and trace preservation, 
as well as additional symmetry and conservation laws.  
Consequently, the universality characteristic of the spectral bulk should not necessarily be expected around the steady state.
Indeed, as illustrated in Secs.~\ref{sec: random Lindbladians} and \ref{sec: MSS},
the gap distributions introduced below can depend on the specific structure of the Lindbladians.
In such cases, 
a more robust signature of the long-time level repulsion is the suppression of small separations among the relevant slow decay scales,
relative to regular or uncorrelated reference dynamics.
Meanwhile, a spectral window containing many slowly decaying modes also allows us to probe local spectral correlations.
These local spacing statistics can conform to the random-matrix statistics even when the first few decay rates exhibit different distributions,
as discussed in Secs.~\ref{sec: GHS} and \ref{sec: dimer}.

\subsection{Timescale-resolved spectral windows}
\label{subsec:timescale_windows}

We now formulate the timescale-resolved construction more precisely.
For two decay-rate cutoffs
$0\leq\Gamma_{-}<\Gamma_{+}$, we define a spectral window by
\begin{equation}
    \mathcal{W}_{\Gamma_{-},\Gamma_{+}}
    \coloneqq
    \left\{
        \lambda_{\alpha}
        \,:\,
        \Gamma_{-}
        <
        \gamma_{\alpha}
        \leq
        \Gamma_{+}
    \right\}.
    \label{eq:general_spectral_window}
\end{equation}
Since the characteristic decay time of a decaying eigenmode is $\tau_\alpha = 1/\gamma_{\alpha}$, 
the modes in this window have characteristic decay times in the range
\begin{equation}
    \frac{1}{\Gamma_{+}}
    \leq
    \tau_{\alpha}
    <
    \frac{1}{\Gamma_{-}}.
    \label{eq:window_time_range}
\end{equation} 
Spectral observables evaluated within
$\mathcal{W}_{\Gamma_{-},\Gamma_{+}}$ then probe correlations among modes associated with this range of dynamical timescales.
The long-time spectral window is the cumulative window adjacent to the steady state,
\begin{equation}
    \mathcal{W}_{\Gamma}^{\mathrm{LT}}
    \coloneqq
    \mathcal{W}_{0,\Gamma}
    =
    \left\{
        \lambda_{\alpha}
        \,:\,
        0
        <
        \gamma_{\alpha}
        \leq
        \Gamma
    \right\}.
    \label{eq:long_time_spectral_window}
\end{equation}
This spectral window selects modes with decay times $\tau_{\alpha}\geq 1/\Gamma$ and hence probes the dynamics on timescales $t \gtrsim 1/\Gamma$.
The conventional bulk statistics sample a window centered around typical decay rates, 
while the long-time statistics sample a window whose upper boundary $\Gamma$ lies close to zero.
We explicitly investigate the spacing-ratio distributions within the long-time spectral windows for a dissipative kicked top in Sec.~\ref{sec: GHS} and a dissipative spin dimer in Sec.~\ref{sec: dimer}.

\subsection{Gap and gap-ratio statistics}
    \label{subsec:gap_statistics_definition}

Infinite-dimensional gapless Lindbladians support infinitely many decaying modes within the long-time spectral window.
By contrast, in finite-dimensional Lindbladians, only a handful of eigenmodes may appear within this window,
making statistical calculations challenging in practice.
Consequently, it can be useful to focus on the simplest implementation of the long-time limit:
the statistics of the first few nonstationary decay rates. 
Nevertheless, it should be noted that any conventional spectral observable can in principle be evaluated within a timescale-resolved window. 
In Secs.~\ref{sec: GHS} and \ref{sec: dimer}, 
we illustrate this approach by evaluating complex spacing ratios~\cite{Sa-20} within selected ranges of dynamical timescales.
Other potentially informative spectral quantities include spectral form factors~\cite{Can-19JPhysA, JiachenLi-21, KKLNR-23, Zhou-24}.

Hermiticity preservation implies that nonreal Lindbladian eigenvalues occur in complex-conjugate pairs.
The two modes in each pair have the same decay rate and opposite oscillation frequencies.
Here, we count a symmetry-enforced conjugate pair as one decay multiplet rather than interpreting its equal
real parts as accidental level clustering.
After resolving these symmetry-enforced structures, we order the distinct decay rates as
\begin{equation}
    0
    =
    \gamma_{0}
    <
    \gamma_{1}
    <
    \gamma_{2}
    <
    \cdots .
    \label{eq:ordered_decay_rates}
\end{equation}
The Liouvillian gap is defined by
\begin{equation}
    \Delta
    \coloneqq
    \gamma_{1}
    =
    -\operatorname{Re}\lambda_{1},
    \label{eq:liouvillian_gap}
\end{equation}
and the second-smallest different nonzero decay rate by
\begin{equation}
    \Delta'
    \coloneqq
    \gamma_{2}
    =
    -\operatorname{Re}\lambda_{2},
    \qquad
    \Delta'>\Delta>0.
    \label{eq:second_decay_rate}
\end{equation}

The long-time spectral correlations should be encoded in the statistics of $\Delta$ and $\Delta'$.
The mean gap $\braket{\Delta}$ depends on microscopic relaxation scales and is generally nonuniversal.  
Accordingly, we consider the normalized gap
\begin{equation}
    \frac{\Delta}{\langle\Delta\rangle},
    \label{eq:normalized_gap}
\end{equation}
and its probability distribution,  
where $\braket{\cdots}$ denotes the ensemble average.  
As a useful scalar measure,
we quantify gap fluctuations by the relative gap variance,
defined by
\begin{equation}
    \mathcal{V}_{\Delta}
    \coloneqq
    \frac{
        \left\langle
            (\delta\Delta)^{2}
        \right\rangle
    }
    {\langle\Delta\rangle^{2}}
    =
    \frac{\langle\Delta^{2}\rangle}
    {\langle\Delta\rangle^{2}}
    -1,
    \label{eq:relative_gap_variance}
\end{equation}
with $\delta \Delta \coloneqq \Delta - \braket{\Delta}$.
In general, a narrow gap distribution exhibiting suppression at small gaps has smaller relative fluctuations than an uncorrelated distribution.

The vanishing probability density near $\Delta = 0$ signifies the level repulsion around the steady state, 
reminiscent of that found in Hermitian disordered systems in chiral~\cite{Gade-91, *Gade-93, Verbaarschot-94} or Bogoliubov-de Gennes~\cite{AZ-97} classes, 
as well as in non-Hermitian disordered systems~\cite{Xiao-22, Xiao-24HE}.
In these systems, symmetry makes the spectral origin a distinguished point in the spectrum and gives rise to the universal spectral correlations in its vicinity, which can be manifested, for example, in the universal suppression or enhancement of the density of states near the origin.
By contrast, in the Lindbladian setting considered here, the steady state is pinned at the spectral origin solely by trace preservation.
Although this constraint should still be relevant to the emergence of level repulsion, the resulting level repulsion may be less universal.

Furthermore, to compare the first two intervals without introducing an overall spectral scale, we define the edge gap ratio by
\begin{equation}
    r
    \coloneqq
    \min
    \left(
        \frac{\Delta'-\Delta}{\Delta},
        \frac{\Delta}{\Delta'-\Delta}
    \right)
    \in[0,1].
    \label{eq:edge_gap_ratio}
\end{equation}
While we introduce this ratio in a similar spirit to level-spacing ratios in Hermitian disordered systems~\cite{Oganesyan-07, Atas-13}, 
the ratio considered here captures the level repulsion in the long-time regime of the open quantum dynamics.
Indeed, the limit $r\rightarrow0$ occurs when either the interval between the steady and slowest-decaying modes or that between the slowest- and next-slowest-decaying modes vanishes.  
The level repulsion among the long-time decay scales is then reflected in the suppression of the probability density near $r=0$.  
We examine the full probability distribution and use its mean $\braket{r}$ as a convenient quantitative measure.

For reference, suppose that the two intervals $\Delta$ and $\Delta' - \Delta$ are independent and identically distributed variables, 
as expected for integrable Lindbladians.
The normalized gap $\Delta/\braket{\Delta}$ then follows the one-dimensional Poisson distribution
\begin{equation}
    P^{\mathrm{P}}_\Delta \left( \Delta/\braket{\Delta}\right) = e^{-\Delta/\braket{\Delta}},
    \qquad
    \mathcal{V}_{\Delta} = 1.
    \label{eq:poisson_gap}
\end{equation}
The corresponding gap-ratio distribution is~\cite{Atas-13}
\begin{equation}
    P^{\mathrm{P}}_r (r)
    =
    \frac{2}{(1+r)^{2}},
    \qquad
    \braket{r} = 2\log2-1.
    \label{eq:poisson_gap_ratio}
\end{equation}
Deviations from these Poisson statistics may imply level repulsion in the long-time regime.

Notably, determining the probability distributions of $\Delta$ and $\Delta'$ necessitates a statistical ensemble, 
although an individual finite-dimensional Lindbladian provides only a single set of leading decay rates.  
When randomness is intrinsic to the model under consideration, 
as in the random Lindbladians in Secs.~\ref{sec: random Lindbladians} and \ref{sec: MSS},
the relevant statistics are obtained directly from independent realizations drawn from the prescribed ensemble.  
For a Lindbladian without randomness, 
we instead construct a statistical ensemble by introducing weak random perturbations to its microscopic couplings.  
This approach is in a similar spirit to the original work by Grobe, Haake, and Sommers~\cite{Grobe-88}.
Such auxiliary randomness lifts accidental degeneracies and samples nearby long-time spectral configurations,
providing a statistical probe of the underlying chaotic or regular dynamics.
When the long-time spectrum becomes increasingly dense in the semiclassical limit, 
this perturbed statistical ensemble can also be regarded as a finite-size approximation to sampling the limiting system.  
We present concrete implementations of this procedure in Secs.~\ref{sec: GHS} and \ref{sec: dimer}.

Ordering the eigenvalues by $\gamma_{\alpha}$ as in Eq.~\eqref{eq:ordered_decay_rates} amounts to projecting the complex spectrum onto the decay-rate axis (real axis).  
However, an eigenmode can be close to the steady state in decay rate while remaining far from $\lambda = 0$ in the complex plane when its oscillation frequency $\left|\omega_{\alpha}\right|$ is large. 
Consequently, small projected spacings do not necessarily imply a small complex-plane distance between the eigenvalues associated with
$\gamma_{1}$ and $\gamma_{2}$.  
In general, the quantities $\Delta$ and $\Delta'$ thus characterize correlations and repulsion among decay rates, 
rather than unrestricted two-dimensional repulsion among complex eigenvalues.
Nevertheless, for typical chaotic or nonintegrable Lindbladians, 
this potential distinction may not be  significant for the leading decay modes.  
Their spectral support narrows upon approaching the steady-state eigenvalue $\lambda = 0$, 
and the eigenvalues with the smallest decay rates are concentrated near the real axis, with correspondingly small oscillation frequencies. 
For example, the lemon-shaped random-Lindbladian spectrum in Fig.~\ref{fig:timescale_resolved_statistics} illustrates this geometry: 
the complex spectral support becomes progressively narrower toward $\lambda=0$, 
so that the slowest modes also lie close to the steady state in the full complex plane. 
In this situation, the decay-rate gaps provide a meaningful measure for local level repulsion in the long-time spectral regime.  
For Lindbladians whose long-lived modes instead remain broadly dispersed along the imaginary direction, 
the decay-rate statistics can still characterize the hierarchy of relaxation timescales, 
although they should be supplemented by frequency-resolved or fully two-dimensional complex-spacing statistics (see Secs.~\ref{sec: GHS} and \ref{sec: dimer} for details).

\subsection{Scope of the spectral approach}
\label{subsec:scope_spectral_approach}

Our main analysis concerns the eigenvalue spectrum of the Lindbladian.
This focus addresses whether the failure of bulk Liouvillian statistics precludes an eigenvalue-based characterization of long-time dissipative quantum chaos.  
The results below show that this is not necessarily the case.
Indeed, a spectral characterization can reemerge once the statistics are resolved according to the relevant dynamical timescale.
Specifically, in Sec.~\ref{sec: random Lindbladians}, we show that random Lindbladians exhibit clear level repulsion at their stationary spectral edge and provide benchmarks for the chaotic long-time statistics.
In Sec.~\ref{sec: MSS}, we demonstrate that the spectral bulk can follow the random-matrix statistics while the long-time spectral statistics change from repulsive to nonrepulsive.  
In Secs.~\ref{sec: GHS} and \ref{sec: dimer},
we find that the long-time spectral statistics can distinguish between the semiclassically chaotic and regular regimes.
Thus, transient and long-time chaos can be elucidated within the spectrum itself.

Meanwhile, eigenvalues do not necessarily provide a complete description of the nonunitary dynamics.  
A nonnormal~\cite{Trefethen-Embree-textbook} Lindbladian possesses distinct left and right eigenoperators, whose nonorthogonality can strongly influence the transient amplification and spectral sensitivity, 
as exemplified by the non-Hermitian skin effect~\cite{Lee-16, MartinezAlvarez-18, YW-18-SSH, Kunst-18, Lee-Thomale-19, Yokomizo-19, Zhang-20, OKSS-20, Bergholtz-review, Okuma-Sato-review}. 
Nonnormality can also enhance the expansion coefficients in Eq.~\eqref{eq:mode_coefficient},
potentially slowing down the relaxation dynamics~\cite{Znidaric-15, Haga-21, Mori-20}.
More generally, quantum chaos in open systems can involve nontrivial statistical properties of eigenoperators in addition to correlations among eigenvalues. 
Chaotic phenomena originating specifically from eigenoperator nonorthogonality and
nonnormality lie beyond the scope of the present work and will be addressed elsewhere. 

For completeness, we investigate the statistics of singular values in Appendix~\ref{appendix: SVD} and those of the symmetrized Lindbladians in Appendix~\ref{appendix: symmetrized}. 
These quantities may incorporate aspects of the eigenoperator structure that are not directly encoded in complex eigenvalues and may provide a connection to eigenoperator-based diagnostics.  
In this work, however, we regard them as complementary probes and focus primarily on the eigenvalue statistics in the long-time regime.

\section{Random Lindbladians: 
Level repulsion near the steady state}
	\label{sec: random Lindbladians}

The timescale-resolved framework developed in Sec.~\ref{sec: general} suggests that generic nonintegrable Lindbladians should exhibit correlations among the slowly decaying modes near the steady state.
We begin by establishing reference statistics based on random Lindbladians. 
Random Lindbladians provide canonical ensembles of generic Markovian generators and play an important role in identifying universal spectral properties of open quantum systems~\cite{Denisov-19, Can-19JPhysA}.  
Since these ensembles have no natural semiclassical limit, 
they are particularly well suited to establishing intrinsic quantum benchmarks.

Our purpose here is not to infer a universal probability law applicable to arbitrary chaotic Lindbladians.  
As discussed in Sec.~\ref{sec: general}, 
the spectral edge near the steady state is constrained solely by trace preservation and not expected to exhibit the same degree of universality as the spectral bulk. 
Instead, we ask whether generic random Lindbladians exhibit level repulsion among their longest-lived decay modes.  
We find that random Lindbladians with genuinely non-Hermitian jump operators show clear suppression of small gaps and gap ratios.  
Moreover, the resulting distributions depend on symmetry and differ from the standard random-matrix statistics in the spectral bulk.

\subsection{Random Lindbladians}
\label{subsec:random_lindbladian_ensembles}

In the Lindbladian in Eq.~\eqref{eq:lindblad_equation},
we set the Hamiltonian to zero and consider a single $N \times N$ jump operator $L$.
The Lindbladian then acts on $N^2$-dimensional Liouville space.
We investigate the following three Gaussian ensembles of jump operators:
\begin{itemize}
    \item {\it Class A}.---$L$ is a non-Hermitian random matrix drawn from the Ginibre unitary ensemble~\cite{Ginibre-65}.

    \item {\it Class AI$^{\dag}$}.---$L$ is a non-Hermitian symmetric random matrix, satisfying $L^T = L$, drawn from the Gaussian ensemble~\cite{Hamazaki-20}.

    \item {\it Hermitian}.---$L$ is a Hermitian random matrix, satisfying $L^{\dag} = L$, drawn from the Gaussian unitary ensemble~\cite{Mehta-textbook, Haake-textbook}.
\end{itemize}
The first two ensembles represent generic non-Hermitian random dissipators, 
whereas the Hermitian ensemble serves as a natural reference for comparison.
The labels for the jump operators (i.e., ``A" and ``AI$^{\dag}$") refer to the 38-fold symmetry classification of non-Hermitian random matrices~\cite{KSUS-19}.
Additionally, the Lindbladian in each ensemble satisfies the Hermiticity-preserving constraint and hence respects modular-conjugation symmetry, 
which makes its complex spectrum symmetric with respect to the real axis.

For each ensemble and matrix dimension, we independently generate $10^{4}$ realizations and diagonalize the corresponding Lindbladians.
We then order the different decay rates and evaluate the gap and gap-ratio statistics from the two smallest nonzero decay rates, as described in Sec.~\ref{sec: general}.
In Fig.~\ref{fig:random_Lindblad},
we show the resulting distributions for $N=50$ and their finite-size
dependence for $N=10,20,30,40,50$.

\subsection{Gap statistics}

\begin{figure}[t]
\centering
\includegraphics[width=1.0\linewidth]{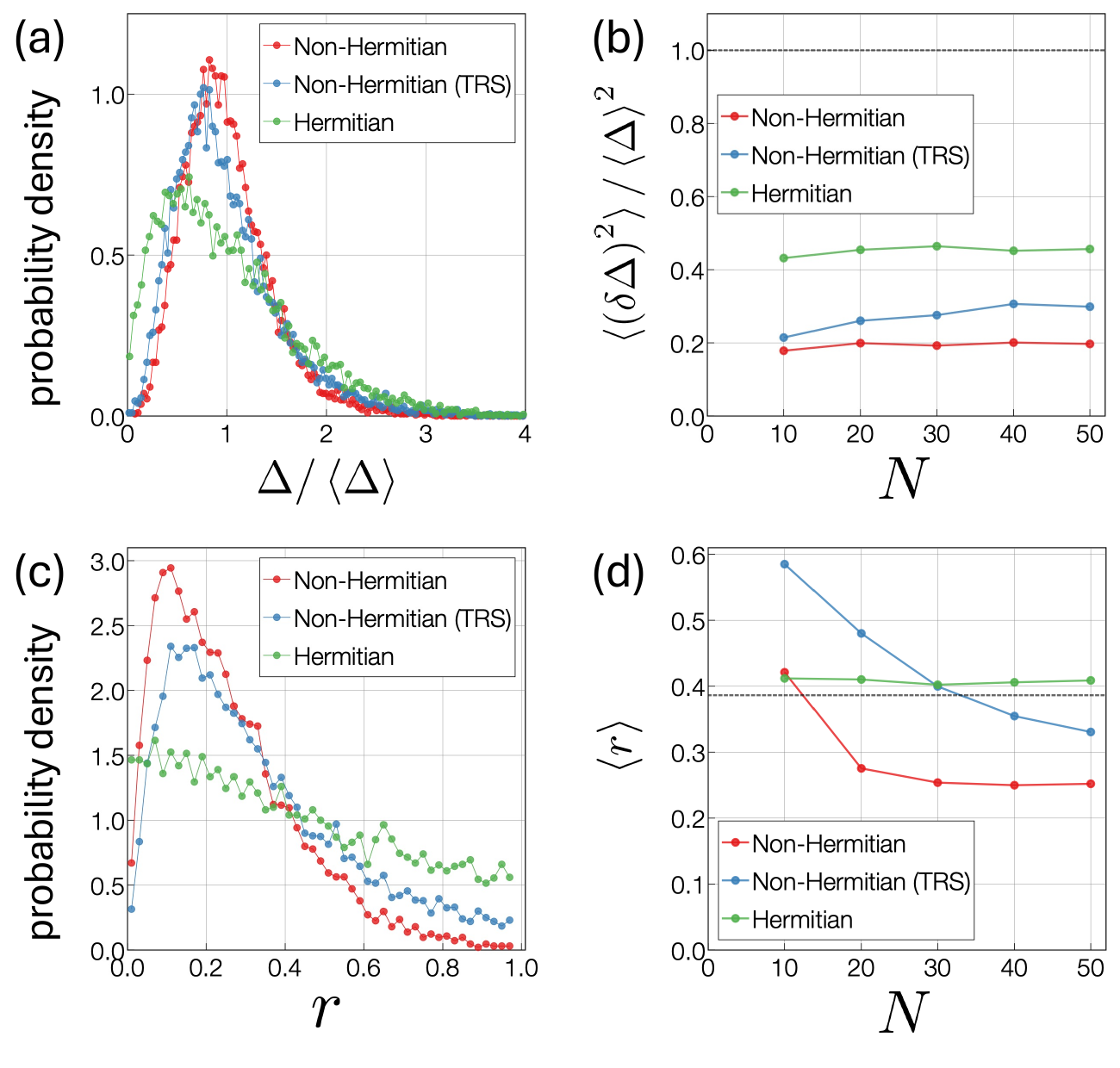} 
\caption{Long-time spectral statistics of random Lindbladians.
The Hamiltonian is set to zero.
The $N \times N$ jump operator is drawn from the Ginibre unitary ensemble of non-Hermitian random matrices (red), the Gaussian ensemble of non-Hermitian random matrices in class AI$^{\dag}$ (blue), or the Gaussian unitary ensemble of Hermitian random matrices (green).
The numerical data are averaged over $10^4$ independent realizations.
(a)~Probability density of the normalized gap $\Delta/\braket{\Delta}$ ($N=50$).
(b)~Relative gap variance $\braket{\left( \delta \Delta \right)^2}/\braket{\Delta}^2 = \braket{\Delta^2}/\braket{\Delta}^2 - 1$ as a function of $N$.
Black dashed line: Poisson value $\braket{\left( \delta \Delta \right)^2}/\braket{\Delta}^2 = 1$.
(c)~Probability density of the gap ratio $r$ ($N=50$).
(d)~Mean gap ratio $\braket{r}$ as a function of $N$.
Black dashed line: Poisson value $\braket{r} = 2\log 2 -1$.}	
    \label{fig:random_Lindblad}
\end{figure}

In Fig.~\ref{fig:random_Lindblad}\,(a), we show the probability density $P_{\Delta} (\Delta/\braket{\Delta})$ of the normalized gap $\Delta/\langle\Delta\rangle$.  
All the three ensembles exhibit pronounced suppression near $\Delta = 0$, 
in contrast to the Poisson statistics in Eq.~\eqref{eq:poisson_gap},
whose probability density remains nonzero at $\Delta = 0$.  
Thus, the slowest decay mode is unlikely to approach the steady state arbitrarily closely in these random ensembles.
The vanishing of $P_{\Delta} (\Delta/\braket{\Delta})$ near $\Delta=0$ can be interpreted as the level repulsion between the steady state and the slowest-decaying mode.  
Over the numerically accessible small-$\Delta$ regime, 
the onset of the gap
distribution is consistent with the algebraic form
\begin{equation}
    P_{\Delta} \left( \frac{\Delta}{\braket{\Delta}}\right)
    \propto
    \left( \frac{\Delta}{\braket{\Delta}}\right)^{\alpha} \quad \left( \frac{\Delta}{\braket{\Delta}}  \ll 1\right),
    \label{eq:random_lindbladian_gap_exponent}
\end{equation}
with the effective exponents
\begin{equation}
    \alpha
    =
    \begin{cases}
        2.5 \pm 0.3
        & (\text{class A}),
        \\
        1.8 \pm 0.1
        & (\text{class $\mathrm{AI}^{\dagger}$}),
        \\
        0.45 \pm 0.06
        & (\text{Hermitian}).
    \end{cases}
    \label{eq:random_lindbladian_gap_exponents}
\end{equation}
These finite-size estimates quantify the strength of the level repulsion at the steady-state spectral edge.
The narrowing of the gap distributions is also characterized by the relative gap variance $\mathcal{V}_{\Delta}$ defined in Eq.~\eqref{eq:relative_gap_variance}.
Figure~\ref{fig:random_Lindblad}\,(b) shows that $\mathcal{V}_{\Delta}$ is well below the Poisson value $\mathcal{V}_{\Delta}=1$ for all the three ensembles.  
Specifically, we obtain for $N=50$ (see also Table~\ref{tab: random Lindblad})
\begin{equation}
    \mathcal{V}_{\Delta}
    =
    \begin{cases}
        0.1970
        & (\text{class A}),
        \\
        0.2988
        & (\text{class $\mathrm{AI}^{\dagger}$}),
        \\
        0.4565
        & (\text{Hermitian}).
    \end{cases}
    \label{eq:random_lindbladian_gap_variances}
\end{equation}
The distribution for class A is the narrowest, 
followed by those for class AI$^{\dag}$ and the Hermitian case.
The relative gap variance depends only weakly on $N$ over the accessible range,
indicating that the observed suppression is not merely a small-matrix effect but is expected to persist even in the large-$N$ limit.

\begin{table}[t]
	\centering
	\caption{Relative gap variance $\braket{\left( \delta \Delta \right)^2}/\braket{\Delta}^2 = \braket{\Delta^2}/\braket{\Delta}^2 - 1$ and mean gap ratio $\braket{r}$.
    ``GUE" and ``GOE" denote the mean level-spacing ratios in the spectral bulk of Hermitian random matrices drawn from the Gaussian unitary and orthogonal ensembles, respectively~\cite{Atas-13}.
    ``Lindbladian" denotes the numerical values for each symmetry class obtained by averaging over $10^4$ independent realizations of $50 \times 50$ random jump operators.}
	\label{tab: random Lindblad}
     \begin{tabular}{ccc} \hline \hline
    ~~~Model~~~ & ~~~$\braket{\left( \delta \Delta \right)^2}/\braket{\Delta}^2$~~~ & ~~~$\braket{r}$~~~ \\ \hline
    Poisson & $1$ & $0.3863$ \\ \hline
    GUE & -- & $0.6027$ \\ 
    GOE & -- & $0.5359$ \\ \hline
    Lindbladian (class A) & $0.1970$ & $0.2520$ \\
    Lindbladian (class AI$^{\dag}$) & $0.2988$ & $0.3306$ \\
    Lindbladian (Hermitian) & $0.4565$ & $0.4087$ \\ \hline \hline
  \end{tabular}
\end{table}

\subsection{Gap-ratio statistics}

In Fig.~\ref{fig:random_Lindblad}\,(c), we show the probability density of the edge gap ratio $r$.  
For the two non-Hermitian jump ensembles, the probability density is strongly suppressed as $r\rightarrow0$.  
The numerical data in this regime are consistent with
\begin{equation}
    P_{r}(r)
    \propto
    r^{\beta}
    \quad
    \left( r\ll1 \right),
    \label{eq:random_lindbladian_ratio_exponent}
\end{equation}
with the numerically fitted exponents
\begin{equation}
    \beta
    =
    \begin{cases}
        0.69 \pm 0.07
        & (\text{class A}),
        \\
        0.80 \pm 0.09
        & (\text{class $\text{AI}^{\dagger}$}).
    \end{cases}
    \label{eq:random_lindbladian_ratio_exponents}
\end{equation}
Note that we have $r\rightarrow0$ when either the interval between the steady state and the slowest-decaying mode or that between the slowest- and next-slowest-decaying modes becomes much smaller than the other.
Accordingly, the suppression near $r = 0$ provides evidence for level repulsion among decay modes governing the long-time regime.
In particular, it complements the gap suppression in Fig.~\ref{fig:random_Lindblad}\,(a) by demonstrating that the observed behavior cannot be attributed solely to a depletion of the one-point spectral density immediately adjacent to the steady state.

By contrast, the Hermitian-jump ensemble behaves differently.  
Although its normalized gap distribution is suppressed near $\Delta=0$ [see Fig.~\ref{fig:random_Lindblad}\,(a)], its gap-ratio probability density remains nonvanishing as $r \to 0$ and does not show the same clear power-law repulsion found for the genuinely non-Hermitian ensembles [see Fig.~\ref{fig:random_Lindblad}\,(c)].  
This contrast also illustrates why the gap and gap-ratio statistics should be examined together.  
The suppression of the first gap characterizes the special structure of the steady-state edge, 
whereas the gap ratio additionally probes correlations involving the next long-lived decay modes.

As shown in Fig.~\ref{fig:random_Lindblad}\,(d), the finite-size dependence of the mean gap ratio $\braket{r}$ is stronger than that of the relative gap variance.  
For $N=50$, we obtain (see also Table~\ref{tab: random Lindblad})
\begin{equation}
    \langle r\rangle
    =
    \begin{cases}
        0.2520
        & (\text{class A}),
        \\
        0.3306
        & (\text{class $\text{AI}^{\dagger}$}),
        \\
        0.4087
        & (\text{Hermitian}).
    \end{cases}
    \label{eq:random_lindbladian_mean_ratios}
\end{equation}
These numerical values differ from both the Poisson value $\braket{r} = 2\log2-1 \simeq 0.3863$ and the standard bulk values for Hermitian random matrices in the Gaussian unitary and orthogonal ensembles, 
$\braket{r} \simeq 0.6027$ and $\braket{r} \simeq 0.5359$, respectively~\cite{Atas-13}.

Unlike in the spectral bulk, 
the magnitude of $\langle r\rangle$ at the steady-state edge does not by itself provide a monotonic measure of level repulsion.  
The two spectral intervals entering $r$ are inequivalent: 
one terminates at the steady-state eigenvalue pinned by trace preservation, 
whereas the other lies between two decaying modes.  
In addition, the decay-rate density is strongly nonuniform near this edge.  
These features can shift the typical ratio below the Poisson value even when $P_{r}(r)$ vanishes as $r\to 0$.  
Conversely, the Hermitian-jump ensemble has a mean ratio slightly above the Poisson value despite the absence of clear small-$r$ suppression.  
The full probability density function, especially its behavior near $r=0$, is thus more informative than the mean value alone.
Furthermore, the differences between classes A and $\mathrm{AI}^{\dagger}$ are substantial and remain distinguishable even if the system size is increased. 
Consequently, the long-time spectral statistics of random Lindbladians depend on symmetry,
like other spectral correlations in non-Hermitian random matrix theory~\cite{Kawabata-Ryu-26review}, 
although they do not reduce to the familiar universal bulk laws.  
The pinned steady state and the Lindblad structure define a special spectral edge characterized by its own correlations.

\subsection{Random-Lindbladian benchmarks for dissipative quantum chaos}

These results show that generic random Lindbladians with non-Hermitian jump operators exhibit robust level repulsion in the long-time spectral regime.  
Both the gap probability density and the gap-ratio probability density vanish as the corresponding intervals become small, 
in contrast to the Poisson statistics.
Moreover, the resulting statistics do not coincide with the standard random-matrix statistics for the spectral bulk.  
Even the mean gap ratios differ significantly (see Table~\ref{tab: random Lindblad}), 
and the two non-Hermitian symmetry classes yield distinct distributions around the steady-state spectral edge.
The exact agreement with the bulk distributions of Hermitian or non-Hermitian random matrices is thus neither expected nor required for the emergence of long-time level repulsion.
As mentioned at the beginning of this section, random Lindbladians do not, by themselves, provide a semiclassical correspondence.  
Rather, they provide intrinsic quantum benchmarks for the generic nonintegrable open quantum dynamics.  
In Sec.~\ref{sec: MSS},
we compare these benchmarks with Lindbladians whose transient and long-time behavior can be varied independently.  
We address whether the long-time spectral statistics exhibit the same qualitative hallmark: 
level repulsion among the slowly decaying modes.

For completeness, we provide the exact large-$N$ gap and gap-ratio distributions for the Hermitian-jump ensemble (see Appendix~\ref{appendix: exact} for a detailed derivation).
We obtain the probability density function of the normalized gap $x \coloneqq \Delta/\braket{\Delta} \geq 0$ as 
\begin{equation}
    P_{\Delta}(x)
    =\frac{3}{2} \Gamma \left(\frac{5}{3}\right)^{3/2}x^{1/2}
    \exp\!\left[
        -\Gamma \left(\frac{5}{3}\right)^{3/2} x^{3/2}
    \right].
    \label{app:eq:hermitian-gap-pdf}
\end{equation}
Its moments are
\begin{equation}
    \langle x^q\rangle
    =\frac{\Gamma(1+2q/3)}{\Gamma(5/3)^q}
    \quad \left( q>-\frac{3}{2} \right),
    \label{app:eq:hermitian-gap-moments}
\end{equation}
and hence
\begin{equation}
    \mathcal{V}_{\Delta}
    =\frac{\Gamma(7/3)}{\Gamma(5/3)^2}-1
    =0.460998486\ldots .
    \label{app:eq:hermitian-gap-variance}
\end{equation}
Moreover, we have
\begin{equation}
    P_{\Delta}(x)\propto x^{1/2} \quad \left( x \to 0 \right),
\end{equation}
yielding the exact asymptotic exponent $\alpha=1/2$.
On the other hand, we obtain the probability density function of the gap ratio $r$ as
\begin{equation}
    P_r(r)
    =\frac{3}{2}\frac{1+\sqrt{r}}{(1+r)^{5/2}}.
    \label{eq:hermitian-ratio-pdf}
\end{equation}
The corresponding mean is
\begin{equation}
    \langle r\rangle
    =2-3\sqrt{2}+3\log(1+\sqrt{2})
    =0.401480074\ldots .
    \label{app:eq:hermitian-mean-ratio}
\end{equation}
These exact results are consistent with the numerical results for $N=50$ in Fig.~\ref{fig:random_Lindblad} and Table~\ref{tab: random Lindblad}.
	
\section{Separating transient and long-time dissipative quantum chaos}
	\label{sec: MSS}

The random Lindbladians studied in Sec.~\ref{sec: random Lindbladians} provide benchmarks for level repulsion among long-lived decay modes.  
They do not, however, permit independent control of the transient and long-time dynamical regimes.
We now turn to the Mondal-Santos-Sinha model~\cite{Mondal-25} to test the timescale-resolved spectral framework developed in Sec.~\ref{sec: general}.  
Notably, in this random Lindbladian model, the bulk spectral statistics and transient dynamics can remain chaotic while its long-time dynamics is continuously tuned from chaotic to regular.
This setting thus allows us to examine whether distinct temporal regimes can be resolved through different regions of the same Liouvillian spectrum.

\subsection{Mondal-Santos-Sinha model}

We consider the Lindbladian in Eq.~\eqref{eq:lindblad_equation} with a single jump operator
\begin{equation}
    L
    \coloneqq
    \sqrt{\gamma} \sum_{m=1}^{N-1}
    \ell_{m+1,m}
    \ket{m+1}\bra{m},
    \label{eq:Mondal_jump_operator}
\end{equation}
where the nonzero matrix elements $\ell_{m+1,m}$ are independent real Gaussian variables with zero mean and unit variance.  
The dissipation is thus random but highly structured: 
the jump operator contains nonzero matrix elements only on its first subdiagonal and is not drawn from a full non-Hermitian random-matrix ensemble, 
which contrasts with the Lindbladians in Sec.~\ref{sec: random Lindbladians}.

The Hamiltonian is given by
\begin{equation}
    H
    \coloneqq
    H_{\mathrm{TD}}
    +
    \frac{\mu}{\sqrt{N}}
    H_{\mathrm{I}}(\chi)
    \quad 
    \left( 0\leq\mu\leq1 \right),
    \label{eq:Mondal_Hamiltonian}
\end{equation}
where $H_{\mathrm{TD}}$ is a real symmetric tridiagonal random matrix.
The second term introduces full random-matrix mixing through
\begin{equation}
    H_{\mathrm{I}}(\chi)
    \coloneqq
    P(\chi)
    H_{\mathrm{GOE}}
    P(\chi),
    \label{eq:Mondal_perturbation}
\end{equation}
with $H_{\mathrm{GOE}}$ drawn independently from the Gaussian orthogonal ensemble.  
The factor $1/\sqrt{N}$ in Eq.~\eqref{eq:Mondal_Hamiltonian} fixes the large-$N$ scale of this full random perturbation.
The operator $P(\chi)$ is defined in terms of the dominant eigenstates of the regular steady-state density matrix. 
More explicitly, for the same realization of the jump operator, let
\begin{equation}
    \rho_{\mathrm{R}}
    =
    \sum_{n=1}^{N}
    \eta_n
    \ket{u_n}\bra{u_n}
    \quad
    \left( \eta_1\geq\eta_2\geq\cdots \geq\eta_N\right)
    \label{eq:Mondal_regular_steady_state}
\end{equation}
be the steady state obtained for $\mu=0$.  
We then introduce
\begin{equation}
    P(\chi)
    \coloneqq
    I
    -
    \chi
    \left(
        \ket{u_1}\bra{u_1}
        +
        \ket{u_2}\bra{u_2}
    \right)
    \quad
    \left( 0\leq\chi\leq1 \right).
    \label{eq:Mondal_projection}
\end{equation}
For $\chi=0$, no state is protected from the full random perturbation,
and we have $H_{\mathrm{I}}(0)=H_{\mathrm{GOE}}$.  
As $\chi$ increases,
the coupling of the two dominant states $\ket{u_1}$ and $\ket{u_2}$ to the random Hamiltonian is progressively suppressed.  
For $\chi=1$, $P(1)$ becomes an orthogonal projector that
completely removes these two states from the random mixing generated by $H_{\mathrm{GOE}}$.

The two parameters $\mu$ and $\chi$ play distinct roles.  
The parameter $\mu$ controls the overall change from the regular to chaotic dynamics.  
For $\mu=0$, the tridiagonal Hamiltonian should exhibit the Poisson spectral statistics and the corresponding regular open quantum dynamics.
For $\mu=1$, by contrast, the full random perturbation induces strong mixing, 
giving rise to the chaotic behavior.
For fixed $\mu=1$, the parameter $\chi$ separates the transient and long-time dynamics.  
Even for large $\chi$,
the full random Hamiltonian continues to mix most states,
so that the bulk spectral statistics of the Lindbladian remain random-matrix-like and the rapid early-time entropy growth persists.
The projection, however, selectively protects the states that dominate the regular steady state.  
Increasing $\chi$ consequently suppresses the long-time entropy and eventually produces regular long-time behavior despite the persistence of transient chaos. 

In summary, the model realizes the following three representative dynamical regimes:
\begin{equation}
    \begin{array}{c|c|c}
        (\mu,\chi)
        &
        \text{transient dynamics}
        &
        \text{long-time dynamics}
        \\ \hline
        (0,0)
        &
        \text{regular}
        &
        \text{regular}
        \\
        (1,0)
        &
        \text{chaotic}
        &
        \text{chaotic}
        \\
        (1,1)
        &
        \text{chaotic}
        &
        \text{regular}
    \end{array}
    \label{eq:Mondal_dynamical_regimes}
\end{equation}
The controlled separation of distinct temporal regimes enables us to test directly whether the long-time spectral statistics contain information that is not encoded in the spectral bulk.
Throughout this section, we set $\gamma=0.5$.  
For each $N=10, 20, 30, 40, 50$,
we obtain the probability densities for the quantities introduced in Sec.~\ref{sec: general} by averaging over $10^{4}$ independent realizations.

\subsection{Long-time spectral statistics without projection}
\label{subsec:Mondal_without_projection}

\begin{figure}[t]
\centering
\includegraphics[width=1.0\linewidth]{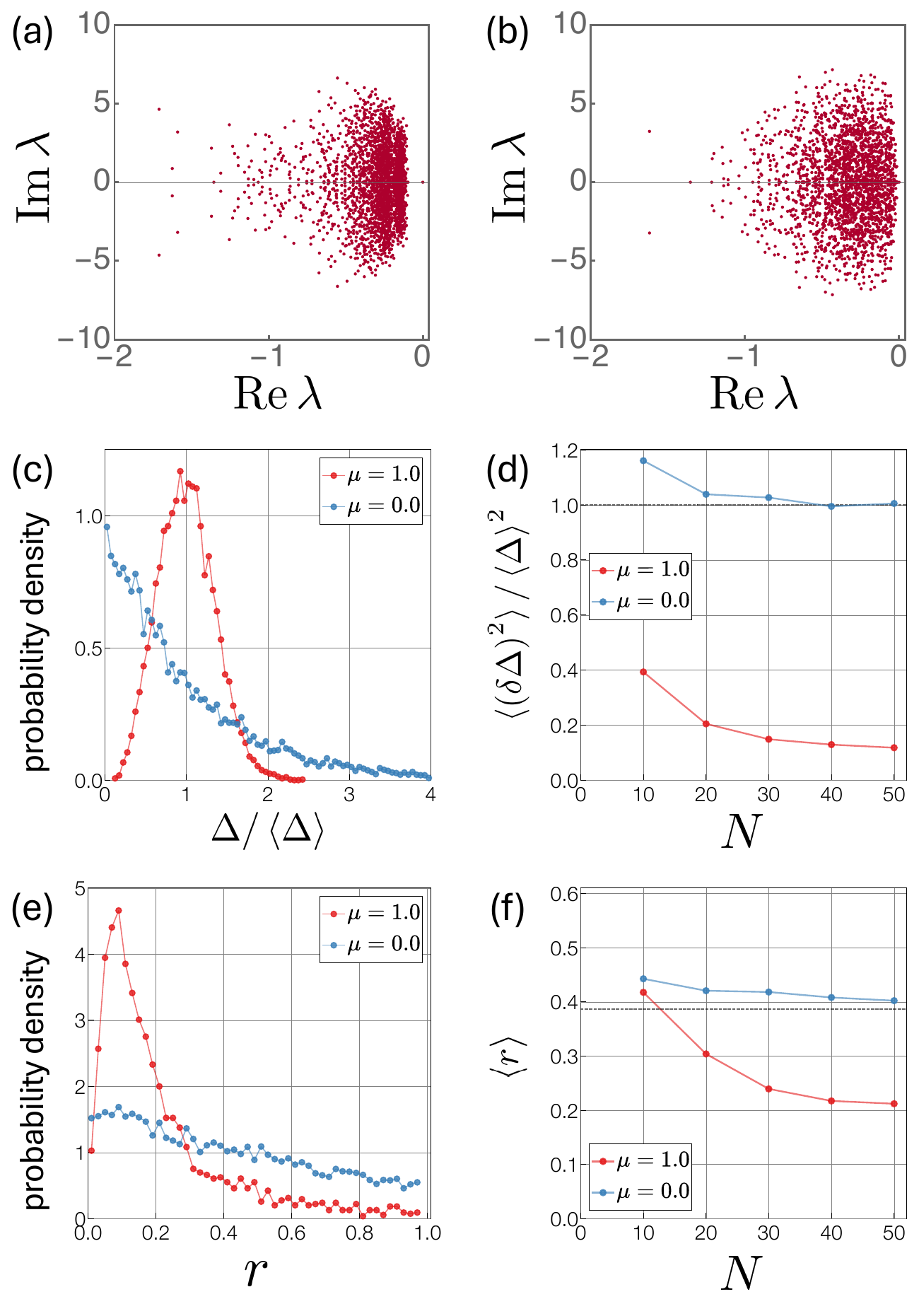} 
\caption{Long-time spectral statistics of the Mondal-Santos-Sinha model in the absence of projection for $\mu = 1.0$ (red) and $\mu = 0.0$ (blue) ($\gamma = 0.5$, $\chi = 0.0$).
(a, b)~Complex spectra for single realizations with (a)~$\mu = 1.0$ and (b)~$\mu = 0.0$ ($N=50$).
(c)~Probability density of the normalized gap $\Delta/\braket{\Delta}$ ($N=50$).
(d)~Relative gap variance $\braket{\left( \delta \Delta \right)^2}/\braket{\Delta}^2 = \braket{\Delta^2}/\braket{\Delta}^2 - 1$ as a function of $N$.
Black dashed line: Poisson value $\braket{\left( \delta \Delta \right)^2}/\braket{\Delta}^2 = 1$.
(e)~Probability density of the gap ratio $r$ ($N=50$).
(f)~Mean gap ratio $\braket{r}$ as a function of $N$.
Black dashed line: Poisson value $\braket{r}= 2 \log 2 - 1$.
(c-f)~The numerical data are averaged over $10^4$ independent realizations.}	
    \label{fig:MSS1}
\end{figure}

We first set $\chi = 0$ to turn off the projection and compare the chaotic regime $\mu=1$ with the regular regime $\mu=0$.  
We show representative complex spectra in Fig.~\ref{fig:MSS1}\,(a, b).  
In both cases, 
the eigenvalues form two-dimensional clouds in the complex plane, 
but their local spectral correlations are different:
the spectral bulk evolves from the complex Poisson statistics for $\mu=0$ to the random-matrix statistics for $\mu=1$~\cite{Mondal-25}.  
We now examine whether the same distinction arises even at the long-time spectral edge.

In Fig.~\ref{fig:MSS1}\,(c), we show the probability density functions of the normalized gap $\Delta/\braket{\Delta}$.
For $\mu=1$, the distribution is narrowly concentrated around $\Delta/\braket{\Delta} = 1$ and strongly suppressed as $\Delta\rightarrow0$.  
The slowest-decaying mode is thus unlikely to approach the steady state arbitrarily closely, 
implying the emergence of level repulsion at the long-time spectral edge.  
By contrast, the distribution for $\mu=0$ remains nonzero near the origin and has a broad tail, resembling the Poisson statistics in Eq.~\eqref{eq:poisson_gap}.
The finite-size dependence shown in Fig.~\ref{fig:MSS1}\,(d) reinforces this distinction. 
For $\mu=1$, the normalized gap variance $\mathcal{V}_{\Delta}$ defined in Eq.~\eqref{eq:relative_gap_variance} decreases rapidly with increasing $N$ and approaches a value much smaller than the Poisson value.
For $\mu=0$, it instead approaches the Poisson value $\mathcal{V}_{\Delta}=1$. 
Specifically, 
for $N=50$, 
we obtain
\begin{equation}
    \mathcal{V}_{\Delta}
    =
    \begin{cases}
        0.1179
        & \left( \mu=1 \right),
        \\
        1.0053
        & \left( \mu=0 \right).
    \end{cases}
    \label{eq:Mondal_unprojected_gap_variances}
\end{equation}
The value in the regular regime agrees with the Poisson prediction $\mathcal{V}_{\Delta} = 1$ within approximately one percent.  
The nonvanishing small-gap probability density and nearly Poissonian variance consistently indicate the absence of level repulsion.

We confirm the same conclusion through the gap-ratio statistics.  
As shown in Fig.~\ref{fig:MSS1}\,(e), the probability density for $\mu=1$ vanishes as $r \to 0$ and develops a pronounced maximum at a nonzero value of $r$.  
Thus, configurations in which either the interval between the steady state and the slowest-decaying mode or that between the two slowest-decaying modes becomes anomalously small relative to the other are strongly suppressed.
The corresponding distribution for $\mu=0$ remains nonzero at $r=0$ and is substantially broader, 
exhibiting no comparable signature of level repulsion.
We show the finite-size evolution of the mean gap ratio in Fig.~\ref{fig:MSS1}\,(f).  
Specifically, for $N=50$, we obtain
\begin{equation}
    \langle r\rangle
    =
    \begin{cases}
        0.2119
        & \left( \mu=1 \right),
        \\
        0.4022
        & \left( \mu=0 \right).
    \end{cases}
    \label{eq:Mondal_unprojected_mean_ratios}
\end{equation}
The value in the regular regime ($\mu = 0$) is close to the Poisson result $2\log2-1\simeq0.3863$.

It is also instructive to compare the chaotic results in Eqs.~\eqref{eq:Mondal_unprojected_gap_variances} and
\eqref{eq:Mondal_unprojected_mean_ratios} with those obtained for the random Lindbladians in Table~\ref{tab: random Lindblad}.  
These numerical values do not coincide with each other, 
nor do the complete probability densities agree exactly. 
Nevertheless, the two models show remarkably similar scales of gap fluctuations and mean gap ratios, 
as well as the same qualitative suppression of small gaps and gap ratios.
This similarity is remarkable because the microscopic origins of their nonintegrability are distinct.  
In Sec.~\ref{sec: random Lindbladians}, the Hamiltonian vanishes and generic mixing is generated by a full non-Hermitian random jump operator.
In the present model, by contrast, the jump operators remain sparse, with nonzero entries confined to the first subdiagonal, 
while the chaotic mixing is introduced primarily through the full random Hamiltonian.  
The persistence of similar long-time spectral-edge correlations across these two distinct constructions suggests a degree of universality in dissipative quantum chaos.  
Although we do not claim the existence of a common universal probability law, 
the emergence of level repulsion among the longest-lived modes appears robust regardless of whether the underlying nonintegrability originates primarily from coherent or dissipative dynamics.

\subsection{Projection-induced suppression of long-time chaos}
\label{subsec:Mondal_with_projection}

\begin{figure}[t]
\centering
\includegraphics[width=1.0\linewidth]{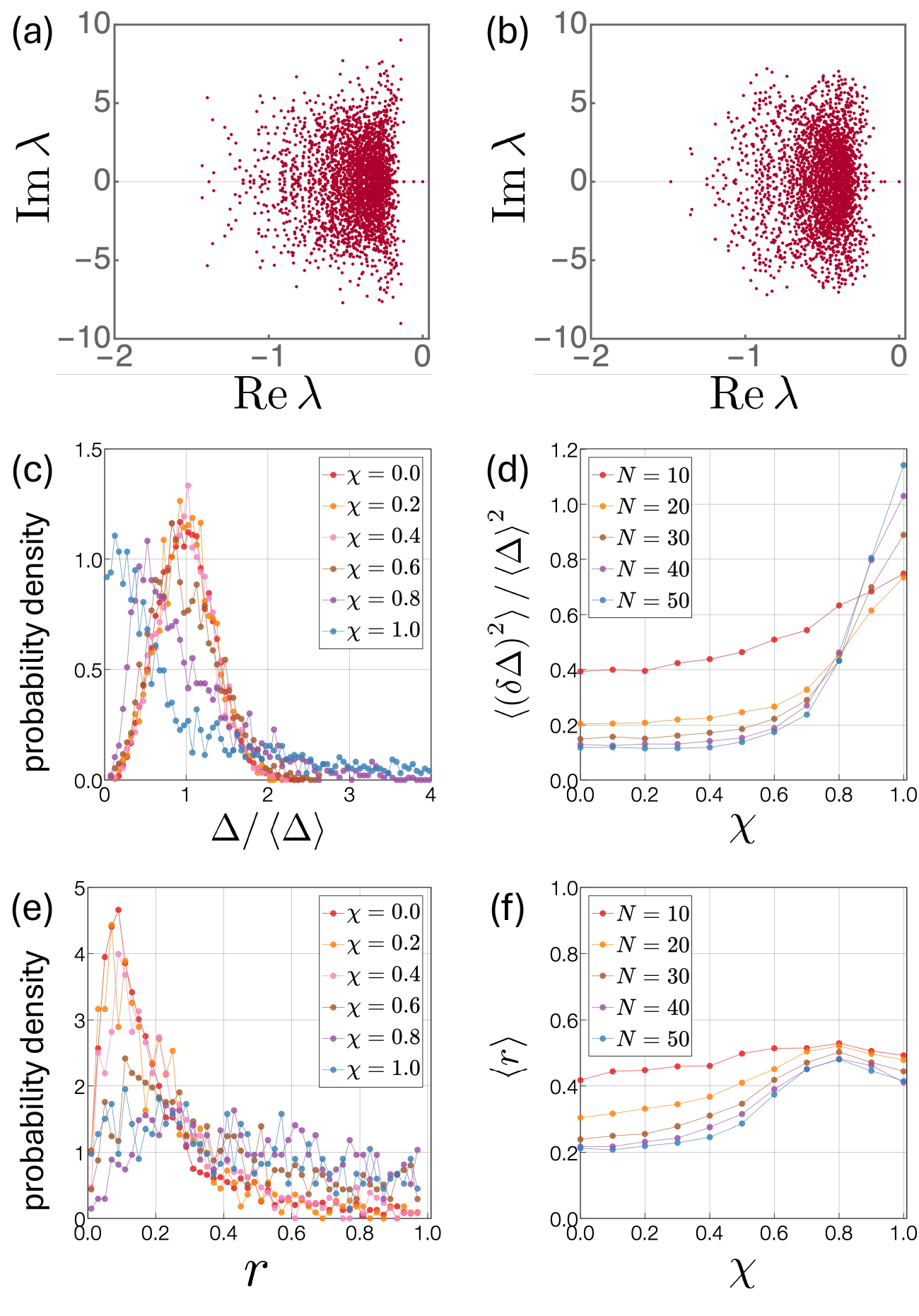} 
\caption{Long-time spectral statistics of the Mondal-Santos-Sinha model in the presence of projection ($\mu = 1.0$, $\gamma = 0.5$).
(a, b)~Complex spectra for single realizations with (a)~$\chi = 0.5$ and (b)~$\chi = 1.0$ ($N=50$).
(c)~Probability density of the normalized gap $\Delta/\braket{\Delta}$ ($N=50$).
(d)~Relative gap variance $\braket{\left( \delta \Delta \right)^2}/\braket{\Delta}^2 = \braket{\Delta^2}/\braket{\Delta}^2 - 1$ as a function of $\chi$.
(e)~Probability density of the gap ratio $r$ ($N=50$).
(f)~Mean gap ratio $\braket{r}$ as a function of $\chi$.
(c-f)~The numerical data are averaged over $10^4$ independent realizations.}	
    \label{fig:MSS2}
\end{figure}

We next fix $\mu=1$ and vary the projection strength $\chi$.  
This is the central setting in which the transient and long-time chaos are separated.
The original analysis of this model showed that the bulk spectrum of the Lindbladian retains the random-matrix statistics throughout $0\leq\chi\leq1$~\cite{Mondal-25}.  
The short-time growth of the von Neumann entropy is also only weakly affected by the projection.
In contrast, its long-time saturation value decreases substantially with increasing $\chi$, 
signaling the suppression of long-time chaos and the emergence of a regular steady state.
In Fig.~\ref{fig:MSS2}\,(a, b),
we show representative spectra for $\chi=0.5$ and $\chi=1.0$.
The macroscopic spectral clouds remain qualitatively similar, 
and their bulk correlations are random-matrix-like in both cases.  
The distinction becomes apparent only when the eigenvalues closest to the steady state are resolved according to their decay rates.

In Fig.~\ref{fig:MSS2}\,(c), we show the normalized gap distributions for several values of $\chi$.  
For the weak projection, the distribution is narrowly peaked around $\Delta/\langle\Delta\rangle = 1$ and strongly suppressed near $\Delta = 0$, 
as in the long-time chaotic regime for $\chi=0$ (Sec.~\ref{subsec:Mondal_without_projection}).  
This structure changes continuously as we increase the projection strength.  
The distribution broadens, 
accompanied by an increase in probability weight at small gaps and the emergence of a long tail.
For $\chi=1$, the probability density remains nonzero even for $\Delta\rightarrow0$, 
showing the disappearance of the repulsion from the steady state observed for small $\chi$.

We quantify this change using the normalized gap fluctuation $\mathcal{V}_\Delta$ in Fig.~\ref{fig:MSS2}\,(d).  
For $N=50$, it remains close to $0.12$ throughout $0\leq\chi\lesssim0.4$,
showing that the weak projection has little effect on the long-time chaotic spectral correlations.  
It then begins to increase and changes particularly rapidly for
$\chi\gtrsim0.7$.
At the full projection $\chi = 1$, 
the fluctuation slightly exceeds the Poisson value $\mathcal{V}_\Delta = 1$.
This enhancement reflects a broad distribution containing both very small gaps and a pronounced large-gap tail, 
rather than the narrow repulsive distribution characteristic of the chaotic regime, 
as also observed for the random Lindbladians in Sec.~\ref{sec: random Lindbladians}.  
Notably, this behavior is consistent with the steady-state entropy,
which remains extensive for small $\chi$ but decreases substantially for large $\chi$~\cite{Mondal-25}.
The same qualitative change is visible for all the system sizes considered, 
although the finite-size dependence remains appreciable.

Furthermore, the gap-ratio distributions in Fig.~\ref{fig:MSS2}\,(e) similarly show the disappearance of level repulsion.  
For small $\chi$, the probability density is suppressed at $r=0$ and sharply concentrated at small but nonzero $r$,
resembling the chaotic distribution in Fig.~\ref{fig:MSS1}\,(e).  
As $\chi$ increases, this peak is progressively reduced, 
while the probability weight accumulates at and near $r=0$.  
For $\chi=1$, the distribution becomes broad and nonvanishing at the origin,
consistent with the regular long-time dynamics.
In Fig.~\ref{fig:MSS2}\,(f), we show the mean gap ratios $\braket{r}$ as a function of the projection strength $\chi$.
At the endpoint $\chi=1$,
we obtain $\braket{r} = 0.4147$,
which is close to both the regular value $\braket{r} = 0.4022$ found for $\mu=0$ [Eq.~\eqref{eq:Mondal_unprojected_mean_ratios}] and the Poisson value $\braket{r} =2\log2-1\simeq0.3863$.   

Both quantitative measures exhibit a pronounced change around $\chi=0.8$.  
The relative gap variance increases most rapidly in this region,
and the mean gap ratio reaches a maximum before decreasing toward its value in the regular regime. 
The emergence of this common characteristic scale implies that the long-time spectral statistics capture the change from the chaotic to regular long-time dynamics.  
During this change,  
a broad redistribution of the two inequivalent intervals can enhance the mean gap ratio.
The system sizes accessible numerically do not allow us to determine whether this change becomes a sharp nonanalytic transition in an appropriate large-$N$ limit or remains a smooth but rapid crossover. 
In either case, the long-time spectral statistics resolve a qualitative reorganization of the slow decay modes that is invisible in the spectral bulk.

\subsection{Spectral separation of transient and long-time chaos}
\label{subsec:Mondal_spectral_separation}

For fixed $\mu=1$, increasing $\chi$ does not eliminate the random-matrix correlations in the spectral bulk and does not suppress the rapid early-time entropy growth~\cite{Mondal-25}.  
These features remain signatures of the transient chaos.
The statistics of the leading decay rates, however, change from strongly repulsive for small $\chi$ to nonrepulsive for large $\chi$, 
consistent with the suppression of the long-time entropy.
The full Liouvillian spectrum thus contains distinct signatures of the two temporal regimes that can vary independently.  
Generic bulk eigenvalues encode the transient chaotic mixing, 
whereas the eigenvalues closest to the steady state encode the regular-chaotic distinction in the long-time dynamics.  
The inability of the bulk spectral statistics to distinguish transient from long-time chaos does not imply that this distinction is inaccessible to spectral analysis. 
Rather, it reflects the use of a spectral region that is not matched to the relevant dynamical timescale.

The model in Ref.~\cite{Mondal-25} is particularly revealing because the bulk statistics remain essentially unchanged while the long-time dynamics is reorganized.  
This feature rules out an interpretation in which the observed change merely reflects a global crossover of the entire complex spectrum.
Instead, the transition or crossover observed in Figs.~\ref{fig:MSS2}\,(c-f) occurs within the slow spectral regime itself.  
These results thus demonstrate that the timescale-resolved Liouvillian statistics can recover a spectral distinction between the transient and long-time dissipative quantum chaos even when the conventional bulk statistics cannot.

\section{Revisiting the Grobe-Haake-Sommers correspondence at long times}
	\label{sec: GHS}

In Secs.~\ref{sec: random Lindbladians} and \ref{sec: MSS}, we demonstrate the level repulsion among long-lived decay modes in the random Lindbladians.  
Although these models provide particularly clean settings for numerical analysis, 
they do not establish a direct correspondence with semiclassical chaos.  
We now turn to the dissipative kicked top originally studied by Grobe, Haake, and Sommers~\cite{Grobe-88}.  
This model enables a controlled semiclassical limit and historically motivated the use of complex spectral statistics as a diagnostic of dissipative quantum chaos.  
It thus provides an important test of the long-time spectral statistics introduced in Sec.~\ref{sec: general}.

\subsection{Dissipative kicked top}
\label{subsec: dissipative kicked top}

We consider a spin of magnitude $S$, 
described by angular-momentum operators
$S_x$, $S_y$, and $S_z$ satisfying $S_x^2+S_y^2+S_z^2 = S(S+1)$.
The dimension of the Hilbert space is $2S+1$, 
and the corresponding Liouville space has dimension $(2S+1)^2$.  
The density matrix evolves according to the time-periodic Lindblad equation
\begin{equation}
    \frac{d\rho}{dt}
    =
    -\ii
    \left[
        H(t),\rho
    \right]
    +
    \Lambda[\rho],
    \label{eq: GHS master equation}
\end{equation}
where the Hamiltonian is
\begin{equation}
    H(t)
    =
    H_0
    +
    H_1
    \sum_{n\in\mathbb{Z}}
    \delta(t-n),
    \label{eq: GHS Hamiltonian}
\end{equation}
with
\begin{equation}
    H_0
    \coloneqq
    pS_z
    +
    \frac{k_0}{2S}S_z^2,
    \qquad
    H_1
    \coloneqq
    \frac{k_1}{2S}S_y^2.
    \label{eq: GHS Hamiltonian components}
\end{equation}
The parameter $p$ controls linear precession about the $z$ axis,
$k_0$ controls nonlinear torsion about the same axis, 
and $k_1$ is the strength of the periodic kick about the $y$ axis.  
The dissipative superoperator is given by
\begin{equation}
    \Lambda[\rho]
    \coloneqq
    \frac{\Gamma}{2S}
    \left(
        2S_-\rho S_+
        -
        \left\{
            S_+S_-,\rho
        \right\}
    \right),
    \label{eq: GHS dissipator}
\end{equation}
with $S_{\pm}
    \coloneqq
    S_x\pm\ii S_y$.
In the absence of the Hamiltonian dynamics,
Eq.~\eqref{eq: GHS dissipator} relaxes the spin toward the state with the minimum $S_z$ eigenvalue on a timescale set by $1/\Gamma$.
Since the driving period is unity, 
the stroboscopic evolution from one kick to the next is described by the dissipative Floquet map
\begin{equation}
    \rho_{n+1}
    =
    \mathcal{D}[\rho_n],
    \qquad
    \mathcal{D}
    \coloneqq
    e^{-\ii\mathcal{H}_1}
    e^{\Lambda-\ii\mathcal{H}_0},
    \label{eq: GHS Floquet map}
\end{equation}
with $\mathcal{H}_a[\rho]
    \coloneqq
    \left[
        H_a,\rho
    \right]$ ($a = 0, 1$).
The nonunitary map $\mathcal{D}$ is completely positive and trace preserving.
Its complex spectrum lies within the unit disk, 
and the steady state corresponds to the eigenvalue equal to unity.

In the semiclassical limit $S\rightarrow\infty$, 
the normalized spin components become classical variables on the unit sphere and
evolve according to a nonlinear dissipative map.
Depending on the kick strength $k_1$ and the other parameters, 
the asymptotic dynamics can converge to a simple attractor or a strange chaotic attractor.  
Grobe, Haake, and Sommers analyzed nearest-neighbor spacings among generic complex eigenvalues of $\mathcal{D}$.  
They found no level repulsion in a classically regular regime and level repulsion in a classically chaotic regime,
with the latter agreeing closely with the statistics of non-Hermitian random matrices~\cite{Grobe-88}.  
These results formed the basis of the Grobe-Haake-Sommers correspondence reviewed in Sec.~\ref{sec: general}.

Remarkably, a recent study of the same dissipative kicked top systematically compared the bulk complex spectral statistics with several measures of the semiclassical dynamics~\cite{Villasenor-25}.  
That study found that the bulk random-matrix statistics do not generally track the emergence of chaotic attractors.  
In particular, for nonzero dissipation, random-matrix correlations can arise even in the weak-kick regime where the semiclassical dynamics is governed by simple attractors.
Thus, the original full-spectrum correspondence does not necessarily provide a robust diagnostic of semiclassical chaos. 
Here, we investigate whether spectral correlations among long-lived modes with small decay rates reflect the asymptotic semiclassical dynamics more faithfully.

\subsection{Timescale-resolved complex spacing ratios}
\label{subsec: GHS long-time statistics}

Let $z_{\alpha}$ denote the complex eigenvalues of the dissipative Floquet map,
\begin{equation}
    \mathcal{D}[R_{\alpha}]
    =
    z_{\alpha}R_{\alpha}.
\end{equation}
For the relaxing map considered here, 
the unique steady state corresponds to $z_0 = 1$,
and all decaying eigenmodes satisfy $\left| z_\alpha \right| < 1$.
To connect directly with the continuous-time Lindbladian notation in Sec.~\ref{subsec:complex_spectra_timescales},
we parameterize each eigenvalue as
\begin{equation}
z_{\alpha} = e^{\lambda_{\alpha}} = e^{-\gamma_{\alpha} + i\omega_{\alpha}},
\label{eq:Floquet-parameterization}
\end{equation}
with
\begin{align}
\gamma_{\alpha} &\coloneqq -\mathrm{Re}\,\lambda_{\alpha} = -\log|z_{\alpha}| \ge 0, \\
\omega_{\alpha} &\coloneqq \mathrm{Im}\,\lambda_{\alpha} = \arg z_{\alpha} \in (-\pi, \pi].
\end{align}
Here, $\gamma_{\alpha}\geq0$ is the decay rate per driving period,
and $\omega_{\alpha}$ is the oscillation frequency.
In this representation,
the steady-state eigenvalue $z_0 = 1$ corresponds to $\lambda_0 = 0$,
and the slowly decaying modes that govern the asymptotic relaxation occupy the region close to the imaginary axis $\mathrm{Re}\,\lambda = 0$.
 
In Secs.~\ref{sec: random Lindbladians} and \ref{sec: MSS},
we probe the long-time regime through the statistics of the two smallest nonzero decay rates.
In contrast to the random Lindbladians investigated therein,
the dissipative kicked top contains no intrinsic randomness,
making it difficult to obtain sufficient statistical samples of these two decay rates.
Accordingly, we directly investigate the complex spectral statistics within the timescale-resolved spectral windows introduced in Sec.~\ref{subsec:timescale_windows}.
Specifically, we employ the complex spacing ratio~\cite{Sa-20}.
For a given reference complex eigenvalue $\lambda \in \mathbb{C}$,
let $\lambda_{\mathrm{NN}} \in \mathbb{C}$ and $\lambda_{\mathrm{NNN}} \in \mathbb{C}$ denote its nearest-neighbor and next-to-nearest-neighbor eigenvalues in the complex plane, respectively.
The complex spacing ratio is defined as 
\begin{equation}
    \eta \coloneqq \frac{\lambda_{\mathrm{NN}} - \lambda}{\lambda_{\mathrm{NNN}} - \lambda} \in \mathbb{C},
\label{eq:complex-spacing-ratio}
\end{equation}
which satisfies $|\eta| \le 1$ by construction.
Evaluating the spacing-ratio statistics in both the spectral bulk and the long-time spectral window then enables a direct quantitative comparison between the transient and asymptotic dynamics without requiring spectral unfolding.
Since the dissipative kicked top preserves parity associated with a $\pi$ rotation about the $z$ axis,
its Liouville space decomposes into different parity sectors.
We restrict our analysis to the positive-parity sector to avoid mixing uncorrelated spectra from different symmetry sectors.
Moreover, Hermiticity preservation ensures that eigenvalues either lie on the real axis or appear in complex-conjugate pairs.
To avoid spectral correlations specific to this symmetry-invariant axis,
we exclude reference eigenvalues whose local neighborhoods intersect the real axis.

\begin{figure}[t]
\centering
\includegraphics[width=1.0\linewidth]{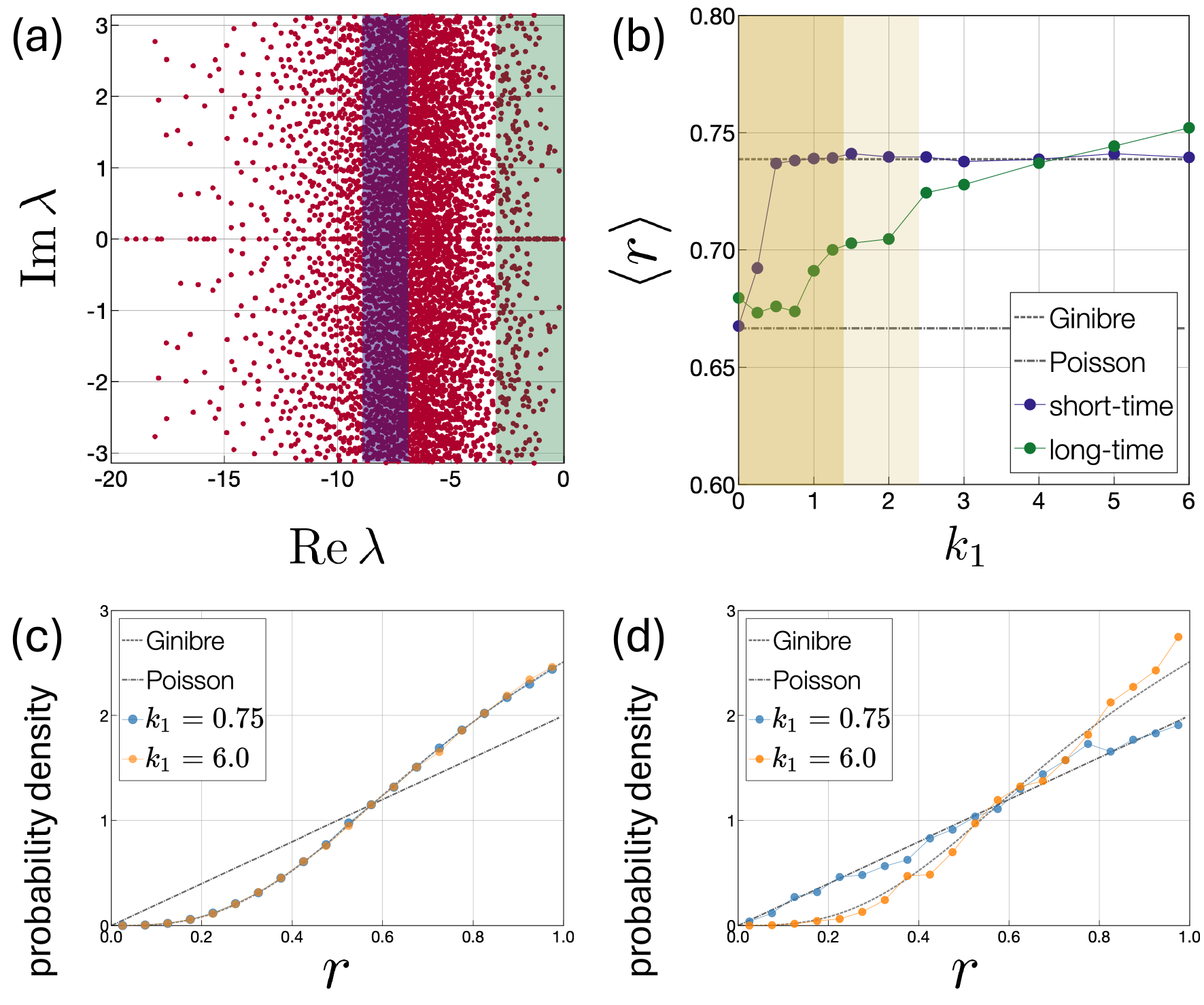} 
\caption{Long-time spectral statistics of the dissipative kicked top ($S=50$, $p=2.0$, $k_0 = 10.0$, $\Gamma = 0.2$, $\varepsilon = 0.025$).
The numerical data are averaged over $2000$ independent realizations.
(a)~Complex spectrum for a single realization ($k_1 = 0.75$).
Blue region: short-time spectral window $-8.8 \leq \mathrm{Re}\,\lambda < -6.8$.
Green region: long-time spectral window $-3.0 \leq \mathrm{Re}\,\lambda < 0$.
(b)~Mean spacing ratio $\braket{r}$ as a function of $k_1$ for the short-time (blue dots) and long-time (green dots) spectral windows.
Beige shaded regions: semiclassically regular phase $0 \leq k_1 \lesssim 1.4$ and intermediate regime $1.4 \lesssim k_1 \lesssim 2.4$~\cite{Villasenor-25}.
White region: semiclassically chaotic phase.
Black dashed lines: Ginibre and Poisson statistics.
(c, d)~Probability densities of the spacing ratio $r$ within the (c)~short-time and (d)~long-time spectral windows for $k_1 = 0.75$ (blue dots) and $k_1 = 6.0$ (orange dots).
Black dashed curves: Ginibre and Poisson statistics.}	
    \label{fig:GHS}
\end{figure}

While both the magnitude
\begin{equation}
    r \coloneqq \left| \eta \right| \in [0, 1]
    \label{eq:complex-spacing-ratio-magnitude}
\end{equation}
and the phase $\arg \eta$ generally encode correlations among complex eigenvalues,
we focus on the magnitude $r$ [this should be distinguished from the edge gap ratio in Eq.~\eqref{eq:edge_gap_ratio}].
Near the steady state, 
the complex spectrum is clearly anisotropic, 
characterized by a rapidly varying spectral density along the real axis and a spectral support that narrows toward $\lambda = 0$ [see, for example, Fig.~\ref{fig:GHS}\,(a)].
This anisotropy also reflects the distinctive role of the steady state at the spectral edge discussed in Sec.~\ref{sec: general}.
Since the canonical angular distributions of non-Hermitian random matrices describe locally isotropic spectra,
the statistics of $\arg\eta$ in the long-time spectral window can deviate from these random-matrix results even in the chaotic regime.
By contrast, the magnitude $r$ directly captures the local level repulsion and provides a clean comparison with two standard reference distributions.
For uncorrelated complex eigenvalues obeying the complex (two-dimensional) Poisson statistics,
the probability density is linear in $r$,
\begin{equation}
    P^{\mathrm{P}}_r (r) = 2r,
    \qquad
    \braket{r} = \frac{2}{3}.
    \label{eq:Poisson-complex-ratio}
\end{equation}
On the other hand, 
for generic non-Hermitian random matrices in the Ginibre unitary ensemble, 
the cubic level repulsion strongly suppresses small values of $r$,
shifting the probability weight toward larger $r$ and increasing the mean value to $\braket{r} \simeq 0.738$.

To further improve the statistical sampling for finite spin $S$,
we follow the ensemble construction outlined in Sec.~\ref{subsec:gap_statistics_definition} and introduce weak random variations in the coherent precession parameter $p$ and torsion parameter $k_0$.
Specifically, we fix the dissipation strength at $\Gamma = 0.2$ and choose
\begin{equation}
p = 2.0 + \delta p,
\qquad
k_{0} = 10.0 + \delta k_{0},
\label{eq:kicked-top-ensemble}
\end{equation}
where $\delta p$ and $\delta k_0$ are independently drawn from the uniform distribution on $[-\varepsilon, \varepsilon]$ with $\varepsilon = 0.025$.
These weak perturbations lift accidental degeneracies and generate a statistical ensemble of nearby spectra without significantly changing the underlying semiclassical dynamical regime.
We obtain the numerical results in Fig.~\ref{fig:GHS} by averaging over $2000$ independent realizations.

In Fig.~\ref{fig:GHS}\,(a), 
we present the complex spectrum in the $\lambda$ plane for a single realization with $k_1 = 0.75$.
The complex eigenvalues form a two-dimensional spectral cloud extending from the steady state $\lambda=0$ into the left half-plane.
Following the general framework developed in Sec.~\ref{sec: general},
we resolve the spectrum according to the decay rates and consider the two representative spectral windows:
\begin{itemize}
    \item A short-time bulk spectral window,
    $-8.8 \leq \mathrm{Re}\,\lambda < -6.8$ [blue region in Fig.~\ref{fig:GHS}\,(a)], 
    located in the dense interior of the spectral cloud and comprising rapidly decaying modes associated with the transient dynamics.

    \item A long-time spectral window, 
    $-3.0 \leq \mathrm{Re}\,\lambda < 0$ [green region in Fig.~\ref{fig:GHS}\,(a)], 
    close to the steady state and comprising slowly decaying modes that govern the late-time relaxation dynamics.
\end{itemize}
We compare the spacing-ratio distributions in the two windows to assess how well rapidly and slowly decaying modes distinguish the regular from chaotic semiclassical dynamics.

\subsection{Long-time spectral distinction between regular and chaotic regimes}
\label{subsec: GHS chaotic regular}

For the present choice of parameters ($p=2.0$, $k_0 = 10.0$, $\Gamma = 0.2$),
the fraction of initial conditions classified as chaotic in the semiclassical regime $S\to\infty$ depends on the kick strength $k_1$~\cite{Villasenor-25}.
This fraction remains close to zero for $0 \leq k_1 \lesssim 1.4$,
increases throughout an intermediate range $1.4 \lesssim k_1 \lesssim 2.4$,
and approaches unity for $k_1 \gtrsim 2.4$.
We use these approximate ranges as a guide to the semiclassical dynamics in Fig.~\ref{fig:GHS}\,(b).
The two kick strengths chosen for the comparison of spacing-ratio distributions in Figs.~\ref{fig:GHS}\,(c, d) ($k_1 = 0.75$ and $k_1 = 6.0$) lie well within the semiclassically regular and chaotic regimes, respectively.

For $k_1 = 0$,
the periodic kick vanishes, 
and the dynamics is generated solely by $H_0$ and $\Lambda$,
making the Lindbladian integrable.
Consistently, the complex spacing ratios in both the short-time and long-time spectral windows follow the complex Poisson statistics,
with the mean spacing ratios coinciding with the Poisson value $\braket{r} = 2/3$ [Fig.~\ref{fig:GHS}\,(b)].

As we increase $k_1$ from zero,
the two spectral windows exhibit distinct behavior [Fig.~\ref{fig:GHS}\,(b)].
In the short-time bulk spectral window (blue dots),
$\braket{r}$ increases rapidly upon introducing the periodic kick $k_1$,
approaching the random-matrix value $\braket{r} \simeq 0.738$ even for weak kicks. 
Above $k_1 \simeq 0.5$,
it remains saturated throughout the remainder of the semiclassically regular phase,
the intermediate regime,
and the chaotic phase.
This rapid saturation reproduces the breakdown of the conventional Grobe-Haake-Sommers correspondence~\cite{Villasenor-25}:
the bulk complex spectral statistics follow non-Hermitian random matrix theory even well within the parameter regime where the asymptotic semiclassical dynamics is regular.

By contrast, the long-time spectral window [green dots in Fig.~\ref{fig:GHS}\,(b)] exhibits a qualitatively distinct dependence on the kick strength $k_1$.
Here, the mean spacing ratio $\braket{r}$ grows much more gradually with $k_1$,
remaining close to the Poisson value $\braket{r} = 2/3$ and well below the random-matrix value $\braket{r} \simeq 0.738$ in the weak-kick regular regime.
It continues to increase across the intermediate regime and approaches $\braket{r} \simeq 0.738$ only around $k_1 \simeq 2.5$,
close to the kick strength at which the fraction of chaotic initial conditions approaches unity ($k_1 \simeq 2.4$).
Restricting the spectral analysis to the slowly decaying modes thus brings the quantum spectral diagnostic into closer agreement with the asymptotic semiclassical phase diagram than the conventional bulk spectral statistics.

This contrast becomes pronounced in the full probability density functions of $r$ for kick strengths inside the regular ($k_1 = 0.75$) and chaotic ($k_1 = 6.0$) phases.
Within the short-time spectral window [Fig.~\ref{fig:GHS}\,(c)],
the probability densities for $k_1 = 0.75$ (blue dots) and $k_1 = 6.0$ (orange dots) are nearly indistinguishable and closely follow the random-matrix distribution (black dashed curve),
exhibiting the pronounced suppression at small $r$.
The rapidly decaying bulk modes hence exhibit the characteristic random-matrix level repulsion regardless of whether the asymptotic semiclassical dynamics is regular or chaotic.

Remarkably, the spectral statistics within the long-time window clearly distinguish the two dynamical regimes [Fig.~\ref{fig:GHS}\,(d)].
For $k_1 = 0.75$,
the probability density closely follows the complex Poisson distribution in Eq.~\eqref{eq:Poisson-complex-ratio} over the entire range $0 \leq r \leq 1$,
showing no level repulsion.
For $k_1 = 6.0$,
by contrast,
the probability density agrees closely with the random-matrix distribution,
exhibiting the strong suppression at small $r$ characteristic of the random-matrix level repulsion.
Notably, 
for $k_1 = 0.75$, 
the random-matrix statistics in the rapidly decaying spectral bulk coexist with the complex Poisson statistics among the slowly decaying modes within the same Lindbladian spectrum.
This coexistence provides a direct spectral manifestation of the distinction between the transient and asymptotic chaos, 
and elucidates its connection to the underlying semiclassical dynamics.

\subsection{Semiclassical limit and finite-size crossover}

Although the probability densities deep inside the regular and chaotic phases clearly distinguish the Poisson from random-matrix statistics [Fig.~\ref{fig:GHS}\,(d)],
the $k_1$ dependence of $\braket{r}$ in Fig.~\ref{fig:GHS}\,(b) reveals no sharp transition at the semiclassical phase boundaries.
Instead, $\braket{r}$ in the long-time spectral window varies smoothly with $k_1$,
deviating from the Poisson value before $k_1 \simeq 1.4$ and gradually crossing over to the random-matrix value near $k_1 \simeq 2.5$ through the intermediate regime.
Notably, this smooth behavior is consistent with the finite-$S$ nature of our quantum calculations.
In the semiclassical limit $S\to \infty$,
the effective Planck constant vanishes as $1/S \to 0$,
allowing sharp transitions between regular and chaotic classical attractors to emerge.
For finite $S$ ($S=50$ in Fig.~\ref{fig:GHS}),
however,
quantum fluctuations and limited phase-space resolution can smear sharp classical phase boundaries,
so that a sharp regular-to-chaotic transition in the $S\to\infty$ limit should manifest itself as a smooth crossover in a finite-$S$ quantum system.
The gradual variation of $\braket{r}$ observed in Fig.~\ref{fig:GHS}\,(b) is consistent with such a finite-$S$ crossover.

To determine whether this crossover sharpens into a transition at the semiclassical phase boundary as $S \to \infty$,
we need to perform a systematic finite-size scaling analysis for substantially larger values of $S$.
We must also examine how to choose the long-time spectral window as the spectrum becomes denser.
Since the Liouville-space dimension $\left( 2S+1 \right)^2$ grows quadratically with $S$,
the exact diagonalization of Lindbladians becomes computationally demanding,
particularly when many independent realizations are required to obtain statistically reliable distributions within a restricted long-time spectral window.
A systematic large-$S$ scaling analysis enabling reliable extrapolation to the semiclassical limit $S\to\infty$ remains an important issue for future work.
Despite these finite-size limitations,
the results in Fig.~\ref{fig:GHS} demonstrate that resolving the Liouvillian spectrum by decay timescale recovers a clearer correspondence between the quantum spectral statistics and the asymptotic semiclassical dynamics in the dissipative kicked top.

\section{Quantum-classical correspondence in an autonomous Lindbladian}
\label{sec: dimer}

To further test the timescale-resolved quantum-classical correspondence, 
we investigate a complementary autonomous model:
a dissipative quantum spin dimer governed by a time-independent Lindbladian.
In this model, changing the strength of nonlinearity allows us to tune the asymptotic semiclassical dynamics from regular to chaotic while leaving the bulk spectral statistics unchanged.
Using the Lyapunov exponent of the semiclassical dynamics as a diagnostic of chaos,
we study how closely the long-time spectral statistics capture the change in the underlying semiclassical dynamics.
A recent work has investigated the mean magnitude of the complex spacing ratio in different spectral windows of a similar dissipative spin dimer~\cite{Corps-26}.
Here, we demonstrate that the full spacing-ratio distributions in the long-time spectral window follow the random-matrix and Poisson statistics in the semiclassically chaotic and regular regimes,
respectively,
corroborating the quantum-classical correspondence.

\subsection{Dissipative spin dimer}

We consider two collective quantum spins $\bm{S}_1 = (S_1^x, S_1^y, S_1^z)$ and $\bm{S}_2 = (S_2^x, S_2^y, S_2^z)$ of identical spin magnitude $S$,
evolving according to the Lindblad master equation~\eqref{eq:lindblad_equation} with the Hamiltonian
\begin{equation}
    H = \Delta S_1^z + \frac{\chi}{S} \left[ (S_2^z)^2 - (S_1^z)^2 \right] + \frac{g}{S} \left( S_1^x S_2^x + S_1^y S_2^y \right),
    \label{eq:dimer_Hamiltonian}
\end{equation}
and the two jump operators 
\begin{equation}
    L_1 = \sqrt{\frac{\Gamma_1}{S}} S_1^{-},\quad L_2 = \sqrt{\frac{\Gamma_2}{S}} S_2^{+},
    \label{eq:dimer_jump_operators}
\end{equation}
with $S_j^{\pm} \coloneqq S_j^x \pm \ii S_j^y$ ($j = 1, 2$).
Here, $\Delta$ denotes the frequency detuning,
represented by a longitudinal field acting on spin $1$,
$\chi$ controls the uniaxial nonlinear torsion of opposite signs on the two spins,
and $g$ is the exchange coupling between them.
The jump operators $L_1$ and $L_2$ describe the incoherent spin loss on spin $1$ at rate $\Gamma_1$ and the incoherent spin gain on spin $2$ at rate $\Gamma_2$, respectively.
This competition between gain and loss drives the interacting dimer into a nonequilibrium steady state without external periodic driving.
The factors of $1/S$ ensure a well-defined semiclassical limit as $S \to \infty$,
for which $1/S$ plays the role of an effective Planck constant.

\subsection{Semiclassical dynamics and phase diagram}

In the semiclassical limit $S\to\infty$,
quantum fluctuations are suppressed,
and expectation values of operator products factorize.
Introducing the normalized classical spin vectors $\bm{m}_j \coloneqq \braket{\bm{S}_j}/S = (x_j, y_j, z_j)$ ($j = 1, 2$),
constrained to unit spheres $\left| \bm{m}_j \right| = 1$, 
we obtain the coupled nonlinear mean-field equations of motion:
\begin{align}
    \frac{d\bm{m}_1}{dt}
    &=
    \bm{b}_1 \times \bm{m}_1
    -
    \Gamma_1 \bm{m}_1 \times \left( \hat{\bm{z}} \times \bm{m}_1 \right), \label{eq:dimer_semiclassical_1}\\
    \frac{d\bm{m}_2}{dt}
    &=
    \bm{b}_2 \times \bm{m}_2
    +
    \Gamma_2 \bm{m}_2 \times \left( \hat{\bm{z}} \times \bm{m}_2 \right),
    \label{eq:dimer_semiclassical_2}
\end{align}
where $\hat{\bm{z}}$ is the unit vector along the $z$ axis, 
and the effective fields are given by
\begin{equation}
    \bm{b}_1 \coloneqq \left( g x_2,\, g y_2,\, \Delta - 2\chi z_1 \right),
    \quad
    \bm{b}_2 \coloneqq \left( g x_1,\, g y_1,\, 2\chi z_2 \right).
    \label{eq:dimer_effective_fields}
\end{equation}
The Lindbladian possesses weak $\mathrm{U} \left( 1 \right)$ symmetry under simultaneous rotations of both spins about the $z$ axis:
\begin{equation}
    \mathcal{L}\,[ U \left( \phi \right) \rho U^{\dagger} \left( \phi \right) ] = U \left( \phi \right) \mathcal{L}\,[\rho]\,U^{\dagger} \left( \phi \right)
\end{equation}
with $U \left( \phi \right) \coloneqq e^{\ii \phi (S_1^z + S_2^z)}$.
Correspondingly, Eqs.~\eqref{eq:dimer_semiclassical_1} and \eqref{eq:dimer_semiclassical_2} are invariant under simultaneous azimuthal rotations of $\bm{m}_1$ and $\bm{m}_2$ about $\hat{\bm{z}}$.
This symmetry reduces the dynamics on the four-dimensional phase space $S^2 \times S^2$ to an autonomous three-dimensional flow parametrized by $z_1$, $z_2$, and the relative azimuthal angle between the two spins.
Notably, three is the minimal dimension in which a smooth autonomous flow can support fixed points, limit cycles, and chaotic attractors.

\begin{figure}[t]
\centering
\includegraphics[width=1.0\linewidth]{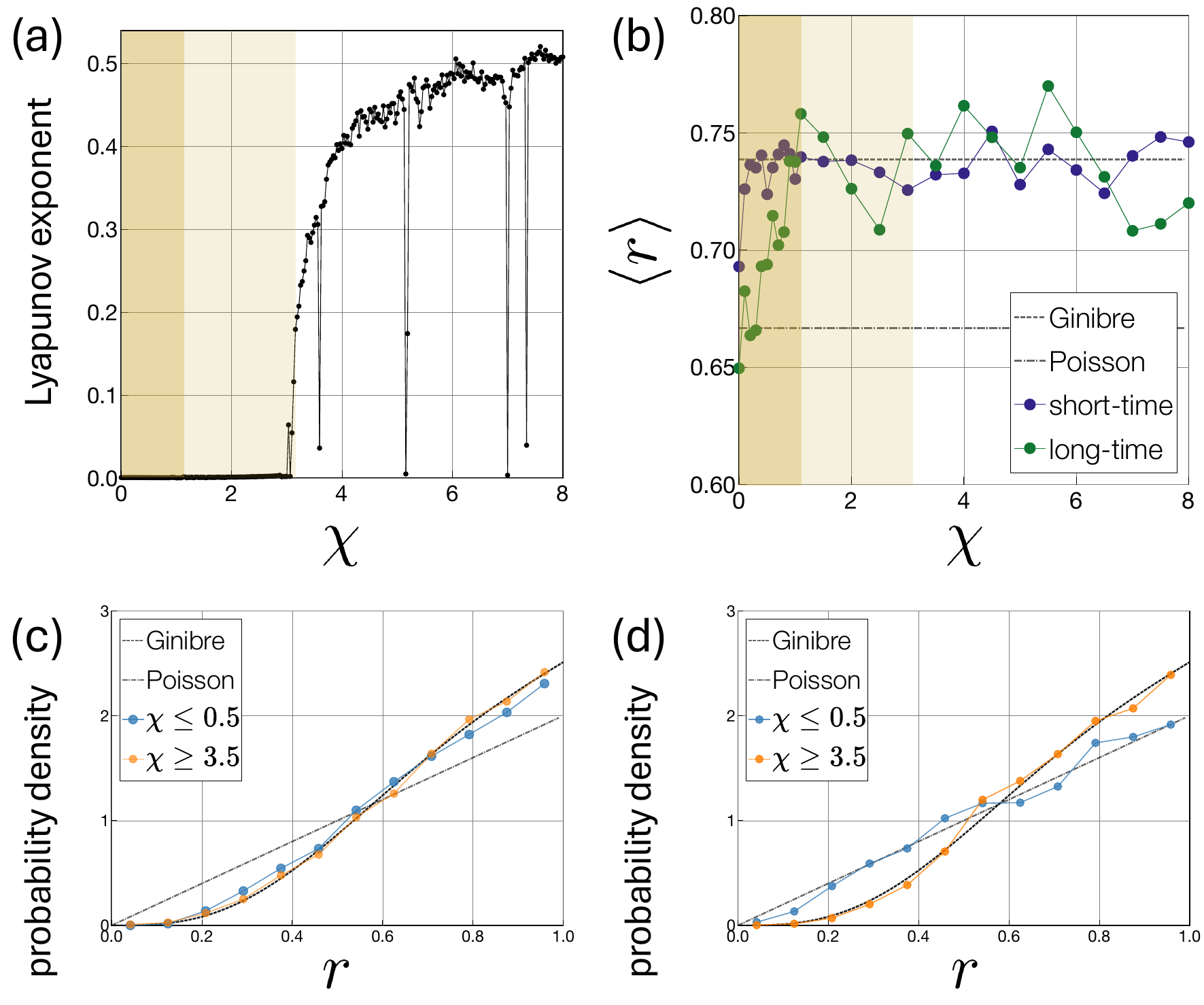} 
\caption{Long-time spectral statistics of the dissipative quantum spin dimer ($\Delta = 3.0$, $g=2.6$, $\Gamma_1 = 1.0$, $\Gamma_2 = 1.2$).
(a)~Largest Lyapunov exponent as a function of $\chi$ in the semiclassical dynamics $S\to\infty$.
Beige shaded regions: semiclassically regular phases characterized by stable fixed points ($0 \leq \chi \lesssim 1.1$) and limit cycles ($1.1 \lesssim \chi \lesssim 3.1$).
White region: semiclassically chaotic phase.
(b)~Mean spacing ratio $\braket{r}$ as a function of $\chi$ for the short-time spectral window (blue dots; $S=10$, $\left| \mathrm{Re}\,\lambda - \braket{\mathrm{Re}\,\lambda} \right| < 4$, $\left| \mathrm{Im}\,\lambda \right| < 25$; exact diagonalization) and long-time spectral window (green dots; $S=20$, $-6 \leq \mathrm{Re}\,\lambda < 0$, $\left| \mathrm{Im}\,\lambda \right| < 30$; Arnoldi iteration).
For each $\chi$, the long-time spectral statistics are obtained by collecting $r$ for $\left( \Delta, g \right) = \left( 3.0, 2.6 \right)$, $\left( 2.7, 2.6 \right)$, $\left( 3.3, 2.6 \right)$, $\left( 3.0, 2.4 \right)$, $\left( 3.0, 2.8 \right)$.
Black dashed lines: Ginibre and Poisson statistics.
(c, d)~Probability densities of the spacing ratio $r$ within the (c)~short-time and (d)~long-time spectral windows for $\chi = 0, 0.1, 0.2, \cdots, 0.5$ (blue dots) and $\chi = 3.5, 4.0, 4.5, \cdots, 8.0$ (orange dots).
Black dashed curves: Ginibre and Poisson statistics.}	
    \label{fig:dimer}
\end{figure}

With $\Delta = 3.0$, $g = 2.6$, $\Gamma_1 = 1.0$, and $\Gamma_2 = 1.2$, 
we numerically integrate Eqs.~\eqref{eq:dimer_semiclassical_1} and \eqref{eq:dimer_semiclassical_2}, 
and compute the largest Lyapunov exponent as a function of the nonlinearity $\chi$, 
as shown in Fig.~\ref{fig:dimer}\,(a).
Since $\mathrm{U} \left( 1 \right)$ symmetry gives rise to a vanishing Lyapunov exponent along the azimuthal direction, 
the largest Lyapunov exponent vanishes throughout the regular regimes and becomes strictly positive only in the chaotic phase.
Specifically, as we vary $\chi$ across $0 \leq \chi \leq 8$, 
the semiclassical dynamics exhibits the following three regimes:
\begin{itemize}
    \item A regular fixed-point phase for $0 \leq \chi \lesssim 1.1$ [darker beige region in Fig.~\ref{fig:dimer}\,(a)], 
    where trajectories asymptotically converge to stable fixed points of the reduced three-dimensional flow,
    corresponding to uniform precession about the $z$ axis;

    \item A regular limit-cycle phase for $1.1 \lesssim \chi \lesssim 3.1$ [lighter beige region in Fig.~\ref{fig:dimer}\,(a)], 
    in which a stable limit cycle emerges through a Hopf bifurcation at $\chi \simeq 1.1$ and coexists with a stable fixed point over part of this interval.
    The largest Lyapunov exponent remains zero;

    \item A chaotic phase for $\chi \gtrsim 3.1$ [white region in Fig.~\ref{fig:dimer}\,(a)], 
    where the largest Lyapunov exponent becomes positive and the asymptotic dynamics is governed by a strange chaotic attractor, 
    except within narrow periodic windows (e.g., $\chi \simeq 7.0$).
\end{itemize}

\subsection{Long-time spectral distinction between fixed-point and chaotic regimes}

To compare the semiclassical phase diagram with the quantum Lindbladian spectrum, 
we evaluate the spacing ratio $r = \left| \eta \right|$ in Eqs.~\eqref{eq:complex-spacing-ratio} and \eqref{eq:complex-spacing-ratio-magnitude} directly from the complex eigenvalues $\lambda$ of $\mathcal{L}$.
Owing to weak $\mathrm{U} \left( 1 \right)$ symmetry, 
the Liouville space decomposes into sectors labeled by the eigenvalue $K$ of the superoperator $[S_1^z + S_2^z, \,\cdot\,]$.
To avoid mixing uncorrelated spectra from different symmetry sectors, 
we restrict our analysis to the $K = 0$ sector, 
which contains the unique steady state $\lambda = 0$ and has the Liouville-space dimension 
\begin{equation}
D = \left( 2S+1 \right)^2 + \frac{2}{3} S \left( 2S+1 \right) \left( 4S+1 \right).
\end{equation}
We exclude real eigenvalues as reference points and count each complex-conjugate pair only once.

For large $S$, 
most Lindbladian eigenvalues lie in a dense spectral bulk with typical decay rates of $\mathcal{O} \left( S \right)$, 
whereas a sparse subset of slowly decaying modes near $\lambda = 0$ has decay rates of $\mathcal{O} \left( 1 \right)$ and controls the late-time relaxation.
We then examine the two representative spectral windows:
\begin{itemize}
    \item A short-time bulk spectral window, 
    $\left| \mathrm{Re}\,\lambda - \braket{\mathrm{Re}\,\lambda} \right| < 4$ and $\left| \mathrm{Im}\,\lambda \right| < 25$, 
    centered around the mean real part $\braket{\mathrm{Re}\,\lambda}$ of the spectrum.
    We compute the eigenvalues by exact diagonalization for $S = 10$ ($D=6181$);

    \item A long-time spectral window, 
    $-6 \leq \mathrm{Re}\,\lambda < 0$ and $\left| \mathrm{Im}\,\lambda \right| < 30$. 
    We compute the eigenvalues by the Arnoldi iteration for $S = 20$ ($D=45961$).
\end{itemize}
Since the spin dimer contains no intrinsic disorder and a single realization provides only a limited number of slowly decaying modes within the long-time window, 
we employ the ensemble construction described in Sec.~\ref{subsec:gap_statistics_definition} and collect $r$ across five nearby parameter sets 
$\left( \Delta, g \right) = \left( 3.0, 2.6 \right)$, $\left( 2.7, 2.6 \right)$, $\left( 3.3, 2.6 \right)$, $\left( 3.0, 2.4 \right)$, $\left( 3.0, 2.8 \right)$ 
for each $\chi$,
retaining only those parameter sets that belong to the corresponding semiclassical phase.

In Fig.~\ref{fig:dimer}\,(b),
we show the resulting mean spacing ratio $\braket{r}$ as a function of $\chi$ for both spectral windows.
In the short-time bulk window (blue dots), 
$\braket{r}$ immediately reaches the random-matrix value $\braket{r} \simeq 0.738$ and remains saturated throughout $\chi > 0$.
Thus, as in the dissipative kicked top [Fig.~\ref{fig:GHS}\,(b)], 
the bulk complex spectral statistics obey non-Hermitian random matrix theory irrespective of whether the asymptotic semiclassical dynamics is regular or chaotic.
By contrast, the long-time spectral window (green dots) responds to the change in the underlying asymptotic semiclassical dynamics.
Deep in the regular fixed-point phase ($0 \leq \chi \lesssim 0.5$),
$\braket{r}$ remains close to the two-dimensional Poisson value $\braket{r} = 2/3$.
In the semiclassically chaotic phase ($\chi \gtrsim 3.5$), 
on the other hand,
$\braket{r}$ is close to the random-matrix value.

This distinction becomes even clearer in the full probability density functions of $r$, 
as shown in Figs.~\ref{fig:dimer}\,(c, d).
We pool the data separately over the regular fixed-point regime ($\chi = 0, 0.1, 0.2, \cdots, 0.5$; blue dots) and the chaotic regime ($\chi = 3.5, 4.0, 4.5, \cdots, 8.0$; orange dots).
Within the short-time bulk window [Fig.~\ref{fig:dimer}\,(c)], 
the distributions for the two regimes are virtually indistinguishable and agree closely with the random-matrix distribution, 
exhibiting the pronounced suppression at small $r$.
Within the long-time spectral window [Fig.~\ref{fig:dimer}\,(d)], 
by contrast, 
the two distributions differ clearly. 
For $\chi \leq 0.5$, 
the probability density follows the complex Poisson distribution in Eq.~\eqref{eq:Poisson-complex-ratio} with no level repulsion. 
For $\chi \geq 3.5$, 
it reproduces the random-matrix distribution with clear signatures of level repulsion at small $r$.
Consequently, 
for $\chi \leq 0.5$, 
the non-Hermitian random-matrix statistics in the spectral bulk coexist with the complex Poisson statistics among the slowly decaying modes.
Semiclassically, 
this contrast reflects the structure of the slow relaxation spectrum.
Near a simple stable fixed point, 
the leading decay eigenvalues organize into regular ladders determined by nonnegative integer combinations of the linearized stability exponents, 
giving rise to uncorrelated spacing statistics. 
On the other hand,
no such regular hierarchy exists on a strange chaotic attractor, 
leading to the level repulsion among the slow modes.

\subsection{Limit-cycle regime and finite-size effects}

Figure~\ref{fig:dimer}\,(b) also reveals an intermediate regime corresponding to the limit-cycle phase ($1.1 \le \chi \le 3.1$).
Although the asymptotic semiclassical dynamics is nonchaotic with a vanishing largest Lyapunov exponent,
the mean spacing ratio $\braket{r}$ in the long-time spectral window deviates from the complex Poisson value $\braket{r} = 2/3$ and remains close to the random-matrix value $\braket{r} \simeq 0.738$ across the entire limit-cycle phase.
In this semiclassically nonchaotic regime, 
the spectral statistics in both short-time and long-time windows are consistent with random-matrix theory.
This behavior may reflect a fundamental asymmetry in the correspondence between semiclassical dynamics and Liouvillian spectral statistics.
Whereas the chaotic asymptotic dynamics may exhibit a certain degree of universality in generating the random-matrix statistics among slowly decaying modes, 
the semiclassically nonchaotic dynamics need not universally yield the complex Poisson statistics, 
especially in intrinsically nonlinear phases such as limit cycles.

At the same time, finite-size effects can also be relevant.
Persistent oscillations along a semiclassical limit cycle are sustained by a specific subset of Liouvillian modes with vanishing decay rates.
For finite $S$ ($S = 20$ in our calculations), however, a long-time spectral window of fixed depth ($-6 \le \mathrm{Re}\,\lambda < 0$) includes not only these limit-cycle modes but also additional relaxation modes with finite decay rates that do not contribute to the asymptotic limit cycle,
such as modes governing transient nonlinear relaxation toward the periodic attractor.
These additional relaxation modes can contribute to the local spectral correlations within the chosen window and give rise to the random-matrix statistics for finite $S$.
Distinguishing intrinsic spectral properties of quantum limit cycles from such finite-size effects requires a systematic scaling analysis toward larger $S$.

Overall, our results for the dissipative quantum spin dimer corroborate those for the dissipative kicked top in the setting of an autonomous Lindbladian.
Whereas the conventional bulk complex spectral statistics fail to capture the asymptotic semiclassical phase diagram, 
restricting the spectral analysis to slowly decaying modes restores the distinction between simple regular dynamics and dissipative chaos.

\section{Discussion}
    \label{sec: conclusion}

An important implication of this work is that spectral characterization of dissipative quantum chaos should be formulated with respect to the dynamical timescale of interest.  
When a controlled semiclassical limit exists, 
chaos is identified through the asymptotic dynamics that emerges after the short-time transient dynamics.  
Accordingly, its quantum counterpart should also be considered among the modes that govern the same long-time regime.  
In open quantum systems, these modes occupy only a narrow region of the complex spectrum near the steady state.  
The original Grobe-Haake-Sommers correspondence~\cite{Grobe-88} did not explicitly distinguish this slow spectral edge from the rapidly decaying spectral bulk.  
Consequently, the recently identified breakdown of that correspondence~\cite{Villasenor-24, Villasenor-25} can be understood not as a failure of spectral diagnostics themselves, 
but rather as a mismatch between the spectral region being sampled and the dynamical regime being characterized.
Our results support a refined quantum-classical correspondence based on the long-time spectral statistics.  
In the representative regimes studied here,
the level repulsion among slowly decaying modes distinguishes the chaotic dynamics from the simple regular dynamics. 
Resolving the spectrum according to decay timescale reconciles the spectral and dynamical diagnostics while preserving the central insight of the Grobe-Haake-Sommers proposal.

Establishing the correspondence analytically constitutes an important direction for future work.  
In Hamiltonian chaos for closed systems, 
trace formulas connect the spectra of quantum systems to semiclassical orbits~\cite{Gutzwiller-71, Hannay-84, Berry-85, Sieber-01, Muller-04, *Muller-05}.
It is worthwhile to investigate a counterpart in open systems and clarify how the long-time spectral statistics are related to the semiclassical chaotic dynamics. 
The effective field theory description may provide another route toward analytical understanding.  
In Hermitian disordered systems, nonlinear sigma models provide a systematic description of universal spectral correlations and their dependence on symmetry~\cite{Efetov-textbook}.  
Related nonlinear sigma models have been developed for non-Hermitian disordered systems~\cite{Nishigaki-02, Kulkarni-25, *Chen-25} and may be used to study the long-time spectral statistics of Lindbladians.

Additionally, the quantitative information contained in the long-time probability distributions may encode finer properties of chaos.  
For example, the level-repulsion exponents of the gap and gap-ratio distributions may be related to fundamental measures of classical chaos,
such as the Lyapunov exponents of the underlying chaotic dynamics and the fractal dimensions of the associated strange attractor.  
Systematic comparisons across different models may reveal the connection between classical dynamical quantities and quantum spectral statistics.
In this respect,
it is also worth investigating other statistical quantities, 
such as suitably defined spectral form factors.  

The steady-state spectral edge also poses a potentially interesting mathematical problem in random matrix theory.  
While the edge statistics have been studied for generic Hermitian and non-Hermitian random matrices (see, for example, Ref.~\cite{Cipolloni-21}),
the Lindbladian structure can change the spectral correlations around the steady state.
The exactly solvable random-jump ensemble discussed in Appendix~\ref{appendix: exact} provides one starting point, 
although a broader classification of the steady-state spectral correlations in random Lindbladians remains an open problem.
It is worth noting that only special cases involving a single jump operator are considered in Sec.~\ref{sec: random Lindbladians}.
Changing the number and statistical distributions of jump operators, as well as adding Hamiltonians, can give rise to distinct long-time spectral statistics.
Accordingly, the spectral statistics obtained in Sec.~\ref{sec: random Lindbladians} are not necessarily universal,
reflecting the diversity of dissipative quantum chaos.

Finally, eigenvalue correlations describe only one aspect of nonunitary quantum dynamics.  
Nonnormality and consequent nonorthogonality of left and right eigenoperators can affect transient amplification and spectral sensitivity without changing the eigenvalues themselves.  
The singular-value statistics and symmetrized-Lindbladian statistics studied in Appendices~\ref{appendix: SVD} and \ref{appendix: symmetrized} reproduce several qualitative features of the complex-eigenvalue statistics,
while also retaining information that is not encoded in the eigenvalues alone.
A more comprehensive theory of dissipative quantum chaos may require the joint statistics of eigenvalues and eigenoperators, as well as singular values and vectors.  
In particular,
nonnormality of Liouvillians can introduce a relaxation timescale that is not determined solely by the eigenvalue gap~\cite{Trefethen-Embree-textbook}.
A complete characterization of the hierarchy of dynamical timescales should consider the interplay between eigenvalues and eigenoperators.
The timescale-resolved perspective developed in this work should remain useful in such a broader framework, 
since each of these quantities can be organized according to the relaxation modes relevant to a chosen temporal regime.

\medskip
\begingroup
\renewcommand{\addcontentsline}[3]{}
\begin{acknowledgments}
K.K. is supported by JSPS KAKENHI Grants No.~JP24H00945, No.~JP26H02015, No.~JP26K06970, and No.~JP26K17046, and JST FOREST Program Grant No.~JPMJFR256P.
K.S. is supported by JSPS KAKENHI Grants No.~JP26H00388 and No.~JP26H02015.
\end{acknowledgments}
\endgroup

\appendix
    
\section{Singular-value statistics}
    \label{appendix: SVD}

In the main text, we focus on the complex eigenvalue spectrum of Lindbladians.
In particular, in Sec.~\ref{sec: general},
we organize complex eigenvalues according to their decay rates and introduce the gap and gap-ratio statistics near the steady state.  
In this appendix, we apply the same statistical measures to the singular-value spectrum of Lindbladians.
Since singular values are real and nonnegative by construction, 
they enable an unambiguous one-dimensional ordering even when the Lindbladian is non-Hermitian.  
Their statistics can thus provide a complementary perspective on the spectral structure.
The singular-value statistics of non-Hermitian random matrices were studied in Ref.~\cite{Kawabata-23SVD}.

\subsection{Formulation}

Let $\mathcal{L}^{\dagger}$ denote the adjoint of $\mathcal{L}$ with respect to the Hilbert-Schmidt inner product.  
The singular values $\sigma_{\alpha}\geq0$ of $\mathcal{L}$ are defined as the nonnegative square roots of the eigenvalues of the positive-semidefinite superoperator $\mathcal{L}^{\dagger}\mathcal{L}$. 
Since the steady state satisfies $\mathcal{L}[\rho_{\mathrm{ss}}]=0$, 
the Lindbladian always possesses at least one zero singular value.  
We order the distinct singular values as
\begin{equation}
    0
    =
    \sigma_{0}
    <
    \sigma_{1}
    <
    \sigma_{2}
    <
    \cdots,
    \label{eq:ordered_singular_values}
\end{equation}
and define the first two positive singular values by
\begin{equation}
    \Delta
    \coloneqq
    \sigma_{1},
    \qquad
    \Delta'
    \coloneqq
    \sigma_{2},
    \qquad
    \Delta'>\Delta>0.
    \label{eq:singular_value_gaps}
\end{equation}
Here, we use the same notation $\Delta$ and $\Delta'$ as in Sec.~\ref{sec: general} and analyze their statistics in a similar manner.

The physical interpretation of singular values differs from that of decay rates.
When $\mathcal{L}$ is normal, its singular values reduce to the absolute values of its eigenvalues.
For nonnormal Lindbladians, on the other hand, the smallest nonzero singular value is generally unrelated to the Liouvillian gap and does not directly determine a relaxation timescale.  
Instead, small singular values identify operator directions on which $\mathcal{L}$ acts only weakly, 
corresponding to approximate right zero modes of the generator.
Since singular values depend on both $\mathcal{L}$ and $\mathcal{L}^{\dagger}$, 
they can encode geometric information associated with nonorthogonality of eigenoperators that is not contained in complex eigenvalues alone. 
Furthermore, the suppression of the probability densities near $\Delta=0$ and $r=0$ signals repulsion among the smallest singular values.  
We investigate whether this singular-value repulsion reflects the same regular-chaotic distinction as the complex-eigenvalue statistics studied in the main text.

\subsection{Random Lindbladians}

We first consider the random Lindbladians introduced in
Sec.~\ref{sec: random Lindbladians}.  
We use the same two ensembles with non-Hermitian jump operators: 
the Ginibre unitary ensemble in class A and the complex symmetric Gaussian ensemble in class
AI$^{\dagger}$.  
The numerical data are averaged over $10^{4}$ independent realizations for each matrix dimension.

\begin{figure}[t]
\centering
\includegraphics[width=1.0\linewidth]{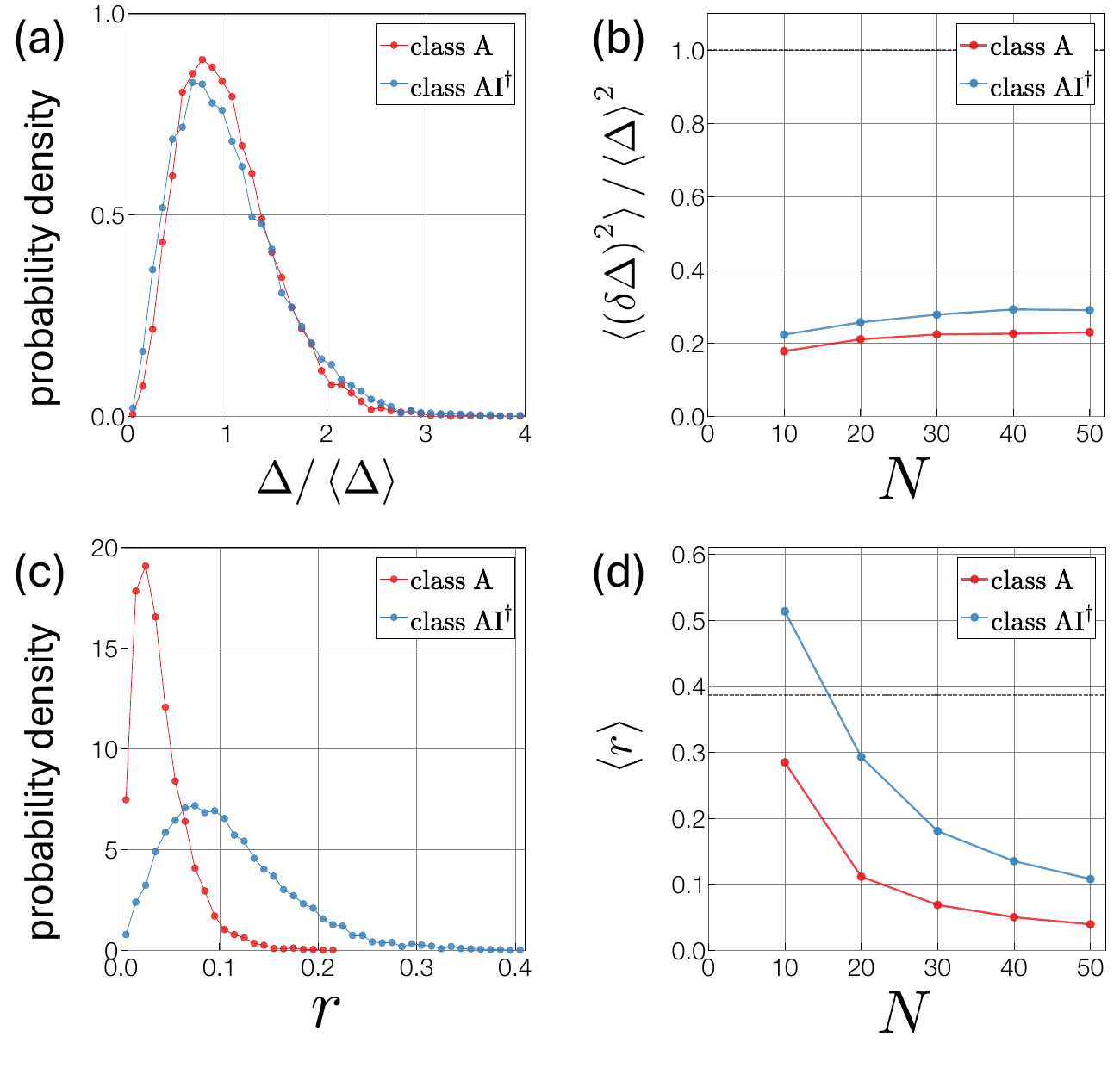} 
\caption{Singular-value gap and gap-ratio statistics of random Lindbladians.
The Hamiltonian is set to zero.
The $N \times N$ jump operator is drawn from the Ginibre unitary ensemble of non-Hermitian random matrices (red) or the Gaussian ensemble of non-Hermitian random matrices in class AI$^{\dag}$ (blue).
The numerical data are averaged over $10^4$ independent realizations.
(a)~Probability density of the normalized gap $\Delta/\braket{\Delta}$ ($N=50$).
(b)~Relative gap variance $\braket{\left( \delta \Delta \right)^2}/\braket{\Delta}^2 = \braket{\Delta^2}/\braket{\Delta}^2 - 1$ as a function of $N$.
Black dashed line: Poisson value $\braket{\left( \delta \Delta \right)^2}/\braket{\Delta}^2 = 1$.
(c)~Probability density of the gap ratio $r$ ($N=50$).
(d)~Mean gap ratio $\braket{r}$ as a function of $N$.
Black dashed line: Poisson value $\braket{r} = 2\log 2 -1$.}	
    \label{fig:SVD_random_Lindblad}
\end{figure}

\begin{table}[t]
	\centering
	\caption{Relative gap variance $\braket{\left( \delta \Delta \right)^2}/\braket{\Delta}^2 = \braket{\Delta^2}/\braket{\Delta}^2 - 1$ and mean gap ratio $\braket{r}$ for the singular-value statistics.
    ``GUE" and ``GOE" denote the mean level-spacing ratios in the spectral bulk of Hermitian random matrices drawn from the Gaussian unitary and orthogonal ensembles, respectively~\cite{Atas-13}.
    ``Lindbladian" denotes the numerical values for each symmetry class obtained by averaging over $10^4$ independent realizations of $50 \times 50$ random jump operators.}
	\label{tab: SVD random Lindblad}
     \begin{tabular}{ccc} \hline \hline
    ~~~Model~~~ & ~~~$\braket{\left( \delta \Delta \right)^2}/\braket{\Delta}^2$~~~ & ~~~$\braket{r}$~~~ \\ \hline
    Poisson & $1$ & $0.3863$ \\ \hline
    GUE & -- & $0.6027$ \\ 
    GOE & -- & $0.5359$ \\ \hline
    Lindbladian (class A) & $0.2291$ & $0.0393$ \\
    Lindbladian (class AI$^{\dag}$) & $0.2897$ & $0.1079$ \\ \hline \hline
  \end{tabular}
\end{table}

In Fig.~\ref{fig:SVD_random_Lindblad}\,(a), we show the probability densities of the normalized singular-value gap for $N=50$.  
For both symmetry classes, the probability density is strongly suppressed as $\Delta \rightarrow0$ and reaches its maximum near $\Delta/\braket{\Delta}\simeq1$.  
The distributions are also considerably narrower than the Poisson distribution in Eq.~\eqref{eq:poisson_gap}.  
These features indicate repulsion between the exact zero singular value associated with the steady state and the smallest positive singular value.
The normalized gap fluctuations shown in Fig.~\ref{fig:SVD_random_Lindblad}\,(b) and Table~\ref{tab: SVD random Lindblad} remain well below the Poisson value $\mathcal{V}_{\Delta} = 1$ throughout the accessible range of $N$.  
The distribution for class A is narrower than that for class $\mathrm{AI}^{\dagger}$.  
Although both ensembles exhibit a modest increase with $N$, 
the values remain far below the Poisson value.
Notably, these normalized gap fluctuations are comparable to those obtained from the complex-eigenvalue gaps in Sec.~\ref{sec: random Lindbladians};
compare Table~\ref{tab: random Lindblad} with Table~\ref{tab: SVD random Lindblad}.

In Fig.~\ref{fig:SVD_random_Lindblad}\,(c), we show the singular-value gap-ratio distributions.  
For both classes, the probability density is suppressed at $r=0$ and exhibits a maximum at a small but nonzero value of $r$.  
This behavior indicates that an arbitrarily small value of either $\Delta$ or $\Delta'-\Delta$ relative to the other interval is prohibited.  
The distribution for class A has a particularly narrow maximum closer to the origin, 
whereas that for class AI$^{\dagger}$ is broader and extends to larger values of $r$.
As shown in Fig.~\ref{fig:SVD_random_Lindblad}\,(d), the mean gap ratio exhibits a stronger finite-size dependence than the normalized gap fluctuations. 
Notably, while the gap statistics exhibit broadly similar behavior for eigenvalues and singular values, 
the corresponding gap-ratio statistics differ substantially.
This contrast demonstrates that singular values contain information that is not necessarily reducible to
complex eigenvalues, 
even though both spectra exhibit level repulsion near the steady state.

\begin{figure}[t]
\centering
\includegraphics[width=1.0\linewidth]{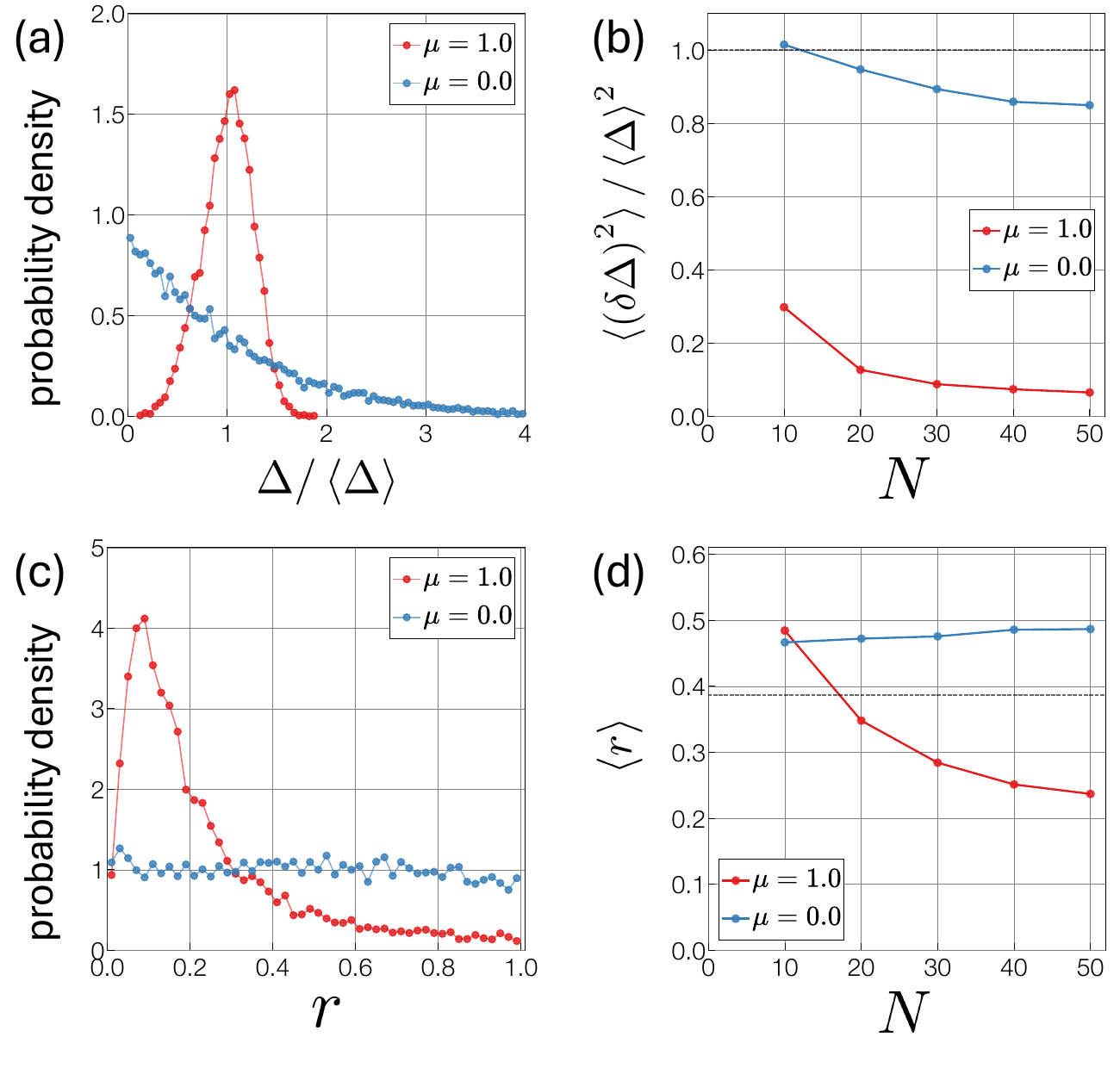} 
\caption{Singular-value gap and gap-ratio statistics of the Mondal-Santos-Sinha model in the absence of projection for $\mu = 1.0$ (red) and $\mu = 0.0$ (blue) ($\gamma = 0.5$, $\chi = 0.0$).
The numerical data are averaged over $10^4$ independent realizations.
(a)~Probability density of the normalized gap $\Delta/\braket{\Delta}$ ($N=50$).
(b)~Relative gap variance $\braket{\left( \delta \Delta \right)^2}/\braket{\Delta}^2 = \braket{\Delta^2}/\braket{\Delta}^2 - 1$ as a function of $N$.
Black dashed line: Poisson value $\braket{\left( \delta \Delta \right)^2}/\braket{\Delta}^2 = 1$.
(c)~Probability density of the gap ratio $r$ ($N=50$).
(d)~Mean gap ratio $\braket{r}$ as a function of $N$.
Black dashed line: Poisson value $\braket{r}= 2 \log 2 - 1$.}	
    \label{fig:SVD_MSS1}
\end{figure}

\subsection{Mondal-Santos-Sinha model}

Next, we apply the singular-value statistics to the Mondal-Santos-Sinha model~\cite{Mondal-25} studied in Sec.~\ref{sec: MSS}.  
We first set $\chi=0$, so that the random Hamiltonian perturbation acts without projection, 
and compare the chaotic regime $\mu=1$ with the regular regime $\mu=0$.  
In Fig.~\ref{fig:SVD_MSS1}\,(a), we show the normalized singular-value gap distributions for $N=50$.  
In the chaotic regime $\mu=1$, the distribution is narrowly concentrated around $\Delta/\braket{\Delta} = 1$ and strongly suppressed near $\Delta = 0$.
By contrast, the distribution for $\mu=0$ remains nonzero as $\Delta\rightarrow0$ and possesses a broad tail.  
The singular-value gap thus distinguishes the two regimes in a similar manner to the complex-eigenvalue gap studied in Sec.~\ref{sec: MSS}.
In Fig.~\ref{fig:SVD_MSS1}\,(b), 
we show the finite-size behavior of the normalized gap fluctuations.  
For $\mu=1$, the variance decreases rapidly with increasing $N$, 
while for $\mu=0$ it remains of order unity.
For $N=50$, we obtain 
\begin{equation}
    \mathcal{V}_{\Delta}
    =
    \begin{cases}
        0.0649
        & \left( \mu=1 \right),
        \\
        0.8498
        & \left( \mu=0 \right).
    \end{cases}
    \label{eq:SVD_MSS_unprojected_variances}
\end{equation}
The value in the regular regime is substantially closer to the Poisson value than that in the chaotic regime.
The particularly small variance for $\mu=1$ shows that the smallest positive singular value exhibits only weak fluctuations relative to its ensemble mean.

The gap-ratio distributions in Fig.~\ref{fig:SVD_MSS1}\,(c) provide a complementary distinction.  
For $\mu=1$, the probability density is suppressed near $r=0$ and exhibits a pronounced maximum at a small but nonzero value.  
For $\mu=0$, the distribution is nearly flat over much of the interval $0\leq r\leq1$ and remains nonzero even at $r=0$.
Although the singular-value statistics in the regular regime do not quantitatively follow the simple Poisson ratio distribution in Eq.~\eqref{eq:poisson_gap_ratio},
the presence or absence of small-$r$ suppression clearly separates the chaotic and regular regimes.
In Fig.~\ref{fig:SVD_MSS1}\,(d), we show the corresponding mean gap ratios $\braket{r}$.  
For $N=50$, we find
\begin{equation}
    \braket{r}
    =
    \begin{cases}
        0.2369
        & \left( \mu=1 \right),
        \\
        0.4866
        & \left( \mu=0 \right).
    \end{cases}
    \label{eq:SVD_MSS_unprojected_mean_ratios}
\end{equation}
The value in the regular regime is above the Poisson value $\braket{r} = 2\log2 -1 \simeq 0.3863$ and rather close to
the value $1/2$ corresponding to a uniform distribution of $r$.  
In the chaotic regime, the mean singular-value gap ratio is close to the complex-eigenvalue counterpart obtained in Sec.~\ref{sec: MSS};
compare Eqs.~\eqref{eq:Mondal_unprojected_mean_ratios} and \eqref{eq:SVD_MSS_unprojected_mean_ratios}.  
The singular-value statistics thus reproduce the qualitative distinction between the regular and chaotic dynamics.

\begin{figure}[t]
\centering
\includegraphics[width=1.0\linewidth]{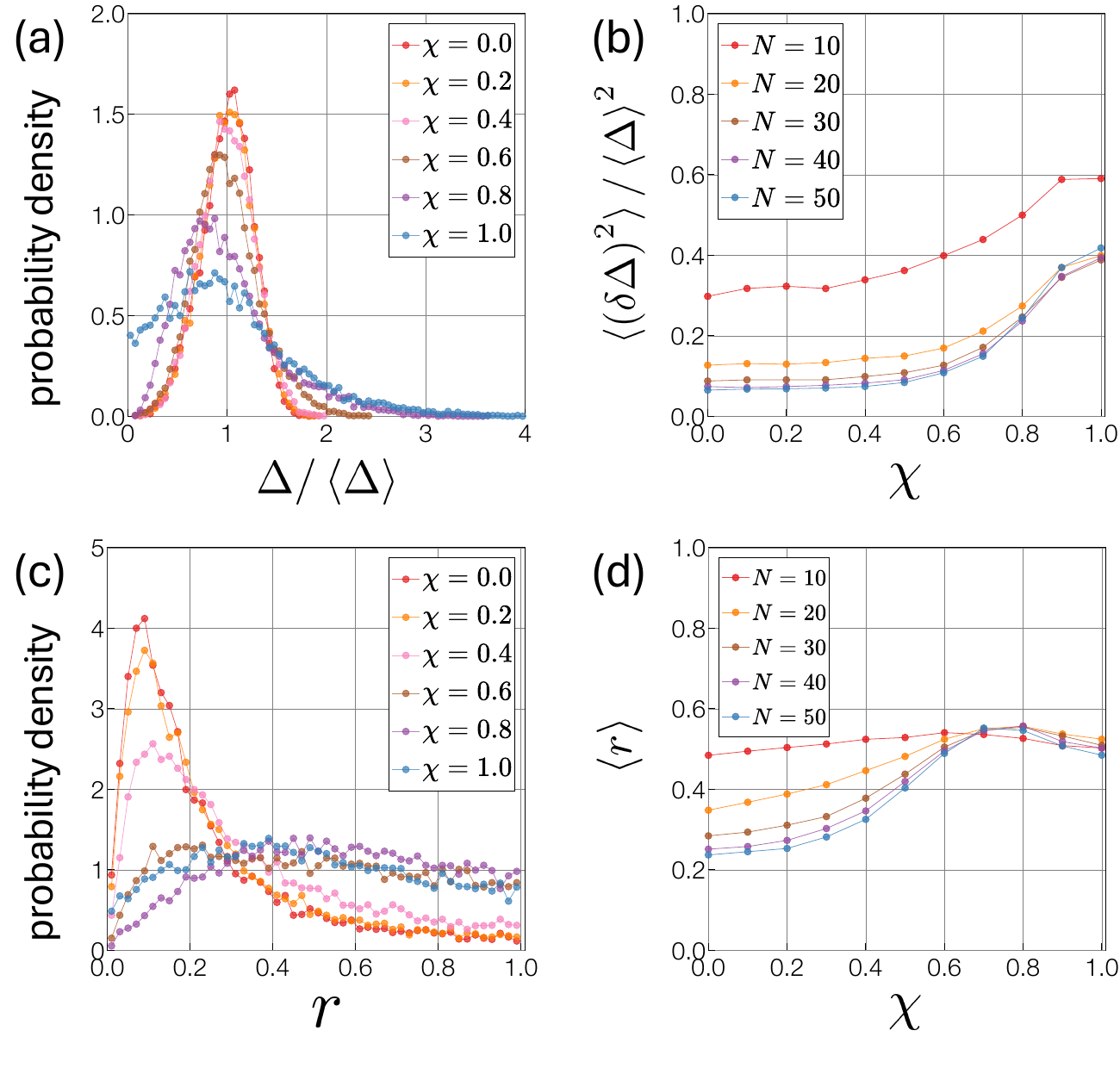} 
\caption{Singular-value gap and gap-ratio statistics of the Mondal-Santos-Sinha model in the presence of projection ($\mu=1.0$, $\gamma = 0.5$).
The numerical data are averaged over $10^4$ independent realizations.
(a)~Probability density of the normalized gap $\Delta/\braket{\Delta}$ ($N=50$).
(b)~Relative gap variance $\braket{\left( \delta \Delta \right)^2}/\braket{\Delta}^2 = \braket{\Delta^2}/\braket{\Delta}^2 - 1$ as a function of $\chi$.
(c)~Probability density of the gap ratio $r$ ($N=50$).
(d)~Mean gap ratio $\braket{r}$ as a function of $\chi$.}	
    \label{fig:SVD_MSS2}
\end{figure}

Finally, we fix $\mu=1$ and vary the projection strength $\chi$, 
using the same setup as in Sec.~\ref{sec: MSS}.  
Increasing $\chi$ suppresses the random mixing of the states that dominate the regular steady state,
while the bulk complex spectrum remains random-matrix-like.  
We use this regime to test whether the singular-value edge is sensitive to the change from chaotic to regular long-time dynamics.
The normalized gap distributions in Fig.~\ref{fig:SVD_MSS2}\,(a) evolve systematically with $\chi$.  
For small $\chi$, they remain narrow and strongly suppressed near $\Delta = 0$.
As the projection becomes stronger, 
the peak broadens and probability weight develops both near $\Delta = 0$ and in the large-gap tail.  
For $\chi=1$, the distribution is nonzero at $\Delta = 0$ and no longer exhibits the clear repulsion characteristic of the unprojected chaotic regime.
This evolution is quantified by the relative gap variance shown in Fig.~\ref{fig:SVD_MSS2}\,(b).  
The variance changes only weakly for $0\leq\chi\lesssim0.4$, 
begins to increase around $\chi = 0.5$, and grows particularly rapidly around $\chi=0.8$.  
The same qualitative behavior appears for all matrix dimensions considered, 
with finite-size effects becoming pronounced for strong projection.

The gap-ratio distributions in Fig.~\ref{fig:SVD_MSS2}\,(c) exhibit a corresponding disappearance of level repulsion.
For small $\chi$, the distribution has a sharp maximum at a small but nonzero $r$ and is suppressed at the origin.  
As $\chi$ increases, this maximum is reduced, and increasing probability weight accumulates near $r=0$.  
For $\chi=1$, the distribution is broadly spread and remains nonzero at the origin, as expected for the regular long-time behavior.
The mean gap ratio in Fig.~\ref{fig:SVD_MSS2}\,(d) exhibits nonmonotonic behavior.  
It initially increases, reaches its largest value around $\chi=0.8$, and subsequently decreases.  
This nonmonotonicity arises from a broad redistribution of the two inequivalent intervals contributing to the ratio.
At the full projection $\chi=1$, the mean ratio $\braket{r}=0.4847$ is nearly identical to the value $0.4866$ obtained in the globally regular regime $\mu=0$.  

Both singular-value and complex-eigenvalue statistics undergo their most pronounced changes around $\chi=0.8$.  
The system sizes accessible numerically do not determine whether this behavior becomes a sharp transition or remains a rapid crossover as $N$ increases.  
In either case, the singular-value edge detects the reorganization from chaotic to regular long-time behavior that is invisible in the bulk spectrum.
These results demonstrate that the singular-value statistics can reproduce the qualitative signatures found in the complex-eigenvalue spectrum.  
The detailed probability densities and finite-size behavior, however, differ substantially from the complex-eigenvalue statistics. 
Since singular values probe approximate zero modes and are sensitive to the relation between left and right eigenoperators, 
these differences can carry independent physical information,
suggesting the role of singular-value statistics as complementary probes of dissipative quantum chaos.

\section{Symmetrized Lindbladians}
    \label{appendix: symmetrized}

In the main text, we focus on the complex eigenvalue spectrum of Lindbladians and its organization according to decay timescales.  
As discussed in Sec.~\ref{sec: general}, however, eigenvalues alone do not necessarily provide complete characterization of the nonunitary dynamics.
Relaxation can also depend on the nonorthogonality of left and right eigenoperators, as well as on the geometry induced by the steady state.  
Here, we examine a complementary construction that incorporates these features through symmetrized Lindbladians~\cite{Alicki-76, Mori-23}.  
We first summarize its definition and dynamical interpretation, and then study its spectral-edge statistics for the random Lindbladians considered in Sec.~\ref{sec: random Lindbladians}.

\subsection{Formulation}

We begin with the Hilbert-Schmidt inner product between two operators,
\begin{equation}
    \braket{A, B}_{\mathrm{HS}}
    \coloneqq
    \operatorname{Tr}
    \left(
        A^{\dagger}B
    \right).
    \label{eq:Hilbert_Schmidt_inner_product}
\end{equation}
The Hilbert-Schmidt adjoint of the Lindbladian $\mathcal{L}$ is denoted by $\widetilde{\mathcal{L}}$ and defined through
\begin{equation}
    \braket{A, \mathcal{L}[B]}_{\mathrm{HS}}
    \eqqcolon
    \braket{\widetilde{\mathcal{L}}[A], B}_{\mathrm{HS}}.
    \label{eq:Hilbert_Schmidt_adjoint}
\end{equation}
For the Lindbladian in Eq.~\eqref{eq:lindblad_equation}, $\widetilde{\mathcal{L}}$ is explicitly given as
\begin{equation}
    \widetilde{\mathcal{L}}[A]
    =
    \ii[H,A]
    +
    \sum_{\mu}
    \left(
        L_{\mu}^{\dagger} A L_{\mu}
        -
        \frac{1}{2}
        \left\{
            L_{\mu}^{\dagger}L_{\mu},A
        \right\}
    \right).
    \label{eq:Heisenberg_Lindbladian}
\end{equation}
In particular, we have
$\widetilde{\mathcal{L}}[I]=0$, reflecting trace preservation of the time evolution.

Let $\rho_{\mathrm{ss}}$ be the unique full-rank steady state.  
The steady-state inner product is defined by
\begin{equation}
    \braket{A, B}_{\mathrm{ss}}
    \coloneqq
    \operatorname{Tr}
    \left(
        A^{\dagger}B\rho_{\mathrm{ss}}
    \right).
    \label{eq:steady_state_inner_product}
\end{equation}
We denote by
$\widetilde{\mathcal{L}}^{\ddagger}$ the adjoint of
$\widetilde{\mathcal{L}}$ with respect to this inner product:
\begin{equation}
    \braket{A, \widetilde{\mathcal{L}}[B]
    }_{\mathrm{ss}}
    =
    \braket{\widetilde{\mathcal{L}}^{\ddagger}[A], B}_{\mathrm{ss}}.
    \label{eq:steady_state_adjoint_definition}
\end{equation}
Using the Hilbert-Schmidt duality between
$\mathcal{L}$ and $\widetilde{\mathcal{L}}$, we obtain
\begin{equation}
    \widetilde{\mathcal{L}}^{\ddagger}[A]
    =
    \mathcal{L}
    \left[
        A\rho_{\mathrm{ss}}
    \right]
    \rho_{\mathrm{ss}}^{-1}.
    \label{eq:steady_state_adjoint}
\end{equation}
The dependence on $\rho_{\mathrm{ss}}$ distinguishes
$\widetilde{\mathcal{L}}^{\ddagger}$ from the ordinary
Hilbert-Schmidt adjoint.

Then, the symmetrized Lindbladian is defined as
\begin{equation}
    \widetilde{\mathcal{L}}_{\mathrm{s}}
    \coloneqq
    \frac{1}{2}
    \left(
        \widetilde{\mathcal{L}}
        +
        \widetilde{\mathcal{L}}^{\ddagger}
    \right).
    \label{eq:symmetrized_Lindbladian}
\end{equation}
By construction, it is self-adjoint with respect to the steady-state inner product,
\begin{equation}
    \braket{A, \widetilde{\mathcal{L}}_{\mathrm{s}}[B]}_{\mathrm{ss}}
    =
    \braket{\widetilde{\mathcal{L}}_{\mathrm{s}}[A], B}_{\mathrm{ss}}.
    \label{eq:symmetrized_self_adjoint}
\end{equation}
It also satisfies
\begin{equation}
    \widetilde{\mathcal{L}}_{\mathrm{s}}[I]
    =
    0,
    \qquad
    \braket{A, \widetilde{\mathcal{L}}_{\mathrm{s}}[A]}_{\mathrm{ss}}
    \leq
    0.
    \label{eq:symmetrized_negative_semidefinite}
\end{equation}
As a result, its eigenvalues are real and nonpositive.  
Unlike the original Lindbladian, which generates the physical time evolution of density matrices, $\widetilde{\mathcal{L}}_{\mathrm{s}}$ is an auxiliary self-adjoint superoperator constructed from both the dynamical generator and its steady state.  
Its primary role is to characterize contraction with respect to the steady-state norm.

To clarify the dynamical significance, suppose that the zero eigenvalue of $\widetilde{\mathcal{L}}_{\mathrm{s}}$ is nondegenerate and order its eigenvalues as
\begin{equation}
    0
    =
    \xi_{0}
    >
    \xi_{1}
    \geq
    \xi_{2}
    \geq
    \cdots .
    \label{eq:symmetrized_ordered_spectrum_general}
\end{equation}
The symmetrized Lindbladian gap is defined as
\begin{equation}
    \Delta_{\mathrm{s}}
    \coloneqq
    -\xi_{1} > 0.
    \label{eq:symmetrized_gap_general}
\end{equation}
For a Hermitian operator $A$ satisfying
$\operatorname{Tr}\left(A\rho_{\mathrm{ss}}\right)=0$, 
let us consider the steady-state autocorrelation function
\begin{equation}
    C_{A}(t)
    \coloneqq
    \operatorname{Tr}
    \left[
        A(t)A\rho_{\mathrm{ss}}
    \right],
    \qquad
    A(t)
    \coloneqq
    e^{t\widetilde{\mathcal{L}}}[A].
    \label{eq:steady_state_autocorrelation}
\end{equation}
The symmetrized gap then provides the finite-time bound~\cite{Mori-23}
\begin{equation}
    \left|
        C_{A}(t)
    \right|
    \leq
    e^{-\Delta_{\mathrm{s}}t}
    C_{A}(0)
    \qquad
    \left(
        t\geq0
    \right).
    \label{eq:symmetrized_autocorrelation_bound}
\end{equation}
By contrast, the ordinary Liouvillian gap
\begin{equation}
    \Delta
    \coloneqq
    \min_{\alpha\neq0}
    \left(
        -\operatorname{Re}\lambda_{\alpha}
    \right)
    \label{eq:ordinary_Liouvillian_gap_appendix}
\end{equation}
determines the asymptotic exponential decay but does not generally provide a uniform finite-time bound.  
The two gaps obey
\begin{equation}
    0
    \leq
    \Delta_{\mathrm{s}}
    \leq
    \Delta.
    \label{eq:symmetrized_gap_inequality}
\end{equation}
They coincide for
\begin{equation}
    [
        \widetilde{\mathcal{L}},
        \widetilde{\mathcal{L}}^{\ddagger}
    ]
    =
    0,
    \label{eq:steady_state_normality}
\end{equation}
which includes the Lindblad dynamics satisfying quantum detailed balance.
Away from detailed balance, the difference between $\Delta_{\mathrm{s}}$ and $\Delta$ reflects dynamical information that is not necessarily encoded in the complex eigenvalues alone.

\begin{figure}[t]
\centering
\includegraphics[width=1.0\linewidth]{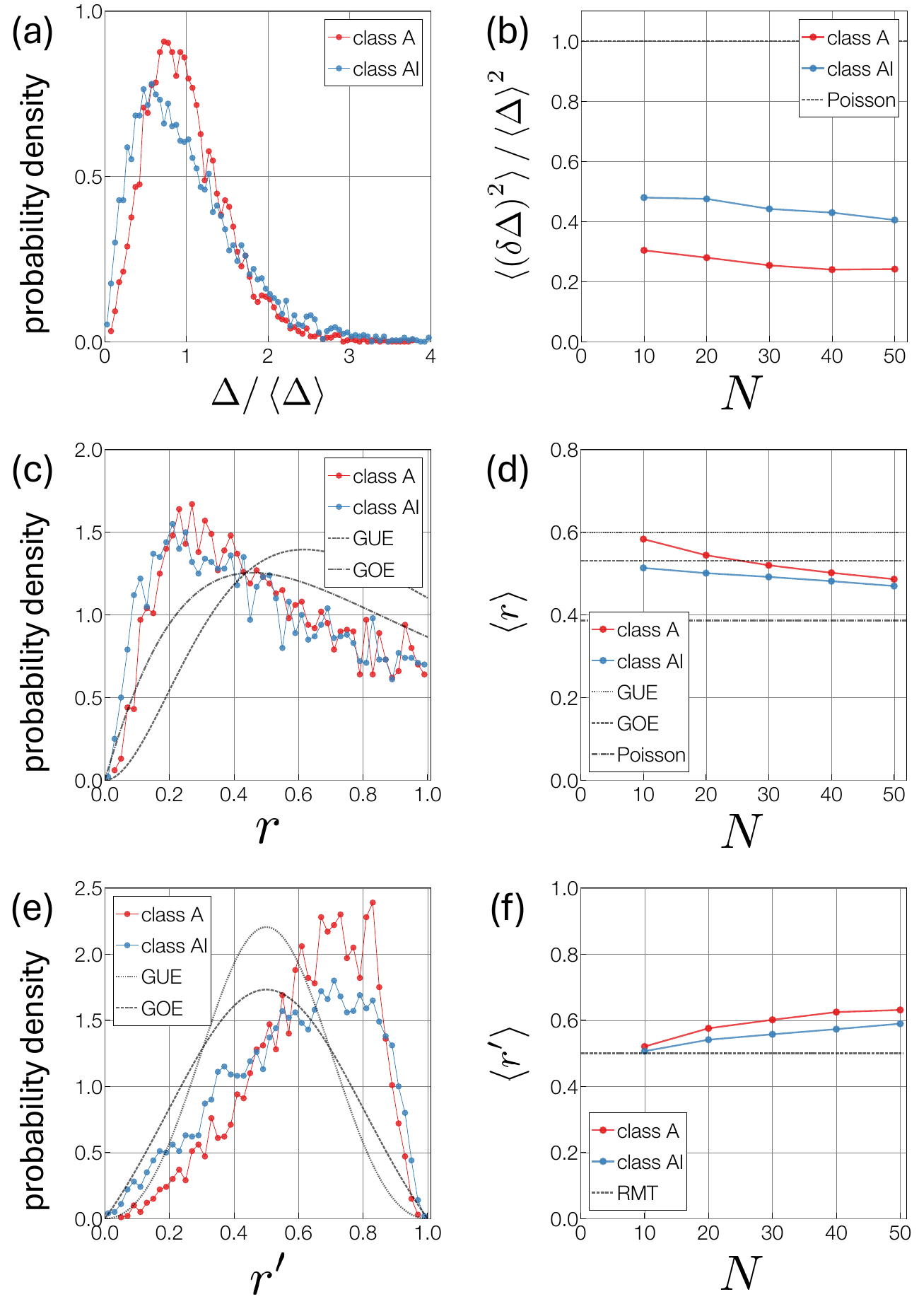} 
\caption{Gap and gap-ratio statistics of random symmetrized Lindbladians.
The Hamiltonian is set to zero.
The $N \times N$ jump operator is drawn from the Ginibre unitary ensemble of non-Hermitian random matrices (red) or the Gaussian ensemble of non-Hermitian random matrices in class AI$^{\dag}$ (blue).
The numerical data are averaged over $10^4$ independent realizations.
Black dashed lines: 
Poisson statistics and random-matrix statistics from the Gaussian unitary or orthogonal ensemble.
(a)~Probability density of the normalized gap $\Delta/\braket{\Delta}$ ($N=50$).
(b)~Relative gap variance $\braket{\left( \delta \Delta \right)^2}/\braket{\Delta}^2 = \braket{\Delta^2}/\braket{\Delta}^2 - 1$ as a function of $N$.
(c)~Probability density of the gap ratio $r$ ($N=50$).
(d)~Mean gap ratio $\braket{r}$ as a function of $N$.
(e)~Probability density of the gap ratio $r'$ ($N=50$).
(f)~Mean gap ratio $\braket{r'}$ as a function of $N$.}	
    \label{fig:symmetrized}
\end{figure}

\begin{table}[t]
	\centering
	\caption{Relative gap variance $\braket{\left( \delta \Delta \right)^2}/\braket{\Delta}^2 = \braket{\Delta^2}/\braket{\Delta}^2 - 1$ and mean gap ratios $\braket{r}$, $\braket{r'}$ of random symmetrized Lindbladians.
    ``GUE" and ``GOE" denote the mean level-spacing ratios in the spectral bulk of Hermitian random matrices drawn from the Gaussian unitary and orthogonal ensembles, respectively~\cite{Atas-13}.
    ``Lindbladian" denotes the numerical values for each symmetry class obtained by averaging over $10^4$ independent realizations of $50 \times 50$ random jump operators.}
	\label{tab:symmetrized}
     \begin{tabular}{cccc} \hline \hline
    ~~~Model~~~ & ~~~$\braket{\left( \delta \Delta \right)^2}/\braket{\Delta}^2$~~~ & ~~~$\braket{r}$~~~ & ~~~$\braket{r'}$~~~\\ \hline
    Poisson & $1$ & $0.3863$ & $1/2$ \\ \hline
    GUE & -- & $0.6027$ & $1/2$\\ 
    GOE & -- & $0.5359$ & $1/2$ \\ \hline
    Lindbladian (class A) & $0.2415$ & $0.4864$ & $0.6311$ \\
    Lindbladian (class AI$^{\dag}$) & $0.4048$ & $0.4699$ & $0.5896$ \\\hline \hline
  \end{tabular}
\end{table}

\subsection{Random symmetrized Lindbladians}
\label{app:random_symmetrized_Lindbladians}

We now apply the construction above to the random Lindbladians introduced in Sec.~\ref{sec: random Lindbladians}.  
We set $H=0$ and consider a single $N\times N$ non-Hermitian jump operator $L$, 
drawn either from the Ginibre unitary ensemble in class A or from the complex symmetric Gaussian ensemble in class $\mathrm{AI}^{\dagger}$.  
For each realization, we first obtain the full-rank steady state $\rho_{\mathrm{ss}}$, 
construct $\widetilde{\mathcal{L}}_{\mathrm{s}}$ according to Eq.~\eqref{eq:symmetrized_Lindbladian}, and diagonalize it.  
The numerical results in Fig.~\ref{fig:symmetrized} are averaged over $10^{4}$ independent realizations.

The single-jump ensembles considered here exhibit exact degeneracies in the symmetrized spectrum.  
In particular, the zero eigenvalue is $N$-fold degenerate, 
while each strictly negative eigenvalue is doubly degenerate.  
As in Sec.~\ref{sec: general},
we count each exactly degenerate multiplet only once.  
We then order the distinct eigenvalues as
\begin{equation}
    0
    =
    \xi_{0}
    >
    \xi_{1}
    >
    \xi_{2}
    >
    \cdots
\end{equation}
and define
\begin{equation}
    \Delta
    \coloneqq
    -\xi_{1},
    \qquad
    \Delta'
    \coloneqq
    -\xi_{2},
    \qquad
    \Delta'>\Delta>0.
    \label{eq:symmetrized_edge_gaps}
\end{equation}
The quantity $\Delta$ measures the separation from the entire zero eigenspace to the first strictly negative spectral multiplet. 

We use the relative gap variance $\mathcal{V}_{\Delta}$ and the edge gap ratio $r$ defined in Sec.~\ref{sec: general}, 
with $\Delta$ and $\Delta'$ now understood as the symmetrized gaps in Eq.~\eqref{eq:symmetrized_edge_gaps}.  Figure~\ref{fig:symmetrized}\,(a) shows that the normalized gap distributions for both symmetry classes are strongly suppressed as $\Delta\rightarrow0$.
Thus, the first strictly negative spectral multiplet is unlikely to approach the zero eigenspace arbitrarily closely.  
This behavior indicates the level repulsion at the nonzero edge of the symmetrized spectrum.

The corresponding relative variances are shown in Fig.~\ref{fig:symmetrized}\,(b). 
They remain well below the Poisson value $\mathcal{V}_{\Delta}=1$ over the entire range of matrix dimensions considered. 
Specifically, for $N=50$, we obtain (see also Table~\ref{tab:symmetrized})
\begin{equation}
    \mathcal{V}_{\Delta}
    =
    \begin{cases}
        0.2415
        & (\text{class A}),
        \\
        0.4048
        & (\text{class $\mathrm{AI}^{\dagger}$}).
    \end{cases}
    \label{eq:symmetrized_gap_variances}
\end{equation}
The distribution for class A is narrower than that for class AI$^{\dagger}$.  
Although a residual finite-size drift is visible, neither ensemble approaches the Poisson value within the accessible range.

Figure~\ref{fig:symmetrized}\,(c) presents the edge gap-ratio distributions. 
Both probability densities vanish near $r=0$, 
demonstrating that anomalously small values of either $\Delta$ or $\Delta'-\Delta$ are suppressed relative to the other interval.
The gap-ratio statistics hence provide evidence for correlations involving not only the zero eigenspace and the first negative multiplet, 
but also the first two negative multiplets.  
At the same time, the distributions differ substantially from the bulk spectral statistics for Hermitian random matrices.
For comparison, in Fig.~\ref{fig:symmetrized}\,(c), we also show the level-spacing-ratio distributions~\cite{Atas-13}
\begin{equation}
    P_r \left( r \right) \propto \frac{r^\beta \left( 1+r \right)^\beta}{\left( 1+r+r^2 \right)^{3\beta/2 + 1}}
\end{equation}
for the Gaussian unitary ($\beta = 2$) and orthogonal ($\beta = 1$) ensembles.
The deviations from these distributions demonstrate that self-adjointness of $\widetilde{\mathcal{L}}_{\mathrm{s}}$ does not make its constrained spectral edge equivalent to the generic spectral bulk of the Gaussian Hermitian ensembles.

The mean gap ratios shown in Fig.~\ref{fig:symmetrized}\,(d) decrease moderately with increasing $N$.  
For $N=50$, we obtain
\begin{equation}
    \langle r\rangle
    =
    \begin{cases}
        0.4864
        & (\text{class A}),
        \\
        0.4699
        & (\text{class $\mathrm{AI}^{\dagger}$}),
    \end{cases}
    \label{eq:symmetrized_mean_r}
\end{equation}
as summarized in Table~\ref{tab:symmetrized}.  
These values lie above the Poisson value
$2\log2-1\simeq0.3863$, 
but below the spectral-bulk values of Hermitian random matrices.

\subsection{Asymmetry of the steady-state spectral edge}
\label{app:symmetrized_oriented_ratio}

The folded ratio $r$ is insensitive to which of the two adjacent
intervals, $\Delta$ or $\Delta' - \Delta$,
is larger.  
To retain this directional information, we introduce an additional ratio
\begin{equation}
    r'
    \coloneqq
    \frac{\Delta}{\Delta'}
    \in[0,1].
    \label{eq:symmetrized_oriented_gap_ratio}
\end{equation}
If the joint distribution of the two neighboring spacings is invariant under their exchange, 
we have 
\begin{equation}
    P_{r'}(r') = P_{r'}(1-r'),\quad \braket{r'} = \frac{1}{2}.
\end{equation}
This symmetry holds for the Poisson statistics and the conventional bulk spectral statistics of Hermitian random matrices.
In particular, we have
\begin{equation}
    P_{r'} \left( r' \right) \propto \frac{{r'}^\beta \left( 1-{r'} \right)^\beta}{\left( 1-{r'}+{r'}^2 \right)^{3\beta/2 + 1}}
\end{equation}
for the Gaussian unitary ($\beta = 2$) and orthogonal ($\beta = 1$) ensembles.

The random symmetrized Lindbladians exhibit qualitatively distinct behavior.
As shown in Fig.~\ref{fig:symmetrized}\,(e), 
their distributions $P_{r'}(r')$ are asymmetric about $r'=1/2$ and skewed toward $r'>1/2$.  
For both symmetry classes, 
the maxima of the distributions lie on the $r'>1/2$ side.  
Correspondingly, Fig.~\ref{fig:symmetrized}\,(f) shows that
$\langle r'\rangle$ increases above $1/2$ with $N$.  
For $N=50$, we obtain (see also Table~\ref{tab:symmetrized})
\begin{equation}
    \langle r'\rangle
    =
    \begin{cases}
        0.6311
        & (\text{class A}),
        \\
        0.5896
        & (\text{class $\mathrm{AI}^{\dagger}$}).
    \end{cases}
    \label{eq:symmetrized_mean_rprime}
\end{equation}
Since $r'>1/2$ is equivalent to $\Delta>\Delta'-\Delta$, 
this asymmetry means that the spacing between the zero eigenspace and the first negative multiplet is typically larger than the spacing between the first and second negative multiplets.
This behavior provides further evidence for an enhanced exclusion of nonzero levels from the steady-state spectral edge.  
Such a directional asymmetry is absent in the translationally invariant spectral bulk and reflects the distinguished role of the zero eigenspace of the symmetrized Lindbladian.

In summary, Fig.~\ref{fig:symmetrized} and Table~\ref{tab:symmetrized} demonstrate that the level repulsion near the steady state is not confined to the complex eigenvalue spectrum studied in
Sec.~\ref{sec: random Lindbladians}.  
It also appears at the spectral edge of the symmetrized Lindbladian,
although the detailed distributions and their symmetry dependence differ from the statistics of the original Lindbladian.
Since $\widetilde{\mathcal{L}}_{\mathrm{s}}$ depends explicitly on $\rho_{\mathrm{ss}}$, 
these statistics can probe the dynamical structure beyond the complex eigenvalues alone. 

\section{Exact gap statistics for Hermitian random jump operators}
    \label{appendix: exact}

We derive the exact large-$N$ probability density functions of the gap and gap ratio for the random Hermitian-jump ensemble in Sec.~\ref{sec: random Lindbladians}.  
We set $H=0$ and take the single jump operator $L=L^{\dagger}$ from the Gaussian unitary ensemble (GUE).  
This ensemble is exceptional in that the Lindbladian possesses an $N$-dimensional zero eigenspace.  
As in the main text, we count only different decay rates, removing both this zero-mode degeneracy and the degeneracy between modes related by modular conjugation.

Let $\ell_1<\cdots<\ell_N$ be $N$ real eigenvalues of $L$ and $\ket{i}$'s be the corresponding eigenvectors (i.e., $L \ket{i} = \ell_i \ket{i}$).
Using $\mathcal{L}=-[L,[L,\,\cdot\,]]/2$, we have
\begin{equation}
    \mathcal{L}[|i\rangle\langle j|]
    =-\frac{1}{2}(\ell_i-\ell_j)^2|i\rangle\langle j|.
    \label{app:eq:hermitian-lindblad-spectrum}
\end{equation}
Let us define the adjacent GUE spacings by
\begin{equation}
s_i\coloneqq\ell_{i+1}-\ell_i>0
\end{equation}
and arrange them in increasing order, 
$s_{(1)}<s_{(2)}<\cdots$.  
A nonadjacent eigenvalue difference contains at least two distinct adjacent spacings and is larger than $s_{(2)}$ with probability one.  
Hence, already for finite $N$, we have
\begin{equation}
    \Delta=\frac{1}{2}s_{(1)}^2,
    \qquad
    \Delta'=\frac{1}{2}s_{(2)}^2.
    \label{app:eq:gaps-from-gue-spacings}
\end{equation}

The smallest GUE spacings lie in the spectral bulk asymptotically.  
The GUE extreme-spacing theorem states that, for an appropriate deterministic scale
$a_N > 0$, the rescaled smallest spacings converge jointly to an inhomogeneous Poisson point process~\cite{BenArous-13}:
\begin{equation}
    \left(
        a_Ns_{(1)},\ldots,a_Ns_{(m)}
    \right)
    \xrightarrow[N\to\infty]{\mathrm d}
    \left(
        u_1,\ldots,u_m
    \right)
    \label{app:eq:extreme-gap-order}
\end{equation}
with the intensity $\nu \left( u \right) du = 3u^2 du$.
Here, $\xrightarrow[N\to\infty]{\mathrm d}$ denotes convergence in distribution:
the joint probability density of the rescaled spacings on the left-hand side converges, for $N\to\infty$, to that of the limiting variables on the right-hand side.  

The transformed variables $t_k\coloneqq u_k^3$ form a homogeneous Poisson process of unit intensity. 
Equivalently,
we have $t_1=E_1$ and $t_2=E_1+E_2$, where $E_1$ and $E_2$ are independent
unit-mean exponential variables.
For the auxiliary random variable $d_1\coloneqq u_1^2$, we use $\Pr \left( d_1>d \right)$ to denote its survival probability, i.e., the
probability that $d_1$ exceeds $d$.  
We denote the corresponding probability density by $P_{d_1}(d)$, defined through
\begin{equation}
    \Pr \left( a<d_1\leq b \right)=\int_a^b P_{d_1}(z)\,dz \quad \left( 0\leq a<b\right).
\end{equation}
Here, $\Pr$ refers to
the probability with respect to the limiting Poisson point process.
Owing to $t_1=u_1^3=E_1$, we obtain, for $d\geq0$,
\begin{align}
    \Pr \left( d_1>d \right)
    &= 
    \Pr\,( t_1>d^{3/2} )
      =e^{-d^{3/2}}, \\
    P_{d_1}(d)
    &=-\partial_d\Pr(d_1>d)
      =\frac{3}{2}d^{1/2}e^{-d^{3/2}}. 
\end{align}
Since
\begin{equation}
    2a_N^2\Delta
    =
    \left(a_Ns_{(1)}\right)^2
    \xrightarrow[N\to\infty]{\mathrm d}
    d_1,
\end{equation}
and the corresponding first moments converge as
\begin{equation}
    2a_N^2\langle\Delta\rangle
    \longrightarrow
    \langle d_1\rangle
    =
    \Gamma\!\left(\frac{5}{3}\right),
\end{equation}
the normalized gap converges in distribution as
\begin{equation}
    \frac{\Delta}{\langle\Delta\rangle}
    \xrightarrow[N\to\infty]{\mathrm d}
    \frac{d_1}{\Gamma(5/3)}.
\end{equation}
Consequently, the probability density function is obtained as Eq.~\eqref{app:eq:hermitian-gap-pdf}.

To derive the gap-ratio probability density function, let us introduce
\begin{equation}
    y\coloneqq\frac{\Delta'-\Delta}{\Delta}
    \xrightarrow[N\to\infty]{\mathrm d}
    \frac{u_2^2-u_1^2}{u_1^2}.
    \label{app:eq:y-ratio}
\end{equation}
For $w\coloneqq t_2/t_1=1+E_2/E_1$ and $z \geq 1$, we have
\begin{align}
    \Pr \left(w>z \right)
    &=
    \Pr \left[E_2>(z-1)E_1\right]
    \notag\\
    &=
    \int_0^\infty
    e^{-e_1}e^{-(z-1)e_1}\,de_1
    =
    \frac{1}{z}.
\end{align}
Owing to $u_2^2/u_1^2=w^{2/3}$, this gives
\begin{equation}
    P_y(y)=\frac{3}{2}\left( 1+y \right)^{-5/2}
    \quad \left( y\geq0 \right).
    \label{app:eq:y-density}
\end{equation}
Folding the distribution according to $r=\min \left( y,y^{-1} \right)$ ($0\leq r\leq1$), we obtain
\begin{equation}
    P_r(r)
    =P_y(r)+\frac{1}{r^2}P_y\!\left(\frac{1}{r}\right)
    =\frac{3}{2}\frac{1+\sqrt{r}}{(1+r)^{5/2}},
    \label{app:eq:hermitian-ratio-pdf}
\end{equation}
leading to Eq.~\eqref{eq:hermitian-ratio-pdf}.
Because of $P_r(0)=3/2$, the Hermitian-jump ensemble has no power-law repulsion in the gap ratio, in agreement with Fig.~\ref{fig:random_Lindblad}.
Nevertheless, Eq.~\eqref{app:eq:hermitian-ratio-pdf} differs from the
Poisson statistics in Eq.~\eqref{eq:poisson_gap_ratio}.  
This difference arises because the homogeneous Poisson coordinate is $t=d^{3/2}$, 
whereas the Lindbladian ratio is formed from the nonuniform raw decay-rate coordinate $d=u^2$.

\let\oldaddcontentsline\addcontentsline
\renewcommand{\addcontentsline}[3]{}
\bibliography{ref.bib}

\begin{thebibliography}{113}%
\makeatletter
\providecommand \@ifxundefined [1]{%
 \@ifx{#1\undefined}
}%
\providecommand \@ifnum [1]{%
 \ifnum #1\expandafter \@firstoftwo
 \else \expandafter \@secondoftwo
 \fi
}%
\providecommand \@ifx [1]{%
 \ifx #1\expandafter \@firstoftwo
 \else \expandafter \@secondoftwo
 \fi
}%
\providecommand \natexlab [1]{#1}%
\providecommand \enquote  [1]{``#1''}%
\providecommand \bibnamefont  [1]{#1}%
\providecommand \bibfnamefont [1]{#1}%
\providecommand \citenamefont [1]{#1}%
\providecommand \href@noop [0]{\@secondoftwo}%
\providecommand \href [0]{\begingroup \@sanitize@url \@href}%
\providecommand \@href[1]{\@@startlink{#1}\@@href}%
\providecommand \@@href[1]{\endgroup#1\@@endlink}%
\providecommand \@sanitize@url [0]{\catcode `\\12\catcode `\$12\catcode `\&12\catcode `\#12\catcode `\^12\catcode `\_12\catcode `\%12\relax}%
\providecommand \@@startlink[1]{}%
\providecommand \@@endlink[0]{}%
\providecommand \url  [0]{\begingroup\@sanitize@url \@url }%
\providecommand \@url [1]{\endgroup\@href {#1}{\urlprefix }}%
\providecommand \urlprefix  [0]{URL }%
\providecommand \Eprint [0]{\href }%
\providecommand \doibase [0]{https://doi.org/}%
\providecommand \selectlanguage [0]{\@gobble}%
\providecommand \bibinfo  [0]{\@secondoftwo}%
\providecommand \bibfield  [0]{\@secondoftwo}%
\providecommand \translation [1]{[#1]}%
\providecommand \BibitemOpen [0]{}%
\providecommand \bibitemStop [0]{}%
\providecommand \bibitemNoStop [0]{.\EOS\space}%
\providecommand \EOS [0]{\spacefactor3000\relax}%
\providecommand \BibitemShut  [1]{\csname bibitem#1\endcsname}%
\let\auto@bib@innerbib\@empty
\bibitem [{\citenamefont {Strogatz}(2024)}]{Strogatz-textbook}%
  \BibitemOpen
  \bibfield  {author} {\bibinfo {author} {\bibfnamefont {S.~H.}\ \bibnamefont {Strogatz}},\ }\href {https://doi.org/10.1201/9780429398490} {\emph {\bibinfo {title} {{Nonlinear Dynamics and Chaos}}}}\ (\bibinfo  {publisher} {Chapman and Hall/CRC, New York},\ \bibinfo {year} {2024})\BibitemShut {NoStop}%
\bibitem [{\citenamefont {Haake}\ \emph {et~al.}(2018)\citenamefont {Haake}, \citenamefont {Gnutzmann},\ and\ \citenamefont {Ku\'{s}}}]{Haake-textbook}%
  \BibitemOpen
  \bibfield  {author} {\bibinfo {author} {\bibfnamefont {F.}~\bibnamefont {Haake}}, \bibinfo {author} {\bibfnamefont {S.}~\bibnamefont {Gnutzmann}},\ and\ \bibinfo {author} {\bibfnamefont {M.}~\bibnamefont {Ku\'{s}}},\ }\href {https://doi.org/10.1007/978-3-319-97580-1} {\emph {\bibinfo {title} {{Quantum Signatures of Chaos}}}}\ (\bibinfo  {publisher} {Springer},\ \bibinfo {address} {Cham, Switzerland},\ \bibinfo {year} {2018})\BibitemShut {NoStop}%
\bibitem [{\citenamefont {Bohigas}\ \emph {et~al.}(1984)\citenamefont {Bohigas}, \citenamefont {Giannoni},\ and\ \citenamefont {Schmit}}]{BGS-84}%
  \BibitemOpen
  \bibfield  {author} {\bibinfo {author} {\bibfnamefont {O.}~\bibnamefont {Bohigas}}, \bibinfo {author} {\bibfnamefont {M.~J.}\ \bibnamefont {Giannoni}},\ and\ \bibinfo {author} {\bibfnamefont {C.}~\bibnamefont {Schmit}},\ }\bibfield  {title} {\bibinfo {title} {{Characterization of Chaotic Quantum Spectra and Universality of Level Fluctuation Laws}},\ }\href {https://doi.org/10.1103/PhysRevLett.52.1} {\bibfield  {journal} {\bibinfo  {journal} {Phys. Rev. Lett.}\ }\textbf {\bibinfo {volume} {52}},\ \bibinfo {pages} {1} (\bibinfo {year} {1984})}\BibitemShut {NoStop}%
\bibitem [{\citenamefont {Berry}\ and\ \citenamefont {Tabor}(1977)}]{Berry-Tabor-77}%
  \BibitemOpen
  \bibfield  {author} {\bibinfo {author} {\bibfnamefont {M.~V.}\ \bibnamefont {Berry}}\ and\ \bibinfo {author} {\bibfnamefont {M.}~\bibnamefont {Tabor}},\ }\bibfield  {title} {\bibinfo {title} {{Level clustering in the regular spectrum}},\ }\href {https://doi.org/10.1098/rspa.1977.0140} {\bibfield  {journal} {\bibinfo  {journal} {Proc. R. Soc. A}\ }\textbf {\bibinfo {volume} {356}},\ \bibinfo {pages} {375} (\bibinfo {year} {1977})}\BibitemShut {NoStop}%
\bibitem [{\citenamefont {Gutzwiller}(1971)}]{Gutzwiller-71}%
  \BibitemOpen
  \bibfield  {author} {\bibinfo {author} {\bibfnamefont {M.~C.}\ \bibnamefont {Gutzwiller}},\ }\bibfield  {title} {\bibinfo {title} {{Periodic Orbits and Classical Quantization Conditions}},\ }\href {https://doi.org/10.1063/1.1665596} {\bibfield  {journal} {\bibinfo  {journal} {J. Math. Phys.}\ }\textbf {\bibinfo {volume} {12}},\ \bibinfo {pages} {343} (\bibinfo {year} {1971})}\BibitemShut {NoStop}%
\bibitem [{\citenamefont {Hannay}\ and\ \citenamefont {Ozorio De~Almeida}(1984)}]{Hannay-84}%
  \BibitemOpen
  \bibfield  {author} {\bibinfo {author} {\bibfnamefont {J.~H.}\ \bibnamefont {Hannay}}\ and\ \bibinfo {author} {\bibfnamefont {A.~M.}\ \bibnamefont {Ozorio De~Almeida}},\ }\bibfield  {title} {\bibinfo {title} {{Periodic orbits and a correlation function for the semiclassical density of states}},\ }\href {https://doi.org/10.1088/0305-4470/17/18/013} {\bibfield  {journal} {\bibinfo  {journal} {J. Phys. A}\ }\textbf {\bibinfo {volume} {17}},\ \bibinfo {pages} {3429} (\bibinfo {year} {1984})}\BibitemShut {NoStop}%
\bibitem [{\citenamefont {Berry}(1985)}]{Berry-85}%
  \BibitemOpen
  \bibfield  {author} {\bibinfo {author} {\bibfnamefont {M.~V.}\ \bibnamefont {Berry}},\ }\bibfield  {title} {\bibinfo {title} {{Semiclassical theory of spectral rigidity}},\ }\href {https://doi.org/10.1098/rspa.1985.0078} {\bibfield  {journal} {\bibinfo  {journal} {Proc. R. Soc. A}\ }\textbf {\bibinfo {volume} {400}},\ \bibinfo {pages} {229} (\bibinfo {year} {1985})}\BibitemShut {NoStop}%
\bibitem [{\citenamefont {Sieber}\ and\ \citenamefont {Richter}(2001)}]{Sieber-01}%
  \BibitemOpen
  \bibfield  {author} {\bibinfo {author} {\bibfnamefont {M.}~\bibnamefont {Sieber}}\ and\ \bibinfo {author} {\bibfnamefont {K.}~\bibnamefont {Richter}},\ }\bibfield  {title} {\bibinfo {title} {{Correlations between periodic orbits and their rôle in spectral statistics}},\ }\href {https://doi.org/10.1238/Physica.Topical.090a00128} {\bibfield  {journal} {\bibinfo  {journal} {Phys. Scr.}\ }\textbf {\bibinfo {volume} {2001}},\ \bibinfo {pages} {128} (\bibinfo {year} {2001})}\BibitemShut {NoStop}%
\bibitem [{\citenamefont {M{\"u}ller}\ \emph {et~al.}(2004)\citenamefont {M{\"u}ller}, \citenamefont {Heusler}, \citenamefont {Braun}, \citenamefont {Haake},\ and\ \citenamefont {Altland}}]{Muller-04}%
  \BibitemOpen
  \bibfield  {author} {\bibinfo {author} {\bibfnamefont {S.}~\bibnamefont {M{\"u}ller}}, \bibinfo {author} {\bibfnamefont {S.}~\bibnamefont {Heusler}}, \bibinfo {author} {\bibfnamefont {P.}~\bibnamefont {Braun}}, \bibinfo {author} {\bibfnamefont {F.}~\bibnamefont {Haake}},\ and\ \bibinfo {author} {\bibfnamefont {A.}~\bibnamefont {Altland}},\ }\bibfield  {title} {\bibinfo {title} {{Semiclassical Foundation of Universality in Quantum Chaos}},\ }\href {https://doi.org/10.1103/PhysRevLett.93.014103} {\bibfield  {journal} {\bibinfo  {journal} {Phys. Rev. Lett.}\ }\textbf {\bibinfo {volume} {93}},\ \bibinfo {pages} {014103} (\bibinfo {year} {2004})}\BibitemShut {NoStop}%
\bibitem [{\citenamefont {M{\"u}ller}\ \emph {et~al.}(2005)\citenamefont {M{\"u}ller}, \citenamefont {Heusler}, \citenamefont {Braun}, \citenamefont {Haake},\ and\ \citenamefont {Altland}}]{Muller-05}%
  \BibitemOpen
  \bibfield  {author} {\bibinfo {author} {\bibfnamefont {S.}~\bibnamefont {M{\"u}ller}}, \bibinfo {author} {\bibfnamefont {S.}~\bibnamefont {Heusler}}, \bibinfo {author} {\bibfnamefont {P.}~\bibnamefont {Braun}}, \bibinfo {author} {\bibfnamefont {F.}~\bibnamefont {Haake}},\ and\ \bibinfo {author} {\bibfnamefont {A.}~\bibnamefont {Altland}},\ }\bibfield  {title} {\bibinfo {title} {{Periodic-orbit theory of universality in quantum chaos}},\ }\href {https://doi.org/10.1103/PhysRevE.72.046207} {\bibfield  {journal} {\bibinfo  {journal} {Phys. Rev. E}\ }\textbf {\bibinfo {volume} {72}},\ \bibinfo {pages} {046207} (\bibinfo {year} {2005})}\BibitemShut {NoStop}%
\bibitem [{\citenamefont {Nandkishore}\ and\ \citenamefont {Huse}(2015)}]{Huse-review}%
  \BibitemOpen
  \bibfield  {author} {\bibinfo {author} {\bibfnamefont {R.}~\bibnamefont {Nandkishore}}\ and\ \bibinfo {author} {\bibfnamefont {D.~A.}\ \bibnamefont {Huse}},\ }\bibfield  {title} {\bibinfo {title} {{Many-Body Localization and Thermalization in Quantum Statistical Mechanics}},\ }\href {https://doi.org/10.1146/annurev-conmatphys-031214-014726} {\bibfield  {journal} {\bibinfo  {journal} {Annu. Rev. Condens. Matter Phys.}\ }\textbf {\bibinfo {volume} {6}},\ \bibinfo {pages} {15} (\bibinfo {year} {2015})}\BibitemShut {NoStop}%
\bibitem [{\citenamefont {D'Alessio}\ \emph {et~al.}(2016)\citenamefont {D'Alessio}, \citenamefont {Kafri}, \citenamefont {Polkovnikov},\ and\ \citenamefont {Rigol}}]{Rigol-review}%
  \BibitemOpen
  \bibfield  {author} {\bibinfo {author} {\bibfnamefont {L.}~\bibnamefont {D'Alessio}}, \bibinfo {author} {\bibfnamefont {Y.}~\bibnamefont {Kafri}}, \bibinfo {author} {\bibfnamefont {A.}~\bibnamefont {Polkovnikov}},\ and\ \bibinfo {author} {\bibfnamefont {M.}~\bibnamefont {Rigol}},\ }\bibfield  {title} {\bibinfo {title} {{From quantum chaos and eigenstate thermalization to statistical mechanics and thermodynamics}},\ }\href {https://doi.org/10.1080/00018732.2016.1198134} {\bibfield  {journal} {\bibinfo  {journal} {Adv. Phys.}\ }\textbf {\bibinfo {volume} {65}},\ \bibinfo {pages} {239} (\bibinfo {year} {2016})}\BibitemShut {NoStop}%
\bibitem [{\citenamefont {Beenakker}(1997)}]{Beenakker-review-97}%
  \BibitemOpen
  \bibfield  {author} {\bibinfo {author} {\bibfnamefont {C.~W.~J.}\ \bibnamefont {Beenakker}},\ }\bibfield  {title} {\bibinfo {title} {{Random-matrix theory of quantum transport}},\ }\href {https://doi.org/10.1103/RevModPhys.69.731} {\bibfield  {journal} {\bibinfo  {journal} {Rev. Mod. Phys.}\ }\textbf {\bibinfo {volume} {69}},\ \bibinfo {pages} {731} (\bibinfo {year} {1997})}\BibitemShut {NoStop}%
\bibitem [{\citenamefont {Evers}\ and\ \citenamefont {Mirlin}(2008)}]{Evers-review}%
  \BibitemOpen
  \bibfield  {author} {\bibinfo {author} {\bibfnamefont {F.}~\bibnamefont {Evers}}\ and\ \bibinfo {author} {\bibfnamefont {A.~D.}\ \bibnamefont {Mirlin}},\ }\bibfield  {title} {\bibinfo {title} {{Anderson transitions}},\ }\href {https://doi.org/10.1103/RevModPhys.80.1355} {\bibfield  {journal} {\bibinfo  {journal} {Rev. Mod. Phys.}\ }\textbf {\bibinfo {volume} {80}},\ \bibinfo {pages} {1355} (\bibinfo {year} {2008})}\BibitemShut {NoStop}%
\bibitem [{\citenamefont {Maldacena}\ \emph {et~al.}(2016)\citenamefont {Maldacena}, \citenamefont {Shenker},\ and\ \citenamefont {Stanford}}]{Maldacena-16}%
  \BibitemOpen
  \bibfield  {author} {\bibinfo {author} {\bibfnamefont {J.}~\bibnamefont {Maldacena}}, \bibinfo {author} {\bibfnamefont {S.~H.}\ \bibnamefont {Shenker}},\ and\ \bibinfo {author} {\bibfnamefont {D.}~\bibnamefont {Stanford}},\ }\bibfield  {title} {\bibinfo {title} {{A bound on chaos}},\ }\href {https://doi.org/10.1007/JHEP08(2016)106} {\bibfield  {journal} {\bibinfo  {journal} {J. High Energy Phys.}\ }\textbf {\bibinfo {volume} {2016}}\bibinfo  {number} { (08)},\ \bibinfo {pages} {106}}\BibitemShut {NoStop}%
\bibitem [{\citenamefont {Hosur}\ \emph {et~al.}(2016)\citenamefont {Hosur}, \citenamefont {Qi}, \citenamefont {Roberts},\ and\ \citenamefont {Yoshida}}]{Hosur-16}%
  \BibitemOpen
\bibfield  {number} {  }\bibfield  {author} {\bibinfo {author} {\bibfnamefont {P.}~\bibnamefont {Hosur}}, \bibinfo {author} {\bibfnamefont {X.-L.}\ \bibnamefont {Qi}}, \bibinfo {author} {\bibfnamefont {D.~A.}\ \bibnamefont {Roberts}},\ and\ \bibinfo {author} {\bibfnamefont {B.}~\bibnamefont {Yoshida}},\ }\bibfield  {title} {\bibinfo {title} {{Chaos in quantum channels}},\ }\href {https://doi.org/10.1007/JHEP02(2016)004} {\bibfield  {journal} {\bibinfo  {journal} {J. High Energy Phys.}\ }\textbf {\bibinfo {volume} {2016}}\bibinfo  {number} { (02)},\ \bibinfo {pages} {004}}\BibitemShut {NoStop}%
\bibitem [{\citenamefont {Cotler}\ \emph {et~al.}(2017)\citenamefont {Cotler}, \citenamefont {Gur-Ari}, \citenamefont {Hanada}, \citenamefont {Polchinski}, \citenamefont {Saad}, \citenamefont {Shenker}, \citenamefont {Stanford}, \citenamefont {Streicher},\ and\ \citenamefont {Tezuka}}]{Cotler-17}%
  \BibitemOpen
\bibfield  {number} {  }\bibfield  {author} {\bibinfo {author} {\bibfnamefont {J.~S.}\ \bibnamefont {Cotler}}, \bibinfo {author} {\bibfnamefont {G.}~\bibnamefont {Gur-Ari}}, \bibinfo {author} {\bibfnamefont {M.}~\bibnamefont {Hanada}}, \bibinfo {author} {\bibfnamefont {J.}~\bibnamefont {Polchinski}}, \bibinfo {author} {\bibfnamefont {P.}~\bibnamefont {Saad}}, \bibinfo {author} {\bibfnamefont {S.~H.}\ \bibnamefont {Shenker}}, \bibinfo {author} {\bibfnamefont {D.}~\bibnamefont {Stanford}}, \bibinfo {author} {\bibfnamefont {A.}~\bibnamefont {Streicher}},\ and\ \bibinfo {author} {\bibfnamefont {M.}~\bibnamefont {Tezuka}},\ }\bibfield  {title} {\bibinfo {title} {{Black holes and random matrices}},\ }\href {https://doi.org/10.1007/JHEP05(2017)118} {\bibfield  {journal} {\bibinfo  {journal} {J. High Energy Phys.}\ }\textbf {\bibinfo {volume} {2017}}\bibinfo  {number} { (05)},\ \bibinfo {pages} {118}}\BibitemShut {NoStop}%
\bibitem [{\citenamefont {Lorenz}(1963)}]{Lorenz-63}%
  \BibitemOpen
\bibfield  {number} {  }\bibfield  {author} {\bibinfo {author} {\bibfnamefont {E.~N.}\ \bibnamefont {Lorenz}},\ }\bibfield  {title} {\bibinfo {title} {{Deterministic Nonperiodic Flow}},\ }\href {https://doi.org/10.1175/1520-0469(1963)020<0130:DNF>2.0.CO;2} {\bibfield  {journal} {\bibinfo  {journal} {J. Atmos. Sci.}\ }\textbf {\bibinfo {volume} {20}},\ \bibinfo {pages} {130} (\bibinfo {year} {1963})}\BibitemShut {NoStop}%
\bibitem [{\citenamefont {Verstraete}\ \emph {et~al.}(2009)\citenamefont {Verstraete}, \citenamefont {Wolf},\ and\ \citenamefont {Cirac}}]{Verstraete-09}%
  \BibitemOpen
  \bibfield  {author} {\bibinfo {author} {\bibfnamefont {F.}~\bibnamefont {Verstraete}}, \bibinfo {author} {\bibfnamefont {M.~M.}\ \bibnamefont {Wolf}},\ and\ \bibinfo {author} {\bibfnamefont {J.~I.}\ \bibnamefont {Cirac}},\ }\bibfield  {title} {\bibinfo {title} {{Quantum computation and quantum-state engineering driven by dissipation}},\ }\href {https://doi.org/10.1038/nphys1342} {\bibfield  {journal} {\bibinfo  {journal} {Nat. Phys.}\ }\textbf {\bibinfo {volume} {5}},\ \bibinfo {pages} {633} (\bibinfo {year} {2009})}\BibitemShut {NoStop}%
\bibitem [{\citenamefont {Diehl}\ \emph {et~al.}(2008)\citenamefont {Diehl}, \citenamefont {Micheli}, \citenamefont {Kantian}, \citenamefont {Kraus}, \citenamefont {B\"uchler},\ and\ \citenamefont {Zoller}}]{Diehl-08}%
  \BibitemOpen
  \bibfield  {author} {\bibinfo {author} {\bibfnamefont {S.}~\bibnamefont {Diehl}}, \bibinfo {author} {\bibfnamefont {A.}~\bibnamefont {Micheli}}, \bibinfo {author} {\bibfnamefont {A.}~\bibnamefont {Kantian}}, \bibinfo {author} {\bibfnamefont {B.}~\bibnamefont {Kraus}}, \bibinfo {author} {\bibfnamefont {H.~P.}\ \bibnamefont {B\"uchler}},\ and\ \bibinfo {author} {\bibfnamefont {P.}~\bibnamefont {Zoller}},\ }\bibfield  {title} {\bibinfo {title} {{Quantum states and phases in driven open quantum systems with cold atoms}},\ }\href {https://doi.org/10.1038/nphys1073} {\bibfield  {journal} {\bibinfo  {journal} {Nat. Phys.}\ }\textbf {\bibinfo {volume} {4}},\ \bibinfo {pages} {878} (\bibinfo {year} {2008})}\BibitemShut {NoStop}%
\bibitem [{\citenamefont {Grobe}\ \emph {et~al.}(1988)\citenamefont {Grobe}, \citenamefont {Haake},\ and\ \citenamefont {Sommers}}]{Grobe-88}%
  \BibitemOpen
  \bibfield  {author} {\bibinfo {author} {\bibfnamefont {R.}~\bibnamefont {Grobe}}, \bibinfo {author} {\bibfnamefont {F.}~\bibnamefont {Haake}},\ and\ \bibinfo {author} {\bibfnamefont {H.-J.}\ \bibnamefont {Sommers}},\ }\bibfield  {title} {\bibinfo {title} {{Quantum Distinction of Regular and Chaotic Dissipative Motion}},\ }\href {https://doi.org/10.1103/PhysRevLett.61.1899} {\bibfield  {journal} {\bibinfo  {journal} {Phys. Rev. Lett.}\ }\textbf {\bibinfo {volume} {61}},\ \bibinfo {pages} {1899} (\bibinfo {year} {1988})}\BibitemShut {NoStop}%
\bibitem [{\citenamefont {Grobe}\ and\ \citenamefont {Haake}(1989)}]{Grobe-89}%
  \BibitemOpen
  \bibfield  {author} {\bibinfo {author} {\bibfnamefont {R.}~\bibnamefont {Grobe}}\ and\ \bibinfo {author} {\bibfnamefont {F.}~\bibnamefont {Haake}},\ }\bibfield  {title} {\bibinfo {title} {{Universality of cubic-level repulsion for dissipative quantum chaos}},\ }\href {https://doi.org/10.1103/PhysRevLett.62.2893} {\bibfield  {journal} {\bibinfo  {journal} {Phys. Rev. Lett.}\ }\textbf {\bibinfo {volume} {62}},\ \bibinfo {pages} {2893} (\bibinfo {year} {1989})}\BibitemShut {NoStop}%
\bibitem [{\citenamefont {Ginibre}(1965)}]{Ginibre-65}%
  \BibitemOpen
  \bibfield  {author} {\bibinfo {author} {\bibfnamefont {J.}~\bibnamefont {Ginibre}},\ }\bibfield  {title} {\bibinfo {title} {{Statistical Ensembles of Complex, Quaternion, and Real Matrices}},\ }\href {https://doi.org/10.1063/1.1704292} {\bibfield  {journal} {\bibinfo  {journal} {J. Math. Phys.}\ }\textbf {\bibinfo {volume} {6}},\ \bibinfo {pages} {440} (\bibinfo {year} {1965})}\BibitemShut {NoStop}%
\bibitem [{\citenamefont {Girko}(1985)}]{Girko-85}%
  \BibitemOpen
  \bibfield  {author} {\bibinfo {author} {\bibfnamefont {V.~L.}\ \bibnamefont {Girko}},\ }\bibfield  {title} {\bibinfo {title} {{Circular Law}},\ }\href {https://doi.org/10.1137/1129095} {\bibfield  {journal} {\bibinfo  {journal} {Theory Probab. Appl.}\ }\textbf {\bibinfo {volume} {29}},\ \bibinfo {pages} {694} (\bibinfo {year} {1985})}\BibitemShut {NoStop}%
\bibitem [{\citenamefont {Mehta}(2004)}]{Mehta-textbook}%
  \BibitemOpen
  \bibfield  {author} {\bibinfo {author} {\bibfnamefont {M.~L.}\ \bibnamefont {Mehta}},\ }\href@noop {} {\emph {\bibinfo {title} {{Random Matrices}}}}\ (\bibinfo  {publisher} {Elsevier},\ \bibinfo {address} {Amsterdam},\ \bibinfo {year} {2004})\BibitemShut {NoStop}%
\bibitem [{\citenamefont {Byun}\ and\ \citenamefont {Forrester}(2025)}]{Byun-Forrester-textbook}%
  \BibitemOpen
  \bibfield  {author} {\bibinfo {author} {\bibfnamefont {S.-S.}\ \bibnamefont {Byun}}\ and\ \bibinfo {author} {\bibfnamefont {P.~J.}\ \bibnamefont {Forrester}},\ }\href {https://doi.org/10.1007/978-981-97-5173-0} {\emph {\bibinfo {title} {{Progress on the Study of the Ginibre Ensembles}}}}\ (\bibinfo  {publisher} {Springer},\ \bibinfo {address} {Singapore},\ \bibinfo {year} {2025})\BibitemShut {NoStop}%
\bibitem [{\citenamefont {Haake}\ \emph {et~al.}(1992)\citenamefont {Haake}, \citenamefont {Izrailev}, \citenamefont {Lehmann}, \citenamefont {Saher},\ and\ \citenamefont {Sommers}}]{Haake-92}%
  \BibitemOpen
  \bibfield  {author} {\bibinfo {author} {\bibfnamefont {F.}~\bibnamefont {Haake}}, \bibinfo {author} {\bibfnamefont {F.}~\bibnamefont {Izrailev}}, \bibinfo {author} {\bibfnamefont {N.}~\bibnamefont {Lehmann}}, \bibinfo {author} {\bibfnamefont {D.}~\bibnamefont {Saher}},\ and\ \bibinfo {author} {\bibfnamefont {H.-J.}\ \bibnamefont {Sommers}},\ }\bibfield  {title} {\bibinfo {title} {{Statistics of complex levels of random matrices for decaying systems}},\ }\href {https://doi.org/10.1007/BF01470925} {\bibfield  {journal} {\bibinfo  {journal} {Z. Physik B}\ }\textbf {\bibinfo {volume} {88}},\ \bibinfo {pages} {359} (\bibinfo {year} {1992})}\BibitemShut {NoStop}%
\bibitem [{\citenamefont {Braun}\ \emph {et~al.}(1999)\citenamefont {Braun}, \citenamefont {Braun},\ and\ \citenamefont {Haake}}]{Braun-99}%
  \BibitemOpen
  \bibfield  {author} {\bibinfo {author} {\bibfnamefont {D.}~\bibnamefont {Braun}}, \bibinfo {author} {\bibfnamefont {P.~A.}\ \bibnamefont {Braun}},\ and\ \bibinfo {author} {\bibfnamefont {F.}~\bibnamefont {Haake}},\ }\bibfield  {title} {\bibinfo {title} {{Semiclassics for a dissipative quantum map}},\ }\href {https://doi.org/10.1016/S0167-2789(98)00232-2} {\bibfield  {journal} {\bibinfo  {journal} {Physica D}\ }\textbf {\bibinfo {volume} {131}},\ \bibinfo {pages} {265} (\bibinfo {year} {1999})}\BibitemShut {NoStop}%
\bibitem [{\citenamefont {Braun}(1999)}]{Braun-99Chaos}%
  \BibitemOpen
  \bibfield  {author} {\bibinfo {author} {\bibfnamefont {D.}~\bibnamefont {Braun}},\ }\bibfield  {title} {\bibinfo {title} {{Spectral properties of dissipative chaotic quantum maps}},\ }\href {https://doi.org/10.1063/1.166447} {\bibfield  {journal} {\bibinfo  {journal} {Chaos}\ }\textbf {\bibinfo {volume} {9}},\ \bibinfo {pages} {730} (\bibinfo {year} {1999})}\BibitemShut {NoStop}%
\bibitem [{\citenamefont {Xu}\ \emph {et~al.}(2019)\citenamefont {Xu}, \citenamefont {Garc\'{\i}a-Pintos}, \citenamefont {Chenu},\ and\ \citenamefont {del Campo}}]{Xu-19}%
  \BibitemOpen
  \bibfield  {author} {\bibinfo {author} {\bibfnamefont {Z.}~\bibnamefont {Xu}}, \bibinfo {author} {\bibfnamefont {L.~P.}\ \bibnamefont {Garc\'{\i}a-Pintos}}, \bibinfo {author} {\bibfnamefont {A.}~\bibnamefont {Chenu}},\ and\ \bibinfo {author} {\bibfnamefont {A.}~\bibnamefont {del Campo}},\ }\bibfield  {title} {\bibinfo {title} {{Extreme Decoherence and Quantum Chaos}},\ }\href {https://doi.org/10.1103/PhysRevLett.122.014103} {\bibfield  {journal} {\bibinfo  {journal} {Phys. Rev. Lett.}\ }\textbf {\bibinfo {volume} {122}},\ \bibinfo {pages} {014103} (\bibinfo {year} {2019})}\BibitemShut {NoStop}%
\bibitem [{\citenamefont {Hamazaki}\ \emph {et~al.}(2019)\citenamefont {Hamazaki}, \citenamefont {Kawabata},\ and\ \citenamefont {Ueda}}]{Hamazaki-19}%
  \BibitemOpen
  \bibfield  {author} {\bibinfo {author} {\bibfnamefont {R.}~\bibnamefont {Hamazaki}}, \bibinfo {author} {\bibfnamefont {K.}~\bibnamefont {Kawabata}},\ and\ \bibinfo {author} {\bibfnamefont {M.}~\bibnamefont {Ueda}},\ }\bibfield  {title} {\bibinfo {title} {{Non-Hermitian Many-Body Localization}},\ }\href {https://doi.org/10.1103/PhysRevLett.123.090603} {\bibfield  {journal} {\bibinfo  {journal} {Phys. Rev. Lett.}\ }\textbf {\bibinfo {volume} {123}},\ \bibinfo {pages} {090603} (\bibinfo {year} {2019})}\BibitemShut {NoStop}%
\bibitem [{\citenamefont {Denisov}\ \emph {et~al.}(2019)\citenamefont {Denisov}, \citenamefont {Laptyeva}, \citenamefont {Tarnowski}, \citenamefont {Chru\ifmmode \acute{s}\else \'{s}\fi{}ci\ifmmode~\acute{n}\else \'{n}\fi{}ski},\ and\ \citenamefont {\ifmmode~\dot{Z}\else \.{Z}\fi{}yczkowski}}]{Denisov-19}%
  \BibitemOpen
  \bibfield  {author} {\bibinfo {author} {\bibfnamefont {S.}~\bibnamefont {Denisov}}, \bibinfo {author} {\bibfnamefont {T.}~\bibnamefont {Laptyeva}}, \bibinfo {author} {\bibfnamefont {W.}~\bibnamefont {Tarnowski}}, \bibinfo {author} {\bibfnamefont {D.}~\bibnamefont {Chru\ifmmode \acute{s}\else \'{s}\fi{}ci\ifmmode~\acute{n}\else \'{n}\fi{}ski}},\ and\ \bibinfo {author} {\bibfnamefont {K.}~\bibnamefont {\ifmmode~\dot{Z}\else \.{Z}\fi{}yczkowski}},\ }\bibfield  {title} {\bibinfo {title} {{Universal Spectra of Random Lindblad Operators}},\ }\href {https://doi.org/10.1103/PhysRevLett.123.140403} {\bibfield  {journal} {\bibinfo  {journal} {Phys. Rev. Lett.}\ }\textbf {\bibinfo {volume} {123}},\ \bibinfo {pages} {140403} (\bibinfo {year} {2019})}\BibitemShut {NoStop}%
\bibitem [{\citenamefont {Can}\ \emph {et~al.}(2019)\citenamefont {Can}, \citenamefont {Oganesyan}, \citenamefont {Orgad},\ and\ \citenamefont {Gopalakrishnan}}]{Can-19PRL}%
  \BibitemOpen
  \bibfield  {author} {\bibinfo {author} {\bibfnamefont {T.}~\bibnamefont {Can}}, \bibinfo {author} {\bibfnamefont {V.}~\bibnamefont {Oganesyan}}, \bibinfo {author} {\bibfnamefont {D.}~\bibnamefont {Orgad}},\ and\ \bibinfo {author} {\bibfnamefont {S.}~\bibnamefont {Gopalakrishnan}},\ }\bibfield  {title} {\bibinfo {title} {{Spectral Gaps and Midgap States in Random Quantum Master Equations}},\ }\href {https://doi.org/10.1103/PhysRevLett.123.234103} {\bibfield  {journal} {\bibinfo  {journal} {Phys. Rev. Lett.}\ }\textbf {\bibinfo {volume} {123}},\ \bibinfo {pages} {234103} (\bibinfo {year} {2019})}\BibitemShut {NoStop}%
\bibitem [{\citenamefont {Can}(2019)}]{Can-19JPhysA}%
  \BibitemOpen
  \bibfield  {author} {\bibinfo {author} {\bibfnamefont {T.}~\bibnamefont {Can}},\ }\bibfield  {title} {\bibinfo {title} {{Random Lindblad dynamics}},\ }\href {https://doi.org/10.1088/1751-8121/ab4d26} {\bibfield  {journal} {\bibinfo  {journal} {J. Phys. A}\ }\textbf {\bibinfo {volume} {52}},\ \bibinfo {pages} {485302} (\bibinfo {year} {2019})}\BibitemShut {NoStop}%
\bibitem [{\citenamefont {Hamazaki}\ \emph {et~al.}(2020)\citenamefont {Hamazaki}, \citenamefont {Kawabata}, \citenamefont {Kura},\ and\ \citenamefont {Ueda}}]{Hamazaki-20}%
  \BibitemOpen
  \bibfield  {author} {\bibinfo {author} {\bibfnamefont {R.}~\bibnamefont {Hamazaki}}, \bibinfo {author} {\bibfnamefont {K.}~\bibnamefont {Kawabata}}, \bibinfo {author} {\bibfnamefont {N.}~\bibnamefont {Kura}},\ and\ \bibinfo {author} {\bibfnamefont {M.}~\bibnamefont {Ueda}},\ }\bibfield  {title} {\bibinfo {title} {{Universality classes of non-Hermitian random matrices}},\ }\href {https://doi.org/10.1103/PhysRevResearch.2.023286} {\bibfield  {journal} {\bibinfo  {journal} {Phys. Rev. Research}\ }\textbf {\bibinfo {volume} {2}},\ \bibinfo {pages} {023286} (\bibinfo {year} {2020})}\BibitemShut {NoStop}%
\bibitem [{\citenamefont {S\'a}\ \emph {et~al.}(2020{\natexlab{a}})\citenamefont {S\'a}, \citenamefont {Ribeiro},\ and\ \citenamefont {Prosen}}]{Sa-20JPhysA}%
  \BibitemOpen
  \bibfield  {author} {\bibinfo {author} {\bibfnamefont {L.}~\bibnamefont {S\'a}}, \bibinfo {author} {\bibfnamefont {P.}~\bibnamefont {Ribeiro}},\ and\ \bibinfo {author} {\bibfnamefont {T.}~\bibnamefont {Prosen}},\ }\bibfield  {title} {\bibinfo {title} {{Spectral and steady-state properties of random Liouvillians}},\ }\href {https://doi.org/10.1088/1751-8121/ab9337} {\bibfield  {journal} {\bibinfo  {journal} {J. Phys. A}\ }\textbf {\bibinfo {volume} {53}},\ \bibinfo {pages} {305303} (\bibinfo {year} {2020}{\natexlab{a}})}\BibitemShut {NoStop}%
\bibitem [{\citenamefont {Akemann}\ \emph {et~al.}(2019)\citenamefont {Akemann}, \citenamefont {Kieburg}, \citenamefont {Mielke},\ and\ \citenamefont {Prosen}}]{Akemann-19}%
  \BibitemOpen
  \bibfield  {author} {\bibinfo {author} {\bibfnamefont {G.}~\bibnamefont {Akemann}}, \bibinfo {author} {\bibfnamefont {M.}~\bibnamefont {Kieburg}}, \bibinfo {author} {\bibfnamefont {A.}~\bibnamefont {Mielke}},\ and\ \bibinfo {author} {\bibfnamefont {T.}~\bibnamefont {Prosen}},\ }\bibfield  {title} {\bibinfo {title} {{Universal Signature from Integrability to Chaos in Dissipative Open Quantum Systems}},\ }\href {https://doi.org/10.1103/PhysRevLett.123.254101} {\bibfield  {journal} {\bibinfo  {journal} {Phys. Rev. Lett.}\ }\textbf {\bibinfo {volume} {123}},\ \bibinfo {pages} {254101} (\bibinfo {year} {2019})}\BibitemShut {NoStop}%
\bibitem [{\citenamefont {S\'a}\ \emph {et~al.}(2020{\natexlab{b}})\citenamefont {S\'a}, \citenamefont {Ribeiro},\ and\ \citenamefont {Prosen}}]{Sa-20}%
  \BibitemOpen
  \bibfield  {author} {\bibinfo {author} {\bibfnamefont {L.}~\bibnamefont {S\'a}}, \bibinfo {author} {\bibfnamefont {P.}~\bibnamefont {Ribeiro}},\ and\ \bibinfo {author} {\bibfnamefont {T.}~\bibnamefont {Prosen}},\ }\bibfield  {title} {\bibinfo {title} {{Complex Spacing Ratios: A Signature of Dissipative Quantum Chaos}},\ }\href {https://doi.org/10.1103/PhysRevX.10.021019} {\bibfield  {journal} {\bibinfo  {journal} {Phys. Rev. X}\ }\textbf {\bibinfo {volume} {10}},\ \bibinfo {pages} {021019} (\bibinfo {year} {2020}{\natexlab{b}})}\BibitemShut {NoStop}%
\bibitem [{\citenamefont {Wang}\ \emph {et~al.}(2020)\citenamefont {Wang}, \citenamefont {Piazza},\ and\ \citenamefont {Luitz}}]{Wang-20}%
  \BibitemOpen
  \bibfield  {author} {\bibinfo {author} {\bibfnamefont {K.}~\bibnamefont {Wang}}, \bibinfo {author} {\bibfnamefont {F.}~\bibnamefont {Piazza}},\ and\ \bibinfo {author} {\bibfnamefont {D.~J.}\ \bibnamefont {Luitz}},\ }\bibfield  {title} {\bibinfo {title} {{Hierarchy of Relaxation Timescales in Local Random Liouvillians}},\ }\href {https://doi.org/10.1103/PhysRevLett.124.100604} {\bibfield  {journal} {\bibinfo  {journal} {Phys. Rev. Lett.}\ }\textbf {\bibinfo {volume} {124}},\ \bibinfo {pages} {100604} (\bibinfo {year} {2020})}\BibitemShut {NoStop}%
\bibitem [{\citenamefont {Xu}\ \emph {et~al.}(2021)\citenamefont {Xu}, \citenamefont {Chenu}, \citenamefont {Prosen},\ and\ \citenamefont {del Campo}}]{Xu-21}%
  \BibitemOpen
  \bibfield  {author} {\bibinfo {author} {\bibfnamefont {Z.}~\bibnamefont {Xu}}, \bibinfo {author} {\bibfnamefont {A.}~\bibnamefont {Chenu}}, \bibinfo {author} {\bibfnamefont {T.}~\bibnamefont {Prosen}},\ and\ \bibinfo {author} {\bibfnamefont {A.}~\bibnamefont {del Campo}},\ }\bibfield  {title} {\bibinfo {title} {{Thermofield dynamics: Quantum chaos versus decoherence}},\ }\href {https://doi.org/10.1103/PhysRevB.103.064309} {\bibfield  {journal} {\bibinfo  {journal} {Phys. Rev. B}\ }\textbf {\bibinfo {volume} {103}},\ \bibinfo {pages} {064309} (\bibinfo {year} {2021})}\BibitemShut {NoStop}%
\bibitem [{\citenamefont {Garc\'{\i}a-Garc\'{\i}a}\ \emph {et~al.}(2022{\natexlab{a}})\citenamefont {Garc\'{\i}a-Garc\'{\i}a}, \citenamefont {Jia}, \citenamefont {Rosa},\ and\ \citenamefont {Verbaarschot}}]{GarciaGarcia-22PRL}%
  \BibitemOpen
  \bibfield  {author} {\bibinfo {author} {\bibfnamefont {A.~M.}\ \bibnamefont {Garc\'{\i}a-Garc\'{\i}a}}, \bibinfo {author} {\bibfnamefont {Y.}~\bibnamefont {Jia}}, \bibinfo {author} {\bibfnamefont {D.}~\bibnamefont {Rosa}},\ and\ \bibinfo {author} {\bibfnamefont {J.~J.~M.}\ \bibnamefont {Verbaarschot}},\ }\bibfield  {title} {\bibinfo {title} {{Dominance of Replica Off-Diagonal Configurations and Phase Transitions in a $PT$ Symmetric Sachdev-Ye-Kitaev Model}},\ }\href {https://doi.org/10.1103/PhysRevLett.128.081601} {\bibfield  {journal} {\bibinfo  {journal} {Phys. Rev. Lett.}\ }\textbf {\bibinfo {volume} {128}},\ \bibinfo {pages} {081601} (\bibinfo {year} {2022}{\natexlab{a}})}\BibitemShut {NoStop}%
\bibitem [{\citenamefont {Li}\ \emph {et~al.}(2021)\citenamefont {Li}, \citenamefont {Prosen},\ and\ \citenamefont {Chan}}]{JiachenLi-21}%
  \BibitemOpen
  \bibfield  {author} {\bibinfo {author} {\bibfnamefont {J.}~\bibnamefont {Li}}, \bibinfo {author} {\bibfnamefont {T.}~\bibnamefont {Prosen}},\ and\ \bibinfo {author} {\bibfnamefont {A.}~\bibnamefont {Chan}},\ }\bibfield  {title} {\bibinfo {title} {{Spectral Statistics of Non-Hermitian Matrices and Dissipative Quantum Chaos}},\ }\href {https://doi.org/10.1103/PhysRevLett.127.170602} {\bibfield  {journal} {\bibinfo  {journal} {Phys. Rev. Lett.}\ }\textbf {\bibinfo {volume} {127}},\ \bibinfo {pages} {170602} (\bibinfo {year} {2021})}\BibitemShut {NoStop}%
\bibitem [{\citenamefont {Li}\ \emph {et~al.}(2024)\citenamefont {Li}, \citenamefont {Yan}, \citenamefont {Prosen},\ and\ \citenamefont {Chan}}]{JiachenLi-24}%
  \BibitemOpen
  \bibfield  {author} {\bibinfo {author} {\bibfnamefont {J.}~\bibnamefont {Li}}, \bibinfo {author} {\bibfnamefont {S.}~\bibnamefont {Yan}}, \bibinfo {author} {\bibfnamefont {T.}~\bibnamefont {Prosen}},\ and\ \bibinfo {author} {\bibfnamefont {A.}~\bibnamefont {Chan}},\ }\bibfield  {title} {\bibinfo {title} {{Spectral form factor in chaotic, localized, and integrable open quantum many-body systems}},\ }\Eprint {https://arxiv.org/abs/arXiv:2405.01641} {arXiv:2405.01641}  (\bibinfo {year} {2024})\BibitemShut {NoStop}%
\bibitem [{\citenamefont {Tarnowski}\ \emph {et~al.}(2021)\citenamefont {Tarnowski}, \citenamefont {Yusipov}, \citenamefont {Laptyeva}, \citenamefont {Denisov}, \citenamefont {Chru\ifmmode \acute{s}\else \'{s}\fi{}ci\ifmmode~\acute{n}\else \'{n}\fi{}ski},\ and\ \citenamefont {\ifmmode~\dot{Z}\else \.{Z}\fi{}yczkowski}}]{Tarnowski-21}%
  \BibitemOpen
  \bibfield  {author} {\bibinfo {author} {\bibfnamefont {W.}~\bibnamefont {Tarnowski}}, \bibinfo {author} {\bibfnamefont {I.}~\bibnamefont {Yusipov}}, \bibinfo {author} {\bibfnamefont {T.}~\bibnamefont {Laptyeva}}, \bibinfo {author} {\bibfnamefont {S.}~\bibnamefont {Denisov}}, \bibinfo {author} {\bibfnamefont {D.}~\bibnamefont {Chru\ifmmode \acute{s}\else \'{s}\fi{}ci\ifmmode~\acute{n}\else \'{n}\fi{}ski}},\ and\ \bibinfo {author} {\bibfnamefont {K.}~\bibnamefont {\ifmmode~\dot{Z}\else \.{Z}\fi{}yczkowski}},\ }\bibfield  {title} {\bibinfo {title} {{Random generators of Markovian evolution: A quantum-classical transition by superdecoherence}},\ }\href {https://doi.org/10.1103/PhysRevE.104.034118} {\bibfield  {journal} {\bibinfo  {journal} {Phys. Rev. E}\ }\textbf {\bibinfo {volume} {104}},\ \bibinfo {pages} {034118} (\bibinfo {year} {2021})}\BibitemShut {NoStop}%
\bibitem [{\citenamefont {Cornelius}\ \emph {et~al.}(2022)\citenamefont {Cornelius}, \citenamefont {Xu}, \citenamefont {Saxena}, \citenamefont {Chenu},\ and\ \citenamefont {del Campo}}]{Cornelius-22}%
  \BibitemOpen
  \bibfield  {author} {\bibinfo {author} {\bibfnamefont {J.}~\bibnamefont {Cornelius}}, \bibinfo {author} {\bibfnamefont {Z.}~\bibnamefont {Xu}}, \bibinfo {author} {\bibfnamefont {A.}~\bibnamefont {Saxena}}, \bibinfo {author} {\bibfnamefont {A.}~\bibnamefont {Chenu}},\ and\ \bibinfo {author} {\bibfnamefont {A.}~\bibnamefont {del Campo}},\ }\bibfield  {title} {\bibinfo {title} {{Spectral Filtering Induced by Non-Hermitian Evolution with Balanced Gain and Loss: Enhancing Quantum Chaos}},\ }\href {https://doi.org/10.1103/PhysRevLett.128.190402} {\bibfield  {journal} {\bibinfo  {journal} {Phys. Rev. Lett.}\ }\textbf {\bibinfo {volume} {128}},\ \bibinfo {pages} {190402} (\bibinfo {year} {2022})}\BibitemShut {NoStop}%
\bibitem [{\citenamefont {Garc\'{\i}a-Garc\'{\i}a}\ \emph {et~al.}(2022{\natexlab{b}})\citenamefont {Garc\'{\i}a-Garc\'{\i}a}, \citenamefont {S\'a},\ and\ \citenamefont {Verbaarschot}}]{GarciaGarcia-22PRX}%
  \BibitemOpen
  \bibfield  {author} {\bibinfo {author} {\bibfnamefont {A.~M.}\ \bibnamefont {Garc\'{\i}a-Garc\'{\i}a}}, \bibinfo {author} {\bibfnamefont {L.}~\bibnamefont {S\'a}},\ and\ \bibinfo {author} {\bibfnamefont {J.~J.~M.}\ \bibnamefont {Verbaarschot}},\ }\bibfield  {title} {\bibinfo {title} {{Symmetry Classification and Universality in Non-Hermitian Many-Body Quantum Chaos by the Sachdev-Ye-Kitaev Model}},\ }\href {https://doi.org/10.1103/PhysRevX.12.021040} {\bibfield  {journal} {\bibinfo  {journal} {Phys. Rev. X}\ }\textbf {\bibinfo {volume} {12}},\ \bibinfo {pages} {021040} (\bibinfo {year} {2022}{\natexlab{b}})}\BibitemShut {NoStop}%
\bibitem [{\citenamefont {Prasad}\ \emph {et~al.}(2022)\citenamefont {Prasad}, \citenamefont {Yadalam}, \citenamefont {Aron},\ and\ \citenamefont {Kulkarni}}]{Prasad-22}%
  \BibitemOpen
  \bibfield  {author} {\bibinfo {author} {\bibfnamefont {M.}~\bibnamefont {Prasad}}, \bibinfo {author} {\bibfnamefont {H.~K.}\ \bibnamefont {Yadalam}}, \bibinfo {author} {\bibfnamefont {C.}~\bibnamefont {Aron}},\ and\ \bibinfo {author} {\bibfnamefont {M.}~\bibnamefont {Kulkarni}},\ }\bibfield  {title} {\bibinfo {title} {{Dissipative quantum dynamics, phase transitions, and non-Hermitian random matrices}},\ }\href {https://doi.org/10.1103/PhysRevA.105.L050201} {\bibfield  {journal} {\bibinfo  {journal} {Phys. Rev. A}\ }\textbf {\bibinfo {volume} {105}},\ \bibinfo {pages} {L050201} (\bibinfo {year} {2022})}\BibitemShut {NoStop}%
\bibitem [{\citenamefont {S\'a}\ \emph {et~al.}(2022)\citenamefont {S\'a}, \citenamefont {Ribeiro},\ and\ \citenamefont {Prosen}}]{Sa-22SYK}%
  \BibitemOpen
  \bibfield  {author} {\bibinfo {author} {\bibfnamefont {L.}~\bibnamefont {S\'a}}, \bibinfo {author} {\bibfnamefont {P.}~\bibnamefont {Ribeiro}},\ and\ \bibinfo {author} {\bibfnamefont {T.}~\bibnamefont {Prosen}},\ }\bibfield  {title} {\bibinfo {title} {{Lindbladian dissipation of strongly-correlated quantum matter}},\ }\href {https://doi.org/10.1103/PhysRevResearch.4.L022068} {\bibfield  {journal} {\bibinfo  {journal} {Phys. Rev. Research}\ }\textbf {\bibinfo {volume} {4}},\ \bibinfo {pages} {L022068} (\bibinfo {year} {2022})}\BibitemShut {NoStop}%
\bibitem [{\citenamefont {Kulkarni}\ \emph {et~al.}(2022)\citenamefont {Kulkarni}, \citenamefont {Numasawa},\ and\ \citenamefont {Ryu}}]{Kulkarni-22SYK}%
  \BibitemOpen
  \bibfield  {author} {\bibinfo {author} {\bibfnamefont {A.}~\bibnamefont {Kulkarni}}, \bibinfo {author} {\bibfnamefont {T.}~\bibnamefont {Numasawa}},\ and\ \bibinfo {author} {\bibfnamefont {S.}~\bibnamefont {Ryu}},\ }\bibfield  {title} {\bibinfo {title} {{Lindbladian dynamics of the Sachdev-Ye-Kitaev model}},\ }\href {https://doi.org/10.1103/PhysRevB.106.075138} {\bibfield  {journal} {\bibinfo  {journal} {Phys. Rev. B}\ }\textbf {\bibinfo {volume} {106}},\ \bibinfo {pages} {075138} (\bibinfo {year} {2022})}\BibitemShut {NoStop}%
\bibitem [{\citenamefont {Cipolloni}\ and\ \citenamefont {Kudler-Flam}(2023)}]{GJ-23}%
  \BibitemOpen
  \bibfield  {author} {\bibinfo {author} {\bibfnamefont {G.}~\bibnamefont {Cipolloni}}\ and\ \bibinfo {author} {\bibfnamefont {J.}~\bibnamefont {Kudler-Flam}},\ }\bibfield  {title} {\bibinfo {title} {{Entanglement Entropy of Non-Hermitian Eigenstates and the Ginibre Ensemble}},\ }\href {https://doi.org/10.1103/PhysRevLett.130.010401} {\bibfield  {journal} {\bibinfo  {journal} {Phys. Rev. Lett.}\ }\textbf {\bibinfo {volume} {130}},\ \bibinfo {pages} {010401} (\bibinfo {year} {2023})}\BibitemShut {NoStop}%
\bibitem [{\citenamefont {Cipolloni}\ and\ \citenamefont {Kudler-Flam}(2024)}]{GJ-24ETH}%
  \BibitemOpen
  \bibfield  {author} {\bibinfo {author} {\bibfnamefont {G.}~\bibnamefont {Cipolloni}}\ and\ \bibinfo {author} {\bibfnamefont {J.}~\bibnamefont {Kudler-Flam}},\ }\bibfield  {title} {\bibinfo {title} {{Non-Hermitian Hamiltonians violate the eigenstate thermalization hypothesis}},\ }\href {https://doi.org/10.1103/PhysRevB.109.L020201} {\bibfield  {journal} {\bibinfo  {journal} {Phys. Rev. B}\ }\textbf {\bibinfo {volume} {109}},\ \bibinfo {pages} {L020201} (\bibinfo {year} {2024})}\BibitemShut {NoStop}%
\bibitem [{\citenamefont {Xiao}\ \emph {et~al.}(2022)\citenamefont {Xiao}, \citenamefont {Kawabata}, \citenamefont {Luo}, \citenamefont {Ohtsuki},\ and\ \citenamefont {Shindou}}]{Xiao-22}%
  \BibitemOpen
  \bibfield  {author} {\bibinfo {author} {\bibfnamefont {Z.}~\bibnamefont {Xiao}}, \bibinfo {author} {\bibfnamefont {K.}~\bibnamefont {Kawabata}}, \bibinfo {author} {\bibfnamefont {X.}~\bibnamefont {Luo}}, \bibinfo {author} {\bibfnamefont {T.}~\bibnamefont {Ohtsuki}},\ and\ \bibinfo {author} {\bibfnamefont {R.}~\bibnamefont {Shindou}},\ }\bibfield  {title} {\bibinfo {title} {{Level statistics of real eigenvalues in non-Hermitian systems}},\ }\href {https://doi.org/10.1103/PhysRevResearch.4.043196} {\bibfield  {journal} {\bibinfo  {journal} {Phys. Rev. Research}\ }\textbf {\bibinfo {volume} {4}},\ \bibinfo {pages} {043196} (\bibinfo {year} {2022})}\BibitemShut {NoStop}%
\bibitem [{\citenamefont {Xiao}\ \emph {et~al.}(2024)\citenamefont {Xiao}, \citenamefont {Shindou},\ and\ \citenamefont {Kawabata}}]{Xiao-24HE}%
  \BibitemOpen
  \bibfield  {author} {\bibinfo {author} {\bibfnamefont {Z.}~\bibnamefont {Xiao}}, \bibinfo {author} {\bibfnamefont {R.}~\bibnamefont {Shindou}},\ and\ \bibinfo {author} {\bibfnamefont {K.}~\bibnamefont {Kawabata}},\ }\bibfield  {title} {\bibinfo {title} {{Universal hard-edge statistics of non-Hermitian random matrices}},\ }\href {https://doi.org/10.1103/PhysRevResearch.6.023303} {\bibfield  {journal} {\bibinfo  {journal} {Phys. Rev. Research}\ }\textbf {\bibinfo {volume} {6}},\ \bibinfo {pages} {023303} (\bibinfo {year} {2024})}\BibitemShut {NoStop}%
\bibitem [{\citenamefont {Shivam}\ \emph {et~al.}(2023)\citenamefont {Shivam}, \citenamefont {De~Luca}, \citenamefont {Huse},\ and\ \citenamefont {Chan}}]{Shivam-22}%
  \BibitemOpen
  \bibfield  {author} {\bibinfo {author} {\bibfnamefont {S.}~\bibnamefont {Shivam}}, \bibinfo {author} {\bibfnamefont {A.}~\bibnamefont {De~Luca}}, \bibinfo {author} {\bibfnamefont {D.~A.}\ \bibnamefont {Huse}},\ and\ \bibinfo {author} {\bibfnamefont {A.}~\bibnamefont {Chan}},\ }\bibfield  {title} {\bibinfo {title} {{Many-Body Quantum Chaos and Emergence of Ginibre Ensemble}},\ }\href {https://doi.org/10.1103/PhysRevLett.130.140403} {\bibfield  {journal} {\bibinfo  {journal} {Phys. Rev. Lett.}\ }\textbf {\bibinfo {volume} {130}},\ \bibinfo {pages} {140403} (\bibinfo {year} {2023})}\BibitemShut {NoStop}%
\bibitem [{\citenamefont {Ghosh}\ \emph {et~al.}(2022)\citenamefont {Ghosh}, \citenamefont {Gupta},\ and\ \citenamefont {Kulkarni}}]{Ghosh-22}%
  \BibitemOpen
  \bibfield  {author} {\bibinfo {author} {\bibfnamefont {S.}~\bibnamefont {Ghosh}}, \bibinfo {author} {\bibfnamefont {S.}~\bibnamefont {Gupta}},\ and\ \bibinfo {author} {\bibfnamefont {M.}~\bibnamefont {Kulkarni}},\ }\bibfield  {title} {\bibinfo {title} {{Spectral properties of disordered interacting non-Hermitian systems}},\ }\href {https://doi.org/10.1103/PhysRevB.106.134202} {\bibfield  {journal} {\bibinfo  {journal} {Phys. Rev. B}\ }\textbf {\bibinfo {volume} {106}},\ \bibinfo {pages} {134202} (\bibinfo {year} {2022})}\BibitemShut {NoStop}%
\bibitem [{\citenamefont {Costa}\ \emph {et~al.}(2023)\citenamefont {Costa}, \citenamefont {Ribeiro}, \citenamefont {De~Luca}, \citenamefont {Prosen},\ and\ \citenamefont {Sá}}]{Costa-23}%
  \BibitemOpen
  \bibfield  {author} {\bibinfo {author} {\bibfnamefont {J.}~\bibnamefont {Costa}}, \bibinfo {author} {\bibfnamefont {P.}~\bibnamefont {Ribeiro}}, \bibinfo {author} {\bibfnamefont {A.}~\bibnamefont {De~Luca}}, \bibinfo {author} {\bibfnamefont {T.}~\bibnamefont {Prosen}},\ and\ \bibinfo {author} {\bibfnamefont {L.}~\bibnamefont {Sá}},\ }\bibfield  {title} {\bibinfo {title} {{Spectral and steady-state properties of fermionic random quadratic Liouvillians}},\ }\href {https://doi.org/10.21468/SciPostPhys.15.4.145} {\bibfield  {journal} {\bibinfo  {journal} {SciPost Phys.}\ }\textbf {\bibinfo {volume} {15}},\ \bibinfo {pages} {145} (\bibinfo {year} {2023})}\BibitemShut {NoStop}%
\bibitem [{\citenamefont {S\'a}\ \emph {et~al.}(2023)\citenamefont {S\'a}, \citenamefont {Ribeiro},\ and\ \citenamefont {Prosen}}]{Sa-23}%
  \BibitemOpen
  \bibfield  {author} {\bibinfo {author} {\bibfnamefont {L.}~\bibnamefont {S\'a}}, \bibinfo {author} {\bibfnamefont {P.}~\bibnamefont {Ribeiro}},\ and\ \bibinfo {author} {\bibfnamefont {T.}~\bibnamefont {Prosen}},\ }\bibfield  {title} {\bibinfo {title} {{Symmetry Classification of Many-Body Lindbladians: Tenfold Way and Beyond}},\ }\href {https://doi.org/10.1103/PhysRevX.13.031019} {\bibfield  {journal} {\bibinfo  {journal} {Phys. Rev. X}\ }\textbf {\bibinfo {volume} {13}},\ \bibinfo {pages} {031019} (\bibinfo {year} {2023})}\BibitemShut {NoStop}%
\bibitem [{\citenamefont {Kawabata}\ \emph {et~al.}(2023{\natexlab{a}})\citenamefont {Kawabata}, \citenamefont {Kulkarni}, \citenamefont {Li}, \citenamefont {Numasawa},\ and\ \citenamefont {Ryu}}]{Kawabata-23}%
  \BibitemOpen
  \bibfield  {author} {\bibinfo {author} {\bibfnamefont {K.}~\bibnamefont {Kawabata}}, \bibinfo {author} {\bibfnamefont {A.}~\bibnamefont {Kulkarni}}, \bibinfo {author} {\bibfnamefont {J.}~\bibnamefont {Li}}, \bibinfo {author} {\bibfnamefont {T.}~\bibnamefont {Numasawa}},\ and\ \bibinfo {author} {\bibfnamefont {S.}~\bibnamefont {Ryu}},\ }\bibfield  {title} {\bibinfo {title} {{Symmetry of Open Quantum Systems: Classification of Dissipative Quantum Chaos}},\ }\href {https://doi.org/10.1103/PRXQuantum.4.030328} {\bibfield  {journal} {\bibinfo  {journal} {PRX Quantum}\ }\textbf {\bibinfo {volume} {4}},\ \bibinfo {pages} {030328} (\bibinfo {year} {2023}{\natexlab{a}})}\BibitemShut {NoStop}%
\bibitem [{\citenamefont {Zhou}\ \emph {et~al.}(2024)\citenamefont {Zhou}, \citenamefont {Zhou},\ and\ \citenamefont {Zhang}}]{Zhou-24}%
  \BibitemOpen
  \bibfield  {author} {\bibinfo {author} {\bibfnamefont {Y.-N.}\ \bibnamefont {Zhou}}, \bibinfo {author} {\bibfnamefont {T.-G.}\ \bibnamefont {Zhou}},\ and\ \bibinfo {author} {\bibfnamefont {P.}~\bibnamefont {Zhang}},\ }\bibfield  {title} {\bibinfo {title} {{General properties of the spectral form factor in open quantum systems}},\ }\href {https://doi.org/10.1007/s11467-024-1406-7} {\bibfield  {journal} {\bibinfo  {journal} {Front. Phys.}\ }\textbf {\bibinfo {volume} {19}},\ \bibinfo {pages} {31202} (\bibinfo {year} {2024})}\BibitemShut {NoStop}%
\bibitem [{\citenamefont {Ferrari}\ \emph {et~al.}(2025)\citenamefont {Ferrari}, \citenamefont {Gravina}, \citenamefont {Eeltink}, \citenamefont {Scarlino}, \citenamefont {Savona},\ and\ \citenamefont {Minganti}}]{Ferrari-25}%
  \BibitemOpen
  \bibfield  {author} {\bibinfo {author} {\bibfnamefont {F.}~\bibnamefont {Ferrari}}, \bibinfo {author} {\bibfnamefont {L.}~\bibnamefont {Gravina}}, \bibinfo {author} {\bibfnamefont {D.}~\bibnamefont {Eeltink}}, \bibinfo {author} {\bibfnamefont {P.}~\bibnamefont {Scarlino}}, \bibinfo {author} {\bibfnamefont {V.}~\bibnamefont {Savona}},\ and\ \bibinfo {author} {\bibfnamefont {F.}~\bibnamefont {Minganti}},\ }\bibfield  {title} {\bibinfo {title} {{Dissipative quantum chaos unveiled by stochastic quantum trajectories}},\ }\href {https://doi.org/10.1103/PhysRevResearch.7.013276} {\bibfield  {journal} {\bibinfo  {journal} {Phys. Rev. Research}\ }\textbf {\bibinfo {volume} {7}},\ \bibinfo {pages} {013276} (\bibinfo {year} {2025})}\BibitemShut {NoStop}%
\bibitem [{\citenamefont {Kawabata}\ \emph {et~al.}(2023{\natexlab{b}})\citenamefont {Kawabata}, \citenamefont {Xiao}, \citenamefont {Ohtsuki},\ and\ \citenamefont {Shindou}}]{Kawabata-23SVD}%
  \BibitemOpen
  \bibfield  {author} {\bibinfo {author} {\bibfnamefont {K.}~\bibnamefont {Kawabata}}, \bibinfo {author} {\bibfnamefont {Z.}~\bibnamefont {Xiao}}, \bibinfo {author} {\bibfnamefont {T.}~\bibnamefont {Ohtsuki}},\ and\ \bibinfo {author} {\bibfnamefont {R.}~\bibnamefont {Shindou}},\ }\bibfield  {title} {\bibinfo {title} {{Singular-Value Statistics of Non-Hermitian Random Matrices and Open Quantum Systems}},\ }\href {https://doi.org/10.1103/PRXQuantum.4.040312} {\bibfield  {journal} {\bibinfo  {journal} {PRX Quantum}\ }\textbf {\bibinfo {volume} {4}},\ \bibinfo {pages} {040312} (\bibinfo {year} {2023}{\natexlab{b}})}\BibitemShut {NoStop}%
\bibitem [{\citenamefont {Richter}\ \emph {et~al.}(2025)\citenamefont {Richter}, \citenamefont {S\'a},\ and\ \citenamefont {Haque}}]{Richter-25}%
  \BibitemOpen
  \bibfield  {author} {\bibinfo {author} {\bibfnamefont {J.}~\bibnamefont {Richter}}, \bibinfo {author} {\bibfnamefont {L.}~\bibnamefont {S\'a}},\ and\ \bibinfo {author} {\bibfnamefont {M.}~\bibnamefont {Haque}},\ }\bibfield  {title} {\bibinfo {title} {{Integrability versus chaos in the steady state of many-body open quantum systems}},\ }\href {https://doi.org/10.1103/PhysRevE.111.064103} {\bibfield  {journal} {\bibinfo  {journal} {Phys. Rev. E}\ }\textbf {\bibinfo {volume} {111}},\ \bibinfo {pages} {064103} (\bibinfo {year} {2025})}\BibitemShut {NoStop}%
\bibitem [{\citenamefont {Wold}\ \emph {et~al.}(2025)\citenamefont {Wold}, \citenamefont {Zhu}, \citenamefont {Jin}, \citenamefont {Zhu}, \citenamefont {Bao}, \citenamefont {Zhong}, \citenamefont {Shen}, \citenamefont {Zhang}, \citenamefont {Li}, \citenamefont {Wang}, \citenamefont {Song}, \citenamefont {Guo}, \citenamefont {Denisov}, \citenamefont {Sá}, \citenamefont {Wang},\ and\ \citenamefont {Ribeiro}}]{Wold-25}%
  \BibitemOpen
  \bibfield  {author} {\bibinfo {author} {\bibfnamefont {K.}~\bibnamefont {Wold}}, \bibinfo {author} {\bibfnamefont {Z.}~\bibnamefont {Zhu}}, \bibinfo {author} {\bibfnamefont {F.}~\bibnamefont {Jin}}, \bibinfo {author} {\bibfnamefont {X.}~\bibnamefont {Zhu}}, \bibinfo {author} {\bibfnamefont {Z.}~\bibnamefont {Bao}}, \bibinfo {author} {\bibfnamefont {J.}~\bibnamefont {Zhong}}, \bibinfo {author} {\bibfnamefont {F.}~\bibnamefont {Shen}}, \bibinfo {author} {\bibfnamefont {P.}~\bibnamefont {Zhang}}, \bibinfo {author} {\bibfnamefont {H.}~\bibnamefont {Li}}, \bibinfo {author} {\bibfnamefont {Z.}~\bibnamefont {Wang}}, \bibinfo {author} {\bibfnamefont {C.}~\bibnamefont {Song}}, \bibinfo {author} {\bibfnamefont {Q.}~\bibnamefont {Guo}}, \bibinfo {author} {\bibfnamefont {S.}~\bibnamefont {Denisov}}, \bibinfo {author} {\bibfnamefont {L.}~\bibnamefont {Sá}}, \bibinfo {author} {\bibfnamefont {H.}~\bibnamefont {Wang}},\ and\ \bibinfo {author} {\bibfnamefont {P.}~\bibnamefont {Ribeiro}},\ }\bibfield  {title} {\bibinfo
  {title} {{Experimental Detection of Dissipative Quantum Chaos}},\ }\Eprint {https://arxiv.org/abs/arXiv:2506.04325} {arXiv:2506.04325}  (\bibinfo {year} {2025})\BibitemShut {NoStop}%
\bibitem [{\citenamefont {Li}\ \emph {et~al.}(2025)\citenamefont {Li}, \citenamefont {Wang},\ and\ \citenamefont {Liu}}]{Li-Wang-Liu-25}%
  \BibitemOpen
  \bibfield  {author} {\bibinfo {author} {\bibfnamefont {Y.}~\bibnamefont {Li}}, \bibinfo {author} {\bibfnamefont {Y.}~\bibnamefont {Wang}},\ and\ \bibinfo {author} {\bibfnamefont {Y.-C.}\ \bibnamefont {Liu}},\ }\bibfield  {title} {\bibinfo {title} {{Open-system analogy of Berry conjecture}},\ }\Eprint {https://arxiv.org/abs/arXiv:2509.14644} {arXiv:2509.14644}  (\bibinfo {year} {2025})\BibitemShut {NoStop}%
\bibitem [{\citenamefont {Kawabata}\ and\ \citenamefont {Ryu}(2026)}]{Kawabata-Ryu-26review}%
  \BibitemOpen
  \bibfield  {author} {\bibinfo {author} {\bibfnamefont {K.}~\bibnamefont {Kawabata}}\ and\ \bibinfo {author} {\bibfnamefont {S.}~\bibnamefont {Ryu}},\ }\bibfield  {title} {\bibinfo {title} {{Non-Hermitian Disordered Systems}},\ }\Eprint {https://arxiv.org/abs/arXiv:2603.20393} {arXiv:2603.20393}  (\bibinfo {year} {2026})\BibitemShut {NoStop}%
\bibitem [{\citenamefont {Sá}\ \emph {et~al.}(2026)\citenamefont {Sá}, \citenamefont {Ribeiro},\ and\ \citenamefont {Denisov}}]{Sa-Ribeiro-Denisov-26review}%
  \BibitemOpen
  \bibfield  {author} {\bibinfo {author} {\bibfnamefont {L.}~\bibnamefont {Sá}}, \bibinfo {author} {\bibfnamefont {P.}~\bibnamefont {Ribeiro}},\ and\ \bibinfo {author} {\bibfnamefont {S.}~\bibnamefont {Denisov}},\ }\bibfield  {title} {\bibinfo {title} {{What We Talk About When We Talk About Dissipative Quantum Chaos}},\ }\Eprint {https://arxiv.org/abs/arXiv:2605.21628} {arXiv:2605.21628}  (\bibinfo {year} {2026})\BibitemShut {NoStop}%
\bibitem [{\citenamefont {Wigner}(1951)}]{Wigner-51}%
  \BibitemOpen
  \bibfield  {author} {\bibinfo {author} {\bibfnamefont {E.~P.}\ \bibnamefont {Wigner}},\ }\bibfield  {title} {\bibinfo {title} {{On the statistical distribution of the widths and spacings of nuclear resonance levels}},\ }\href {https://doi.org/10.1017/S0305004100027237} {\bibfield  {journal} {\bibinfo  {journal} {Math. Proc. Cambridge Philos. Soc.}\ }\textbf {\bibinfo {volume} {47}},\ \bibinfo {pages} {790} (\bibinfo {year} {1951})}\BibitemShut {NoStop}%
\bibitem [{\citenamefont {Wigner}(1958)}]{Wigner-58}%
  \BibitemOpen
  \bibfield  {author} {\bibinfo {author} {\bibfnamefont {E.~P.}\ \bibnamefont {Wigner}},\ }\bibfield  {title} {\bibinfo {title} {{On the Distribution of the Roots of Certain Symmetric Matrices}},\ }\href {https://doi.org/10.2307/1970008} {\bibfield  {journal} {\bibinfo  {journal} {Ann. Math.}\ }\textbf {\bibinfo {volume} {67}},\ \bibinfo {pages} {325} (\bibinfo {year} {1958})}\BibitemShut {NoStop}%
\bibitem [{\citenamefont {Dyson}(1962)}]{Dyson-62}%
  \BibitemOpen
  \bibfield  {author} {\bibinfo {author} {\bibfnamefont {F.~J.}\ \bibnamefont {Dyson}},\ }\bibfield  {title} {\bibinfo {title} {{The Threefold Way. Algebraic Structure of Symmetry Groups and Ensembles in Quantum Mechanics}},\ }\href {https://doi.org/10.1063/1.1703863} {\bibfield  {journal} {\bibinfo  {journal} {J. Math. Phys.}\ }\textbf {\bibinfo {volume} {3}},\ \bibinfo {pages} {1199} (\bibinfo {year} {1962})}\BibitemShut {NoStop}%
\bibitem [{\citenamefont {Altland}\ and\ \citenamefont {Zirnbauer}(1997)}]{AZ-97}%
  \BibitemOpen
  \bibfield  {author} {\bibinfo {author} {\bibfnamefont {A.}~\bibnamefont {Altland}}\ and\ \bibinfo {author} {\bibfnamefont {M.~R.}\ \bibnamefont {Zirnbauer}},\ }\bibfield  {title} {\bibinfo {title} {{Nonstandard symmetry classes in mesoscopic normal-superconducting hybrid structures}},\ }\href {https://doi.org/10.1103/PhysRevB.55.1142} {\bibfield  {journal} {\bibinfo  {journal} {Phys. Rev. B}\ }\textbf {\bibinfo {volume} {55}},\ \bibinfo {pages} {1142} (\bibinfo {year} {1997})}\BibitemShut {NoStop}%
\bibitem [{\citenamefont {Bernard}\ and\ \citenamefont {LeClair}(2002)}]{Bernard-LeClair-02}%
  \BibitemOpen
  \bibfield  {author} {\bibinfo {author} {\bibfnamefont {D.}~\bibnamefont {Bernard}}\ and\ \bibinfo {author} {\bibfnamefont {A.}~\bibnamefont {LeClair}},\ }\bibfield  {title} {\bibinfo {title} {{A Classification of Non-Hermitian Random Matrices}},\ }in\ \href {https://doi.org/10.1007/978-94-010-0514-2_19} {\emph {\bibinfo {booktitle} {Statistical Field Theories}}},\ \bibinfo {series} {NATO Science Series}, Vol.~\bibinfo {volume} {73},\ \bibinfo {editor} {edited by\ \bibinfo {editor} {\bibfnamefont {A.}~\bibnamefont {Cappelli}}\ and\ \bibinfo {editor} {\bibfnamefont {G.}~\bibnamefont {Mussardo}}}\ (\bibinfo {year} {2002})\ p.\ \bibinfo {pages} {207}\BibitemShut {NoStop}%
\bibitem [{\citenamefont {Kawabata}\ \emph {et~al.}(2019)\citenamefont {Kawabata}, \citenamefont {Shiozaki}, \citenamefont {Ueda},\ and\ \citenamefont {Sato}}]{KSUS-19}%
  \BibitemOpen
  \bibfield  {author} {\bibinfo {author} {\bibfnamefont {K.}~\bibnamefont {Kawabata}}, \bibinfo {author} {\bibfnamefont {K.}~\bibnamefont {Shiozaki}}, \bibinfo {author} {\bibfnamefont {M.}~\bibnamefont {Ueda}},\ and\ \bibinfo {author} {\bibfnamefont {M.}~\bibnamefont {Sato}},\ }\bibfield  {title} {\bibinfo {title} {{Symmetry and Topology in Non-Hermitian Physics}},\ }\href {https://doi.org/10.1103/PhysRevX.9.041015} {\bibfield  {journal} {\bibinfo  {journal} {Phys. Rev. X}\ }\textbf {\bibinfo {volume} {9}},\ \bibinfo {pages} {041015} (\bibinfo {year} {2019})}\BibitemShut {NoStop}%
\bibitem [{\citenamefont {Villase\~nor}\ \emph {et~al.}(2024)\citenamefont {Villase\~nor}, \citenamefont {Santos},\ and\ \citenamefont {Barberis-Blostein}}]{Villasenor-24}%
  \BibitemOpen
  \bibfield  {author} {\bibinfo {author} {\bibfnamefont {D.}~\bibnamefont {Villase\~nor}}, \bibinfo {author} {\bibfnamefont {L.~F.}\ \bibnamefont {Santos}},\ and\ \bibinfo {author} {\bibfnamefont {P.}~\bibnamefont {Barberis-Blostein}},\ }\bibfield  {title} {\bibinfo {title} {{Breakdown of the Quantum Distinction of Regular and Chaotic Classical Dynamics in Dissipative Systems}},\ }\href {https://doi.org/10.1103/PhysRevLett.133.240404} {\bibfield  {journal} {\bibinfo  {journal} {Phys. Rev. Lett.}\ }\textbf {\bibinfo {volume} {133}},\ \bibinfo {pages} {240404} (\bibinfo {year} {2024})}\BibitemShut {NoStop}%
\bibitem [{\citenamefont {Mondal}\ \emph {et~al.}(2026)\citenamefont {Mondal}, \citenamefont {Santos},\ and\ \citenamefont {Sinha}}]{Mondal-25}%
  \BibitemOpen
  \bibfield  {author} {\bibinfo {author} {\bibfnamefont {D.}~\bibnamefont {Mondal}}, \bibinfo {author} {\bibfnamefont {L.~F.}\ \bibnamefont {Santos}},\ and\ \bibinfo {author} {\bibfnamefont {S.}~\bibnamefont {Sinha}},\ }\bibfield  {title} {\bibinfo {title} {{Transient and Steady-State Chaos in Dissipative Quantum Systems}},\ }\href {https://doi.org/10.1103/ymzt-2mq4} {\bibfield  {journal} {\bibinfo  {journal} {Phys. Rev. Lett.}\ }\textbf {\bibinfo {volume} {136}},\ \bibinfo {pages} {040401} (\bibinfo {year} {2026})}\BibitemShut {NoStop}%
\bibitem [{\citenamefont {Griffith}\ \emph {et~al.}(2025)\citenamefont {Griffith}, \citenamefont {Rufo}, \citenamefont {Chesi},\ and\ \citenamefont {Ribeiro}}]{Griffith-25}%
  \BibitemOpen
  \bibfield  {author} {\bibinfo {author} {\bibfnamefont {M.~A.~R.}\ \bibnamefont {Griffith}}, \bibinfo {author} {\bibfnamefont {S.}~\bibnamefont {Rufo}}, \bibinfo {author} {\bibfnamefont {S.}~\bibnamefont {Chesi}},\ and\ \bibinfo {author} {\bibfnamefont {P.}~\bibnamefont {Ribeiro}},\ }\bibfield  {title} {\bibinfo {title} {{Quantum and Semi-Classical Signatures of Dissipative Chaos in the Steady State}},\ }\Eprint {https://arxiv.org/abs/arXiv:2506.14961} {arXiv:2506.14961}  (\bibinfo {year} {2025})\BibitemShut {NoStop}%
\bibitem [{\citenamefont {Villase\~nor}\ \emph {et~al.}(2025)\citenamefont {Villase\~nor}, \citenamefont {Yan}, \citenamefont {Orel},\ and\ \citenamefont {Robnik}}]{Villasenor-25}%
  \BibitemOpen
  \bibfield  {author} {\bibinfo {author} {\bibfnamefont {D.}~\bibnamefont {Villase\~nor}}, \bibinfo {author} {\bibfnamefont {H.}~\bibnamefont {Yan}}, \bibinfo {author} {\bibfnamefont {M.}~\bibnamefont {Orel}},\ and\ \bibinfo {author} {\bibfnamefont {M.}~\bibnamefont {Robnik}},\ }\bibfield  {title} {\bibinfo {title} {{Correspondence principle, dissipation, and Ginibre ensemble}},\ }\href {https://doi.org/10.1103/xhwm-jpdf} {\bibfield  {journal} {\bibinfo  {journal} {Phys. Rev. E}\ }\textbf {\bibinfo {volume} {112}},\ \bibinfo {pages} {L042204} (\bibinfo {year} {2025})}\BibitemShut {NoStop}%
\bibitem [{\citenamefont {Lumia}\ \emph {et~al.}(2026)\citenamefont {Lumia}, \citenamefont {Tirrito}, \citenamefont {Collura}, \citenamefont {Essler},\ and\ \citenamefont {Fazio}}]{Lumia-26}%
  \BibitemOpen
  \bibfield  {author} {\bibinfo {author} {\bibfnamefont {L.}~\bibnamefont {Lumia}}, \bibinfo {author} {\bibfnamefont {E.}~\bibnamefont {Tirrito}}, \bibinfo {author} {\bibfnamefont {M.}~\bibnamefont {Collura}}, \bibinfo {author} {\bibfnamefont {F.~H.~L.}\ \bibnamefont {Essler}},\ and\ \bibinfo {author} {\bibfnamefont {R.}~\bibnamefont {Fazio}},\ }\bibfield  {title} {\bibinfo {title} {{Complexity of Quantum Trajectories}},\ }\href {https://doi.org/10.1103/pbjx-fwqn} {\bibfield  {journal} {\bibinfo  {journal} {PRX Quantum}\ }\textbf {\bibinfo {volume} {7}},\ \bibinfo {pages} {033049} (\bibinfo {year} {2026})}\BibitemShut {NoStop}%
\bibitem [{\citenamefont {Corps}\ and\ \citenamefont {Rela{\~n}o}(2026)}]{Corps-26}%
  \BibitemOpen
  \bibfield  {author} {\bibinfo {author} {\bibfnamefont {{\'A}.~L.}\ \bibnamefont {Corps}}\ and\ \bibinfo {author} {\bibfnamefont {A.}~\bibnamefont {Rela{\~n}o}},\ }\bibfield  {title} {\bibinfo {title} {{Lindbladian quantum chaos beyond classical strange attractors}},\ }\Eprint {https://arxiv.org/abs/arXiv:2609.18464} {arXiv:2609.18464}  (\bibinfo {year} {2026})\BibitemShut {NoStop}%
\bibitem [{\citenamefont {Gorini}\ \emph {et~al.}(1976)\citenamefont {Gorini}, \citenamefont {Kossakowski},\ and\ \citenamefont {Sudarshan}}]{GKS-76}%
  \BibitemOpen
  \bibfield  {author} {\bibinfo {author} {\bibfnamefont {V.}~\bibnamefont {Gorini}}, \bibinfo {author} {\bibfnamefont {A.}~\bibnamefont {Kossakowski}},\ and\ \bibinfo {author} {\bibfnamefont {E.~C.~G.}\ \bibnamefont {Sudarshan}},\ }\bibfield  {title} {\bibinfo {title} {{Completely positive dynamical semigroups of $N$‐level systems}},\ }\href {https://doi.org/10.1063/1.522979} {\bibfield  {journal} {\bibinfo  {journal} {J. Math. Phys.}\ }\textbf {\bibinfo {volume} {17}},\ \bibinfo {pages} {821} (\bibinfo {year} {1976})}\BibitemShut {NoStop}%
\bibitem [{\citenamefont {Lindblad}(1976)}]{Lindblad-76}%
  \BibitemOpen
  \bibfield  {author} {\bibinfo {author} {\bibfnamefont {G.}~\bibnamefont {Lindblad}},\ }\bibfield  {title} {\bibinfo {title} {{On the generators of quantum dynamical semigroups}},\ }\href {https://doi.org/10.1007/BF01608499} {\bibfield  {journal} {\bibinfo  {journal} {Commun. Math. Phys.}\ }\textbf {\bibinfo {volume} {48}},\ \bibinfo {pages} {119} (\bibinfo {year} {1976})}\BibitemShut {NoStop}%
\bibitem [{\citenamefont {Nielsen}\ and\ \citenamefont {Chuang}(2000)}]{Nielsen-textbook}%
  \BibitemOpen
  \bibfield  {author} {\bibinfo {author} {\bibfnamefont {M.~A.}\ \bibnamefont {Nielsen}}\ and\ \bibinfo {author} {\bibfnamefont {I.~L.}\ \bibnamefont {Chuang}},\ }\href {https://doi.org/10.1017/CBO9780511976667} {\emph {\bibinfo {title} {{Quantum Computation and Quantum Information}}}}\ (\bibinfo  {publisher} {Cambridge University Press},\ \bibinfo {address} {Cambridge, England},\ \bibinfo {year} {2000})\BibitemShut {NoStop}%
\bibitem [{\citenamefont {Breuer}\ and\ \citenamefont {Petruccione}(2007)}]{Breuer-textbook}%
  \BibitemOpen
  \bibfield  {author} {\bibinfo {author} {\bibfnamefont {H.-P.}\ \bibnamefont {Breuer}}\ and\ \bibinfo {author} {\bibfnamefont {F.}~\bibnamefont {Petruccione}},\ }\href {https://doi.org/10.1093/acprof:oso/9780199213900.001.0001} {\emph {\bibinfo {title} {{The Theory of Open Quantum Systems}}}}\ (\bibinfo  {publisher} {Oxford University Press},\ \bibinfo {address} {Oxford},\ \bibinfo {year} {2007})\BibitemShut {NoStop}%
\bibitem [{\citenamefont {Rivas}\ and\ \citenamefont {Huelga}(2012)}]{Rivas-textbook}%
  \BibitemOpen
  \bibfield  {author} {\bibinfo {author} {\bibfnamefont {A.}~\bibnamefont {Rivas}}\ and\ \bibinfo {author} {\bibfnamefont {S.~F.}\ \bibnamefont {Huelga}},\ }\href {https://doi.org/10.1007/978-3-642-23354-8} {\emph {\bibinfo {title} {{Open Quantum Systems}}}}\ (\bibinfo  {publisher} {Springer},\ \bibinfo {address} {Berlin, Heidelberg},\ \bibinfo {year} {2012})\BibitemShut {NoStop}%
\bibitem [{\citenamefont {Brody}(2014)}]{Brody-14}%
  \BibitemOpen
  \bibfield  {author} {\bibinfo {author} {\bibfnamefont {D.~C.}\ \bibnamefont {Brody}},\ }\bibfield  {title} {\bibinfo {title} {{Biorthogonal quantum mechanics}},\ }\href {https://doi.org/10.1088/1751-8113/47/3/035305} {\bibfield  {journal} {\bibinfo  {journal} {J. Phys. A}\ }\textbf {\bibinfo {volume} {47}},\ \bibinfo {pages} {035305} (\bibinfo {year} {2014})}\BibitemShut {NoStop}%
\bibitem [{\citenamefont {Prosen}\ and\ \citenamefont {$\check{\text Z}$nidari$\check{\text c}$}(2013)}]{Prosen-13}%
  \BibitemOpen
  \bibfield  {author} {\bibinfo {author} {\bibfnamefont {T.}~\bibnamefont {Prosen}}\ and\ \bibinfo {author} {\bibfnamefont {M.}~\bibnamefont {$\check{\text Z}$nidari$\check{\text c}$}},\ }\bibfield  {title} {\bibinfo {title} {{Eigenvalue Statistics as an Indicator of Integrability of Nonequilibrium Density Operators}},\ }\href {https://doi.org/10.1103/PhysRevLett.111.124101} {\bibfield  {journal} {\bibinfo  {journal} {Phys. Rev. Lett.}\ }\textbf {\bibinfo {volume} {111}},\ \bibinfo {pages} {124101} (\bibinfo {year} {2013})}\BibitemShut {NoStop}%
\bibitem [{\citenamefont {Kawabata}\ \emph {et~al.}(2023{\natexlab{c}})\citenamefont {Kawabata}, \citenamefont {Kulkarni}, \citenamefont {Li}, \citenamefont {Numasawa},\ and\ \citenamefont {Ryu}}]{KKLNR-23}%
  \BibitemOpen
  \bibfield  {author} {\bibinfo {author} {\bibfnamefont {K.}~\bibnamefont {Kawabata}}, \bibinfo {author} {\bibfnamefont {A.}~\bibnamefont {Kulkarni}}, \bibinfo {author} {\bibfnamefont {J.}~\bibnamefont {Li}}, \bibinfo {author} {\bibfnamefont {T.}~\bibnamefont {Numasawa}},\ and\ \bibinfo {author} {\bibfnamefont {S.}~\bibnamefont {Ryu}},\ }\bibfield  {title} {\bibinfo {title} {{Dynamical quantum phase transitions in Sachdev-Ye-Kitaev Lindbladians}},\ }\href {https://doi.org/10.1103/PhysRevB.108.075110} {\bibfield  {journal} {\bibinfo  {journal} {Phys. Rev. B}\ }\textbf {\bibinfo {volume} {108}},\ \bibinfo {pages} {075110} (\bibinfo {year} {2023}{\natexlab{c}})}\BibitemShut {NoStop}%
\bibitem [{\citenamefont {Gade}\ and\ \citenamefont {Wegner}(1991)}]{Gade-91}%
  \BibitemOpen
  \bibfield  {author} {\bibinfo {author} {\bibfnamefont {R.}~\bibnamefont {Gade}}\ and\ \bibinfo {author} {\bibfnamefont {F.}~\bibnamefont {Wegner}},\ }\bibfield  {title} {\bibinfo {title} {{The $n = 0$ replica limit of $\mathrm{U} \left( n \right)$ and $\mathrm{U} \left( n \right)/\mathrm{SO} \left( n \right)$ models}},\ }\href {https://doi.org/10.1016/0550-3213(91)90401-I} {\bibfield  {journal} {\bibinfo  {journal} {Nucl. Phys. B}\ }\textbf {\bibinfo {volume} {360}},\ \bibinfo {pages} {213} (\bibinfo {year} {1991})}\BibitemShut {NoStop}%
\bibitem [{\citenamefont {Gade}(1993)}]{Gade-93}%
  \BibitemOpen
  \bibfield  {author} {\bibinfo {author} {\bibfnamefont {R.}~\bibnamefont {Gade}},\ }\bibfield  {title} {\bibinfo {title} {{Anderson localization for sublattice models}},\ }\href {https://doi.org/10.1016/0550-3213(93)90601-K} {\bibfield  {journal} {\bibinfo  {journal} {Nucl. Phys. B}\ }\textbf {\bibinfo {volume} {398}},\ \bibinfo {pages} {499} (\bibinfo {year} {1993})}\BibitemShut {NoStop}%
\bibitem [{\citenamefont {Verbaarschot}(1994)}]{Verbaarschot-94}%
  \BibitemOpen
  \bibfield  {author} {\bibinfo {author} {\bibfnamefont {J.}~\bibnamefont {Verbaarschot}},\ }\bibfield  {title} {\bibinfo {title} {{Spectrum of the QCD Dirac operator and chiral random matrix theory}},\ }\href {https://doi.org/10.1103/PhysRevLett.72.2531} {\bibfield  {journal} {\bibinfo  {journal} {Phys. Rev. Lett.}\ }\textbf {\bibinfo {volume} {72}},\ \bibinfo {pages} {2531} (\bibinfo {year} {1994})}\BibitemShut {NoStop}%
\bibitem [{\citenamefont {Oganesyan}\ and\ \citenamefont {Huse}(2007)}]{Oganesyan-07}%
  \BibitemOpen
  \bibfield  {author} {\bibinfo {author} {\bibfnamefont {V.}~\bibnamefont {Oganesyan}}\ and\ \bibinfo {author} {\bibfnamefont {D.~A.}\ \bibnamefont {Huse}},\ }\bibfield  {title} {\bibinfo {title} {{Localization of interacting fermions at high temperature}},\ }\href {https://doi.org/10.1103/PhysRevB.75.155111} {\bibfield  {journal} {\bibinfo  {journal} {Phys. Rev. B}\ }\textbf {\bibinfo {volume} {75}},\ \bibinfo {pages} {155111} (\bibinfo {year} {2007})}\BibitemShut {NoStop}%
\bibitem [{\citenamefont {Atas}\ \emph {et~al.}(2013)\citenamefont {Atas}, \citenamefont {Bogomolny}, \citenamefont {Giraud},\ and\ \citenamefont {Roux}}]{Atas-13}%
  \BibitemOpen
  \bibfield  {author} {\bibinfo {author} {\bibfnamefont {Y.~Y.}\ \bibnamefont {Atas}}, \bibinfo {author} {\bibfnamefont {E.}~\bibnamefont {Bogomolny}}, \bibinfo {author} {\bibfnamefont {O.}~\bibnamefont {Giraud}},\ and\ \bibinfo {author} {\bibfnamefont {G.}~\bibnamefont {Roux}},\ }\bibfield  {title} {\bibinfo {title} {{Distribution of the Ratio of Consecutive Level Spacings in Random Matrix Ensembles}},\ }\href {https://doi.org/10.1103/PhysRevLett.110.084101} {\bibfield  {journal} {\bibinfo  {journal} {Phys. Rev. Lett.}\ }\textbf {\bibinfo {volume} {110}},\ \bibinfo {pages} {084101} (\bibinfo {year} {2013})}\BibitemShut {NoStop}%
\bibitem [{\citenamefont {Trefethen}\ and\ \citenamefont {Embree}(2005)}]{Trefethen-Embree-textbook}%
  \BibitemOpen
  \bibfield  {author} {\bibinfo {author} {\bibfnamefont {L.~N.}\ \bibnamefont {Trefethen}}\ and\ \bibinfo {author} {\bibfnamefont {M.}~\bibnamefont {Embree}},\ }\href@noop {} {\emph {\bibinfo {title} {{Spectra and Pseudospectra}}}}\ (\bibinfo  {publisher} {Princeton University Press},\ \bibinfo {address} {Princeton},\ \bibinfo {year} {2005})\BibitemShut {NoStop}%
\bibitem [{\citenamefont {Lee}(2016)}]{Lee-16}%
  \BibitemOpen
  \bibfield  {author} {\bibinfo {author} {\bibfnamefont {T.~E.}\ \bibnamefont {Lee}},\ }\bibfield  {title} {\bibinfo {title} {{Anomalous Edge State in a Non-Hermitian Lattice}},\ }\href {https://doi.org/10.1103/PhysRevLett.116.133903} {\bibfield  {journal} {\bibinfo  {journal} {Phys. Rev. Lett.}\ }\textbf {\bibinfo {volume} {116}},\ \bibinfo {pages} {133903} (\bibinfo {year} {2016})}\BibitemShut {NoStop}%
\bibitem [{\citenamefont {Martinez~Alvarez}\ \emph {et~al.}(2018)\citenamefont {Martinez~Alvarez}, \citenamefont {Barrios~Vargas},\ and\ \citenamefont {Foa~Torres}}]{MartinezAlvarez-18}%
  \BibitemOpen
  \bibfield  {author} {\bibinfo {author} {\bibfnamefont {V.~M.}\ \bibnamefont {Martinez~Alvarez}}, \bibinfo {author} {\bibfnamefont {J.~E.}\ \bibnamefont {Barrios~Vargas}},\ and\ \bibinfo {author} {\bibfnamefont {L.~E.~F.}\ \bibnamefont {Foa~Torres}},\ }\bibfield  {title} {\bibinfo {title} {{Non-Hermitian robust edge states in one dimension: Anomalous localization and eigenspace condensation at exceptional points}},\ }\href {https://doi.org/10.1103/PhysRevB.97.121401} {\bibfield  {journal} {\bibinfo  {journal} {Phys. Rev. B}\ }\textbf {\bibinfo {volume} {97}},\ \bibinfo {pages} {121401(R)} (\bibinfo {year} {2018})}\BibitemShut {NoStop}%
\bibitem [{\citenamefont {Yao}\ and\ \citenamefont {Wang}(2018)}]{YW-18-SSH}%
  \BibitemOpen
  \bibfield  {author} {\bibinfo {author} {\bibfnamefont {S.}~\bibnamefont {Yao}}\ and\ \bibinfo {author} {\bibfnamefont {Z.}~\bibnamefont {Wang}},\ }\bibfield  {title} {\bibinfo {title} {{Edge States and Topological Invariants of Non-Hermitian Systems}},\ }\href {https://doi.org/10.1103/PhysRevLett.121.086803} {\bibfield  {journal} {\bibinfo  {journal} {Phys. Rev. Lett.}\ }\textbf {\bibinfo {volume} {121}},\ \bibinfo {pages} {086803} (\bibinfo {year} {2018})}\BibitemShut {NoStop}%
\bibitem [{\citenamefont {Kunst}\ \emph {et~al.}(2018)\citenamefont {Kunst}, \citenamefont {Edvardsson}, \citenamefont {Budich},\ and\ \citenamefont {Bergholtz}}]{Kunst-18}%
  \BibitemOpen
  \bibfield  {author} {\bibinfo {author} {\bibfnamefont {F.~K.}\ \bibnamefont {Kunst}}, \bibinfo {author} {\bibfnamefont {E.}~\bibnamefont {Edvardsson}}, \bibinfo {author} {\bibfnamefont {J.~C.}\ \bibnamefont {Budich}},\ and\ \bibinfo {author} {\bibfnamefont {E.~J.}\ \bibnamefont {Bergholtz}},\ }\bibfield  {title} {\bibinfo {title} {{Biorthogonal Bulk-Boundary Correspondence in Non-Hermitian Systems}},\ }\href {https://doi.org/10.1103/PhysRevLett.121.026808} {\bibfield  {journal} {\bibinfo  {journal} {Phys. Rev. Lett.}\ }\textbf {\bibinfo {volume} {121}},\ \bibinfo {pages} {026808} (\bibinfo {year} {2018})}\BibitemShut {NoStop}%
\bibitem [{\citenamefont {Lee}\ and\ \citenamefont {Thomale}(2019)}]{Lee-Thomale-19}%
  \BibitemOpen
  \bibfield  {author} {\bibinfo {author} {\bibfnamefont {C.~H.}\ \bibnamefont {Lee}}\ and\ \bibinfo {author} {\bibfnamefont {R.}~\bibnamefont {Thomale}},\ }\bibfield  {title} {\bibinfo {title} {{Anatomy of skin modes and topology in non-Hermitian systems}},\ }\href {https://doi.org/10.1103/PhysRevB.99.201103} {\bibfield  {journal} {\bibinfo  {journal} {Phys. Rev. B}\ }\textbf {\bibinfo {volume} {99}},\ \bibinfo {pages} {201103(R)} (\bibinfo {year} {2019})}\BibitemShut {NoStop}%
\bibitem [{\citenamefont {Yokomizo}\ and\ \citenamefont {Murakami}(2019)}]{Yokomizo-19}%
  \BibitemOpen
  \bibfield  {author} {\bibinfo {author} {\bibfnamefont {K.}~\bibnamefont {Yokomizo}}\ and\ \bibinfo {author} {\bibfnamefont {S.}~\bibnamefont {Murakami}},\ }\bibfield  {title} {\bibinfo {title} {{Non-Bloch Band Theory of Non-Hermitian Systems}},\ }\href {https://doi.org/10.1103/PhysRevLett.123.066404} {\bibfield  {journal} {\bibinfo  {journal} {Phys. Rev. Lett.}\ }\textbf {\bibinfo {volume} {123}},\ \bibinfo {pages} {066404} (\bibinfo {year} {2019})}\BibitemShut {NoStop}%
\bibitem [{\citenamefont {Zhang}\ \emph {et~al.}(2020)\citenamefont {Zhang}, \citenamefont {Yang},\ and\ \citenamefont {Fang}}]{Zhang-20}%
  \BibitemOpen
  \bibfield  {author} {\bibinfo {author} {\bibfnamefont {K.}~\bibnamefont {Zhang}}, \bibinfo {author} {\bibfnamefont {Z.}~\bibnamefont {Yang}},\ and\ \bibinfo {author} {\bibfnamefont {C.}~\bibnamefont {Fang}},\ }\bibfield  {title} {\bibinfo {title} {{Correspondence between Winding Numbers and Skin Modes in Non-Hermitian Systems}},\ }\href {https://doi.org/10.1103/PhysRevLett.125.126402} {\bibfield  {journal} {\bibinfo  {journal} {Phys. Rev. Lett.}\ }\textbf {\bibinfo {volume} {125}},\ \bibinfo {pages} {126402} (\bibinfo {year} {2020})}\BibitemShut {NoStop}%
\bibitem [{\citenamefont {Okuma}\ \emph {et~al.}(2020)\citenamefont {Okuma}, \citenamefont {Kawabata}, \citenamefont {Shiozaki},\ and\ \citenamefont {Sato}}]{OKSS-20}%
  \BibitemOpen
  \bibfield  {author} {\bibinfo {author} {\bibfnamefont {N.}~\bibnamefont {Okuma}}, \bibinfo {author} {\bibfnamefont {K.}~\bibnamefont {Kawabata}}, \bibinfo {author} {\bibfnamefont {K.}~\bibnamefont {Shiozaki}},\ and\ \bibinfo {author} {\bibfnamefont {M.}~\bibnamefont {Sato}},\ }\bibfield  {title} {\bibinfo {title} {{Topological Origin of Non-Hermitian Skin Effects}},\ }\href {https://doi.org/10.1103/PhysRevLett.124.086801} {\bibfield  {journal} {\bibinfo  {journal} {Phys. Rev. Lett.}\ }\textbf {\bibinfo {volume} {124}},\ \bibinfo {pages} {086801} (\bibinfo {year} {2020})}\BibitemShut {NoStop}%
\bibitem [{\citenamefont {Bergholtz}\ \emph {et~al.}(2021)\citenamefont {Bergholtz}, \citenamefont {Budich},\ and\ \citenamefont {Kunst}}]{Bergholtz-review}%
  \BibitemOpen
  \bibfield  {author} {\bibinfo {author} {\bibfnamefont {E.~J.}\ \bibnamefont {Bergholtz}}, \bibinfo {author} {\bibfnamefont {J.~C.}\ \bibnamefont {Budich}},\ and\ \bibinfo {author} {\bibfnamefont {F.~K.}\ \bibnamefont {Kunst}},\ }\bibfield  {title} {\bibinfo {title} {{Exceptional topology of non-Hermitian systems}},\ }\href {https://doi.org/10.1103/RevModPhys.93.015005} {\bibfield  {journal} {\bibinfo  {journal} {Rev. Mod. Phys.}\ }\textbf {\bibinfo {volume} {93}},\ \bibinfo {pages} {015005} (\bibinfo {year} {2021})}\BibitemShut {NoStop}%
\bibitem [{\citenamefont {Okuma}\ and\ \citenamefont {Sato}(2023)}]{Okuma-Sato-review}%
  \BibitemOpen
  \bibfield  {author} {\bibinfo {author} {\bibfnamefont {N.}~\bibnamefont {Okuma}}\ and\ \bibinfo {author} {\bibfnamefont {M.}~\bibnamefont {Sato}},\ }\bibfield  {title} {\bibinfo {title} {{Non-Hermitian Topological Phenomena: A Review}},\ }\href {https://doi.org/10.1146/annurev-conmatphys-040521-033133} {\bibfield  {journal} {\bibinfo  {journal} {Annu. Rev. Condens. Matter Phys.}\ }\textbf {\bibinfo {volume} {14}},\ \bibinfo {pages} {83} (\bibinfo {year} {2023})}\BibitemShut {NoStop}%
\bibitem [{\citenamefont {$\check{\text Z}$nidari$\check{\text c}$}(2015)}]{Znidaric-15}%
  \BibitemOpen
  \bibfield  {author} {\bibinfo {author} {\bibfnamefont {M.}~\bibnamefont {$\check{\text Z}$nidari$\check{\text c}$}},\ }\bibfield  {title} {\bibinfo {title} {{Relaxation times of dissipative many-body quantum systems}},\ }\href {https://doi.org/10.1103/PhysRevE.92.042143} {\bibfield  {journal} {\bibinfo  {journal} {Phys. Rev. E}\ }\textbf {\bibinfo {volume} {92}},\ \bibinfo {pages} {042143} (\bibinfo {year} {2015})}\BibitemShut {NoStop}%
\bibitem [{\citenamefont {Haga}\ \emph {et~al.}(2021)\citenamefont {Haga}, \citenamefont {Nakagawa}, \citenamefont {Hamazaki},\ and\ \citenamefont {Ueda}}]{Haga-21}%
  \BibitemOpen
  \bibfield  {author} {\bibinfo {author} {\bibfnamefont {T.}~\bibnamefont {Haga}}, \bibinfo {author} {\bibfnamefont {M.}~\bibnamefont {Nakagawa}}, \bibinfo {author} {\bibfnamefont {R.}~\bibnamefont {Hamazaki}},\ and\ \bibinfo {author} {\bibfnamefont {M.}~\bibnamefont {Ueda}},\ }\bibfield  {title} {\bibinfo {title} {{Liouvillian Skin Effect: Slowing Down of Relaxation Processes without Gap Closing}},\ }\href {https://doi.org/10.1103/PhysRevLett.127.070402} {\bibfield  {journal} {\bibinfo  {journal} {Phys. Rev. Lett.}\ }\textbf {\bibinfo {volume} {127}},\ \bibinfo {pages} {070402} (\bibinfo {year} {2021})}\BibitemShut {NoStop}%
\bibitem [{\citenamefont {Mori}\ and\ \citenamefont {Shirai}(2020)}]{Mori-20}%
  \BibitemOpen
  \bibfield  {author} {\bibinfo {author} {\bibfnamefont {T.}~\bibnamefont {Mori}}\ and\ \bibinfo {author} {\bibfnamefont {T.}~\bibnamefont {Shirai}},\ }\bibfield  {title} {\bibinfo {title} {{Resolving a Discrepancy between Liouvillian Gap and Relaxation Time in Boundary-Dissipated Quantum Many-Body Systems}},\ }\href {https://doi.org/10.1103/PhysRevLett.125.230604} {\bibfield  {journal} {\bibinfo  {journal} {Phys. Rev. Lett.}\ }\textbf {\bibinfo {volume} {125}},\ \bibinfo {pages} {230604} (\bibinfo {year} {2020})}\BibitemShut {NoStop}%
\bibitem [{\citenamefont {Efetov}(1996)}]{Efetov-textbook}%
  \BibitemOpen
  \bibfield  {author} {\bibinfo {author} {\bibfnamefont {K.}~\bibnamefont {Efetov}},\ }\href {https://doi.org/10.1017/CBO9780511573057} {\emph {\bibinfo {title} {{Supersymmetry in Disorder and Chaos}}}}\ (\bibinfo  {publisher} {Cambridge University Press},\ \bibinfo {address} {Cambridge, England},\ \bibinfo {year} {1996})\BibitemShut {NoStop}%
\bibitem [{\citenamefont {Nishigaki}\ and\ \citenamefont {Kamenev}(2002)}]{Nishigaki-02}%
  \BibitemOpen
  \bibfield  {author} {\bibinfo {author} {\bibfnamefont {S.~M.}\ \bibnamefont {Nishigaki}}\ and\ \bibinfo {author} {\bibfnamefont {A.}~\bibnamefont {Kamenev}},\ }\bibfield  {title} {\bibinfo {title} {{Replica treatment of non-Hermitian disordered Hamiltonians}},\ }\href {https://doi.org/10.1088/0305-4470/35/21/307} {\bibfield  {journal} {\bibinfo  {journal} {J. Phys. A}\ }\textbf {\bibinfo {volume} {35}},\ \bibinfo {pages} {4571} (\bibinfo {year} {2002})}\BibitemShut {NoStop}%
\bibitem [{\citenamefont {Kulkarni}\ \emph {et~al.}(2025)\citenamefont {Kulkarni}, \citenamefont {Kawabata},\ and\ \citenamefont {Ryu}}]{Kulkarni-25}%
  \BibitemOpen
  \bibfield  {author} {\bibinfo {author} {\bibfnamefont {A.}~\bibnamefont {Kulkarni}}, \bibinfo {author} {\bibfnamefont {K.}~\bibnamefont {Kawabata}},\ and\ \bibinfo {author} {\bibfnamefont {S.}~\bibnamefont {Ryu}},\ }\bibfield  {title} {\bibinfo {title} {{Non-linear sigma models for non-Hermitian random matrices in symmetry classes AI$^{\dag}$ and AII$^{\dag}$}},\ }\href {https://doi.org/10.1088/1751-8121/adc95f} {\bibfield  {journal} {\bibinfo  {journal} {J. Phys. A}\ }\textbf {\bibinfo {volume} {58}},\ \bibinfo {pages} {225202} (\bibinfo {year} {2025})}\BibitemShut {NoStop}%
\bibitem [{\citenamefont {Chen}\ \emph {et~al.}(2025)\citenamefont {Chen}, \citenamefont {Kawabata}, \citenamefont {Kulkarni},\ and\ \citenamefont {Ryu}}]{Chen-25}%
  \BibitemOpen
  \bibfield  {author} {\bibinfo {author} {\bibfnamefont {Z.}~\bibnamefont {Chen}}, \bibinfo {author} {\bibfnamefont {K.}~\bibnamefont {Kawabata}}, \bibinfo {author} {\bibfnamefont {A.}~\bibnamefont {Kulkarni}},\ and\ \bibinfo {author} {\bibfnamefont {S.}~\bibnamefont {Ryu}},\ }\bibfield  {title} {\bibinfo {title} {{Field theory of non-Hermitian disordered systems}},\ }\href {https://doi.org/10.1103/PhysRevB.111.054203} {\bibfield  {journal} {\bibinfo  {journal} {Phys. Rev. B}\ }\textbf {\bibinfo {volume} {111}},\ \bibinfo {pages} {054203} (\bibinfo {year} {2025})}\BibitemShut {NoStop}%
\bibitem [{\citenamefont {Cipolloni}\ \emph {et~al.}(2021)\citenamefont {Cipolloni}, \citenamefont {Erd{\H{o}}s},\ and\ \citenamefont {Schr\"oder}}]{Cipolloni-21}%
  \BibitemOpen
  \bibfield  {author} {\bibinfo {author} {\bibfnamefont {G.}~\bibnamefont {Cipolloni}}, \bibinfo {author} {\bibfnamefont {L.}~\bibnamefont {Erd{\H{o}}s}},\ and\ \bibinfo {author} {\bibfnamefont {D.}~\bibnamefont {Schr\"oder}},\ }\bibfield  {title} {\bibinfo {title} {{Edge universality for non-Hermitian random matrices}},\ }\href {https://doi.org/10.1007/s00440-020-01003-7} {\bibfield  {journal} {\bibinfo  {journal} {Probab. Theory Relat. Fields}\ }\textbf {\bibinfo {volume} {179}},\ \bibinfo {pages} {1} (\bibinfo {year} {2021})}\BibitemShut {NoStop}%
\bibitem [{\citenamefont {Alicki}(1976)}]{Alicki-76}%
  \BibitemOpen
  \bibfield  {author} {\bibinfo {author} {\bibfnamefont {R.}~\bibnamefont {Alicki}},\ }\bibfield  {title} {\bibinfo {title} {{On the detailed balance condition for non-hamiltonian systems}},\ }\href {https://doi.org/10.1016/0034-4877(76)90046-X} {\bibfield  {journal} {\bibinfo  {journal} {Rep. Math. Phys.}\ }\textbf {\bibinfo {volume} {10}},\ \bibinfo {pages} {249} (\bibinfo {year} {1976})}\BibitemShut {NoStop}%
\bibitem [{\citenamefont {Mori}\ and\ \citenamefont {Shirai}(2023)}]{Mori-23}%
  \BibitemOpen
  \bibfield  {author} {\bibinfo {author} {\bibfnamefont {T.}~\bibnamefont {Mori}}\ and\ \bibinfo {author} {\bibfnamefont {T.}~\bibnamefont {Shirai}},\ }\bibfield  {title} {\bibinfo {title} {{Symmetrized Liouvillian Gap in Markovian Open Quantum Systems}},\ }\href {https://doi.org/10.1103/PhysRevLett.130.230404} {\bibfield  {journal} {\bibinfo  {journal} {Phys. Rev. Lett.}\ }\textbf {\bibinfo {volume} {130}},\ \bibinfo {pages} {230404} (\bibinfo {year} {2023})}\BibitemShut {NoStop}%
\bibitem [{\citenamefont {Ben~Arous}\ and\ \citenamefont {Bourgade}(2013)}]{BenArous-13}%
  \BibitemOpen
  \bibfield  {author} {\bibinfo {author} {\bibfnamefont {G.}~\bibnamefont {Ben~Arous}}\ and\ \bibinfo {author} {\bibfnamefont {P.}~\bibnamefont {Bourgade}},\ }\bibfield  {title} {\bibinfo {title} {{Extreme gaps between eigenvalues of random matrices}},\ }\href {https://doi.org/10.1214/11-AOP710} {\bibfield  {journal} {\bibinfo  {journal} {Ann. Probab.}\ }\textbf {\bibinfo {volume} {41}},\ \bibinfo {pages} {2648} (\bibinfo {year} {2013})}\BibitemShut {NoStop}%
\end{thebibliography}%
\let\addcontentsline\oldaddcontentsline

\end{document}